\documentclass[onecolumn, nofootinbib]{revtex4-2}
\usepackage[english]{babel}

\usepackage[T1]{fontenc}
\usepackage{charter}

\usepackage{amsmath}
\usepackage{amsthm}
\usepackage{amssymb}
\usepackage[mathscr]{euscript}
  \usepackage{listings}
  \usepackage{booktabs}
  \newcommand{\sig}[1]{\textbf{#1}}   
  \newcommand{\ns}[1]{#1}             

\usepackage{xcolor}
\usepackage{graphicx}
\usepackage{tikz}
\usepackage{subcaption}
\usepackage{caption}
\usepackage{algorithm2e}
\usepackage{verbatim}

\usepackage{booktabs}

\usepackage{natbib}

\usepackage[colorlinks=true, allcolors=blue]{hyperref}

\definecolor{suavered}{RGB}{200,60,60}
\definecolor{suavegreen}{RGB}{40,140,80}

\newtheorem{definition}{Definition}
\newtheorem{lemma}{Lemma}

\begin{document}
\title{Approximate symmetries in complex networks}
\author{Javier de Cabo}
\author{Lucas Lacasa}
\affiliation{Institute for Cross-Disciplinary Physics and Complex Systems (IFISC, CSIC-UIB),\\Campus UIB, 07122 Palma de Mallorca, Spain}

\begin{abstract}
The characterization of the structure of complex networks and the collective dynamics that run on top of them is often made with respect to metrics retrieved from the adjacency matrix which, somehow, only reflect a narrow part of the actual structure of a graph. Graph symmetries, on the contrary, reflect on a property that is not tied up to a particular labelling --i.e. of a particular adjacency matrix--. However, the rather restrictive definition of graph symmetries --in terms of a graph's automorphism group-- make this important quantity less expressive in empirical networks: most of the real-world complex networks lack exact symmetries.
In this work we present a mathematical framework to characterize {\it approximate} symmetries in complex networks. Starting from the fact that the traditional notion of symmetry is too rigid for being applied to empirical networks, we propose a theory which relaxes the condition under which a label permutation is admitted as a graph automorphism. We explore, with theory and computational analysis, how this more flexible notion allows us to capture the nuanced emergence of approximate symmetries, both in synthetic and in empirical networks. Our results show that our metric is able to unveil a rich approximate symmetry structure in networks that, a priori, were just classified as purely asymmetric. In addition, we explore the impact that such approximate symmetries have in dynamics running on top of the network, revealing a crucial role in a phenomenon called cluster synchronization. All in all, our work contributes to the understanding of the relation between structure and dynamics in complex networks when the characterization of a graph goes beyond a purely matrix-based description. 
\end{abstract}

\maketitle

\section{Introduction}
\label{sec: introduction}
Over the last two decades, network science \cite{latora2017complex} has provided a powerful framework for understanding both the structural organization and the dynamical processes of complex systems. Many real-world networks have been shown to display scale-free power-law degree distributions \cite{barabasi1999emergence}, small-world properties \cite{watts1998collective}, and community structure \cite{girvan2002community}.
In addition, a wide range of dynamical processes on networks -- including epidemic spreading \cite{pastorsatorras2015epidemic}, synchronization \cite{arenas2008synchronization}, or percolation \cite{christensen2005complexity}, to cite just a few-- have been studied in relation to the network structure, finding how the structure shapes the collective dynamics.\\
It is important to notice that, to a large extent, many of the techniques used to characterize complex networks come from the univocal identification of a labeled graph and its adjacency matrix. As a result, a large part of the network properties are often derived from the adjacency matrix itself. As a consequence, this has somehow skewed network analysis towards linear algebra tools and spectral methods. In this sense, one provocative critique of the field of network science could be: is a graph more than a matrix?\\
As a matter of fact, the answer is {\it yes}, a graph is indeed more than a matrix. It is, in general, a set of several different adjacency matrices, each one corresponding to a concrete labelling of the vertices. There exist indeed other properties of the network that \textit{are not intrinsically related with the adjacency matrix}, but to the (unlabeled) graph itself --i.e. without the labels that univocally relate a graph with a matrix--. 
One of these properties refers to the degree of {\it symmetry} of the unlabeled graph, typically characterized by the graph's {\it automorphism group} \cite{GodsilRoyle2001}, which is related to the number of different adjacency matrices that can represent the graph when we add labels.
Graph symmetries capture properties related to the \textit{structure} of a graph, assessing, for example, how \textit{redundant} it is or which nodes are structurally equivalent, having applications to several fields.

\medskip \noindent 
Now, although the study of symmetries in graphs has a long trajectory in mathematics --concretely in graph theory--, its application to network science has been much more modest (see, however,  MacArthur et al. \cite{MacArthur}, for its applications see Pecora et al. \cite{Pecora2014} and Sánchez-García \cite{Sanchez2020}, and Garlaschelli et al. \cite{Garlaschelli2010} for a review). In hindsight, one of the possible reasons for the comparatively more modest penetration of graph symmetries in network science is the fact that, as we explain later, the traditional notion of symmetry is very restrictive \cite{Garlaschelli2010}, and, although many real-world graphs show some degree of symmetry (see Ball and Geyer-Schulz \cite{ball2018}), in many cases the size of the automorphism group is very small, showing only very few exact symmetries usually related to peripheral vertices. Accordingly, such notion of graph symmetry loses expressivity in empirical complex networks. In addition, the traditional analysis of symmetries in complex networks has been restricted to simple graphs, leaving out directed and weighted networks, where the condition to find an exact automorphism is even harder to fulfill. All these observations are the starting motivation of this work. 

\medskip \noindent 
At the end of the day, if requiring exact invariance is too rigid for real networks, one natural way out would be to relax the notion of invariance: instead of e.g. check the set vertex permutations --i.e. the different possible labellings-- that leave the adjacency matrix invariant as a way to count for graph symmetries, we can inspect how many of these permutations (labellings) {\it almost} leave the adjacency matrix unchanged, where `almost' here is made quantitative by introducing a certain tolerance parameter $\epsilon$.\\
This idea can be traced back to a preprint by Liu \cite{Liu2020}, who proposed to measure the approximate symmetry of a network by looking for the permutation $\pi$ (the new labelling) minimizing the quantity $||A - P_\pi A P_\pi^T||^2_F/(n(n-1))$, --i.e. finding\footnote{Liu only considers labellings in which no node keeps the label it had in the original labelling. Therefore she is capturing some kind of approximate global symmetry.} the labelling minimizing the distance between the original labelling producing the adjacency matrix $A$, and the new one $A'=P_\pi A P_\pi^T$--. In this way, one obtains a single global measure of how far the network is from being symmetric, an approach later followed\footnote{Pidnebesna et al. relax the condition of Liu, and allow some nodes to keep their original label.} by Pidnebesna et al. \cite{Pidnebesna2025}. Rosell-Tarragó and Díaz-Guilera \cite{quasisymmetries}, on the other hand, introduced the notion of quasi-symmetry through a dynamical model, which allows them to partition the vertex set into approximately equivalent nodes.\\
All these approaches share the same starting point: capturing symmetries in networks with a framework different from the traditional one, trying to develop more expressive metrics. 

\medskip \noindent 
What none of these approaches address is {\it how many} permutations (labellings) are invariant {\it below a given tolerance} --i.e. if we allow permutations to not yield exact automorphisms but approximate, ``\textit{$\epsilon$-automorphisms}'', what does the resulting $\epsilon$-automorphism set look like?--. This is precisely where we believe the information lies: a network with one near-symmetry and a network with hundreds of them are structurally very different objects, and the minimization approach followed by \cite{Liu2020} and \cite{Pidnebesna2025} cannot tell them apart.\\
This is the starting point of this work. Here we develop a (mathematically grounded) framework to characterize graph symmetries which is less restrictive --and therefore, more expressive-- than the traditional one, allowing us to {\it count}, rather than to optimize, the permutations (labellings) that leave a network invariant up to a tolerance $\epsilon$, and so refine the notion of the set of automorphisms of a graph. We say that a permutation leaves the adjacency matrix \textit{$\epsilon$-invariant} if its \textit{energy},  $||A - P_\pi A P_\pi^T||^2_F/(n(n-1))$, is smaller than or equal to $\epsilon$. Symmetries of this kind emerge, for example, in networks which were initially symmetric but have been slightly perturbed, contaminated with noise or incorrectly estimated (e.g. missing links).\\
To make this approach computationally tractable, we also introduce a branch and bound algorithm which allows to count and obtain the $\epsilon$-automorphism set up to a certain tolerance $\epsilon$ for reasonably large networks. Our analysis then starts by proving that, for large networks, the energy of almost all permutations concentrates around its mean --$2\rho(1-\rho)$ for simple graphs--, so that the relevant information on approximate symmetries really lies in the graph-specific left tail of that distribution. Using suitable null models, we then show that perturbed symmetric networks can be distinguished from random ones in terms of their $\epsilon$-symmetries, and find that several empirical networks previously classified as purely asymmetric display statistically significant amounts of approximate symmetries. Finally we show that such approximate symmetries also play an important role on the signature of collective dynamics running on top of the networks. Concretely,  we show that the partitions of the vertex set obtained with our framework --what we call the $\epsilon$-orbits-- can predict, to some extent, cluster synchronization even in networks without exact symmetries.

\medskip 
The rest of the paper is organized as follows. In Section~\ref{sec:framework} we first recall the main ingredients of the traditional framework of graph symmetries, and then introduce our approximate symmetry framework, including the notions of the energy of a permutation, the $\epsilon$-automorphism set and the $\epsilon$-orbits, together with Lemma~\ref{labeling invariance}, which guarantees that all our observables are label-independent. These objects are then illustrated on the Krackhardt kite graph, and the section closes with the metrics used to characterize and compare approximate symmetries. Section~\ref{sec: algorithm} describes our branch and bound algorithm, which makes the analysis of real-world networks feasible. Section~\ref{sec:results} contains our key results: the first two subsections present the analytical results of a concentration of measure transition (mainly through Lemmas~\ref{Mean energy},~\ref{variance energy} and~\ref{Concentration}). The third and fourth subsections provide a validation of the framework on synthetic network models (perturbed ring and Watts--Strogatz graphs). The fifth subsection analyzes empirical networks against degree-preserving null models, and finally the sixth subsection explores the connection between $\epsilon$-orbits and cluster synchronization. We close the paper in Section~\ref{sec:discussion} which summarizes our conclusions and outlines future lines of research. Formal proofs of all the Lemmas and other supplementary materials are relegated to three appendices.

\section{Approximate Symmetry Framework}
\label{sec:framework}

\subsection{Preliminaries: classical symmetry}
Let $X=(V,E)$ be an unweighted graph with $n=|V|$ vertices, $m=|E|$ edges and adjacency matrix $A$ under some labelling. A relabelling/permutation $\pi\in \mathrm{Sym(V)}$ of the vertex set yields $A_\pi=P_\pi A P_\pi^T$. Here, $P_\pi$ is the permutation matrix,

\begin{equation} \label{Eq: Pemutation matrix}
    P_\pi = (p_{ij}), \quad 
p_{ij} =
\begin{cases}
1, & \pi(j)=i \\
0 & \text{otherwise},
\end{cases}
\end{equation}
and $A_\pi$ is the adjacency matrix associated to the relabelling $\pi$ . Since there exist $n!$ possible relabellings of a given labelled graph, the unlabeled graph is understood as the set of those different resulting adjacency matrices --known as the isomorphism class $[X]$-- rather than to a single one.

\noindent The permutations leaving the adjacency matrix invariant --i.e. $\forall\pi$ such that $A=P_\pi A P_\pi^T=A_\pi$-- are graph automorphisms, and the set of those automorphisms form the automorphism group $\mathrm{Aut}(X)$. Formally,
\begin{equation}\label{Eq. Automorphism Group}
\mathrm{Aut}(X)=\{\pi\in\mathrm{Sym}(V):A=P_\pi A P_\pi^T\}. 
\end{equation}
Due to the group structure of the set of automorphisms, we can apply the Orbit-Stabilizer Theorem \cite{GodsilRoyle2001},
\begin{equation}\label{Eq: Orbit-Stabilizer Theorem}
|\mathrm{Aut}(X)|=\frac{n!}{|[X]|},
\end{equation}
and so assess that the size of the automorphism group $|\mathrm{Aut}(X)|$ is a property of the unlabelled graph, and not of a concrete labelling. In other words, $|\mathrm{Aut}(X)|$ is the same regardless of the original node labelling that induced the adjacency matrix $A$. This observable, $|\mathrm{Aut}(X)|$, is the typical quantity used to characterize the symmetries of a given graph.

\noindent On the other hand, the so-called {\it orbits} of the vertices of the graph under the action of $\mathrm{Aut}(X)$ --which partition the vertex set into classes of vertices-- are also used to understand the structure of a given network, since vertices belonging to the same orbit are structurally equivalent.

\noindent All these concepts can be naturally extended to weighted networks.\\

\noindent Now, while authors in \cite{ball2018} have shown that a large amount of real-world complex networks are symmetric --i.e. the cardinality of their automorphism group is larger than one--, they also demonstrate that there are a considerable number of networks in which such symmetry is not detected, and that, in several cases where it does appear, the group’s size is very small.
This is expected since the concept of symmetry is a highly restrictive one. Small perturbations of a symmetric graph, or even \textit{noise} contamination --arising from the measurement process or the network’s construction itself that can involve the addition or removal of nodes or links-- easily breaks and removes any existing symmetry. 
Furthermore, when weighted networks are considered, the condition for the existence of a graph symmetry becomes even more restrictive, since not only must the structure be preserved, but also the weights associated with the connections. All in all, the classical notion of graph symmetry is too restrictive to capture the amount of symmetry present in real networks.

\subsection{Approximate symmetries}

To bridge this gap, we now introduce a new mathematical framework that allows us to capture approximate symmetries, based on the notion of $\epsilon$-invariance. For a given $\epsilon\geq0$, we say that a given permutation $\pi$ leaves the adjacency matrix $\epsilon$-invariant if $||A-P_{\pi}AP_{\pi}^{T}||^2_{F}/(n(n-1))\leq \epsilon$, where $||\cdot||_F$ is the Frobenius norm. For $\epsilon= 0$, this metric boils down to the strict notion of a graph automorphism, and for $\epsilon>0$, it assesses whether the number of link {\it mismatches} \footnote{When considering weighted networks the notion of mismatch loses meaning, so we directly compare the weights.} between a graph's adjacency matrix and the one obtained after a vertex set permutation (divided by $n(n-1)$) is, at most, $\epsilon$. This new metric therefore provides a parametric way of assessing approximate symmetries in terms of a scale parameter $\epsilon$.

\medskip \noindent Let us now introduce some key definitions. 

\begin{definition}\label{energy} 
    
The \textbf{energy} of a permutation $\pi$, $\alpha(\pi)$, is defined as
\begin{equation}
   \alpha(\pi)=\frac{||A-P_\pi A P^T_\pi||_F^2}{n(n-1)}=\frac{\sum_{i,j}{[A_{ij}-A_{\pi(i)\pi(j)}]^2}}{n(n-1)}.
\label{eq:alpha} 
\end{equation}
\end{definition} 

\noindent This quantity measures the deviation of the adjacency matrix $P_\pi A P^T_\pi$ of the relabeled graph from the original $A$. Exact automorphisms are precisely the zero-energy configurations, while approximate automorphisms correspond to low-energy configurations. The terminology \textit{energy} is justified because $\alpha$ is a nonnegative quadratic functional measuring displacement from the symmetric state, analogous to elastic energies and other symmetry-breaking energies used throughout physics.

\noindent For simple graphs, $\alpha(\pi)=4c/n(n-1)\in[0,1]$ while for directed unweighted graphs $\alpha(\pi)=2c/n(n-1)\in[0,1]$ --where $c$ is the number of edges that are in the edge set associated to $A$, and not in the edge set associated to $P_\pi A P^T_\pi$-- and so the difference between consecutive energies is quantized as $\delta\alpha=4(2)/n(n-1)$. In the case of weighted graphs the energy is also quantized, but it depends on the weight's sequence.

\begin{definition}\label{falpha} We define
\textbf{$f(\epsilon)$} as the number of permutations with energy $\epsilon$ divided by the total number of permutations $n!$,
\[
f(\epsilon)=\frac{\Big\lvert\{\pi\in \mathrm{Sym}(V):\alpha(\pi)=\epsilon\}\Big\rvert}{n!}.
\]
\end{definition} 

\medskip \noindent From the previous definition, we can understand $f(\epsilon)$ as the probability mass function associated with a random variable that measures the probability of finding a permutation with energy $\epsilon$ by sampling uniformly at random from the entire permutation set $\mathrm{Sym}(V)$, $f(\epsilon)=\mathbb{P}\big(\alpha(\pi)=\epsilon\big)$.

\begin{definition}\label{epsaut} 
The \textbf{$\epsilon$-automorphism set} of a labeled graph $X$ with adjacency matrix $A$ is: 
\begin{equation}
   \mathrm{Aut}_{\epsilon}(X)=\{\pi \in \mathrm{Sym}(V): \alpha(\pi) \leq\epsilon\}, \label{eq:epsilon-aut}
\end{equation}
\end{definition} 

\medskip \noindent Then, $\mathrm{Aut}_{\epsilon}(X)$ contains all the possible permutations of $X$ that have an energy smaller than or equal to $\epsilon$. And so this means that understanding the object $\mathrm{Aut}_{\epsilon}(X)$ amounts to understanding how the energy is distributed across the permutation set.

\medskip
\noindent Naturally, the number of approximate symmetries below certain $\epsilon$-tolerance is the cardinality of the $\epsilon$-automorphisms set. In fact, $|\mathrm{Aut}_\epsilon(X)|=n!\,F(\epsilon)$, where $F(\epsilon)=\sum_{\alpha\le\epsilon}f(\alpha)=\mathbb{P}\big(\alpha(\pi)\le\epsilon\big)$ is the cumulative distribution function of the energy.

\noindent Finally, note that $|\mathrm{Aut}_{\epsilon}(X)|$ --since it is nothing but a function of a scalar times a cumulative distribution-- goes from $|\mathrm{Aut}(X)|$ to $n!$, increasing monotonically with $\epsilon$.

\medskip \noindent
Intuitively, it might seem, a priori, that $|\mathrm{Aut}_{\epsilon}(X)|$ might depend on the initial labelling of the graph $X$, i.e. on $A$. If this were the case, this would imply that the number of $\epsilon$-invariant node permutations would be a metric which depends on the specific $A$. Importantly, as we state below (and prove in the Appendix \ref{AppA}), this is not the case, and it turns out that $|\mathrm{Aut}_{\epsilon}(X)|$ is indeed independent of the concrete labelling giving back $A$, and is thus a property of the (unlabeled) graph $X$ rather than of the specific adjacency matrix $A$.

\medskip 
\noindent \textbf{Lemma 1}.\label{labeling invariance} 
\textbf{(Relabelling invariance)} {\it Let $X$ be a labeled graph with adjacency matrix A and consider an arbitrary permutation of labels
in $V$, realized by a permutation $\sigma \in \mathrm{Sym}(V)$, that maps $X$ into the isomorphic graph $X'(V,E')$, with adjacency matrix $A'=P_{\sigma}AP_{\sigma}^T$. Then $\mathrm{Aut}_{\epsilon}(X)=\sigma^{-1} \mathrm{Aut}_{\epsilon}(X')\sigma$ and, in particular, $|\mathrm{Aut}_{\epsilon}(X)|=|\mathrm{Aut}_{\epsilon}(X')|$.}

\medskip \noindent
The previous Lemma shows that the notion of $\epsilon$-automorphisms is invariant under relabelling the graph. In fact, for any two labellings $L$ and $L'$ of a given graph $X$, the corresponding $\epsilon$-automorphism sets are essentially the same, up to a relabelling of the nodes, and in particular they have the same size. This means that $\mathrm{Aut}_{\epsilon}(X)$ reflects a property of the graph itself. 

\noindent However, unlike the automorphism set $\mathrm{Aut}(X)$, $\mathrm{Aut}_{\epsilon}(X)$ does not generally form a group under the composition, and so that is the reason for talking about approximate symmetries. Although $\mathrm{Aut}_{\epsilon}(X)$ contains the identity and the inverse of each of its elements, and fulfills associativity, it is not closed under composition: combining two $\epsilon$-automorphisms may produce a larger error, so the result may no longer satisfy the $\epsilon$-tolerance. In fact, by the triangle inequality for the Frobenius norm, if $\alpha(\pi_1)\le\epsilon_1$ and $\alpha(\pi_2)\le\epsilon_2$ then $\alpha(\pi_1\circ \pi_2)\le(\sqrt{\epsilon_1}+\sqrt{\epsilon_2})^2$, so the composition of two $\epsilon$-automorphisms is only guaranteed to be a $4\epsilon$-automorphism. Thus, $\mathrm{Aut}_{\epsilon}(X)$ should be understood as a relaxed notion of symmetry rather than a strict algebraic structure, and that is why we call it the $\epsilon$-automorphism {\it set}.


\medskip \noindent
Despite the loss of group structure, we can also extend the concept of {\it orbits} to our framework of approximate symmetries, allowing us to partition the node set into classes of vertices, which now will depend on $\epsilon$:

\begin{definition}\label{epsorb}
Two vertices $i$ and $j$ are said to belong to the same $\epsilon$-\textbf{orbit} if there exists a composition of $\epsilon$-automorphisms mapping $i$ to $j$.
\end{definition}

\noindent The $\epsilon$-orbits are transitive by definition, although the $\epsilon$-automorphism set with the composition is not: if we have that there exists an $\epsilon$-automorphism mapping $i$ into $j$, and another mapping $j$ into $k$, there might not exist any $\epsilon$-automorphism mapping $i$ to $k$. However, by our definition, $i$, $j$ and $k$ belong to the same $\epsilon$-orbit, even if no single $\epsilon$-automorphism maps $i$ to $k$.\\
Note that the number of $\epsilon$-orbits decreases monotonically and vertices belong always to orbits greater or equal in size as $\epsilon$ increases, so it goes from the number of exact orbits to one single orbit. Thus we can understand this process of computing orbits, while increasing the $\epsilon$-tolerance, as a sort of hierarchical clustering (all this is illustrated in the next subsection).\\
On the other hand, we can see the process of merging the approximated orbits as a percolation process, where every $\epsilon$-orbit is a connected component --disconnected from the rest of the orbits--, and so as increasing the $\epsilon$-tolerance the size of the giant connected component increases.\\
In the case of exact orbits, we can consider vertices belonging to the same orbit as structurally equivalent; with the notion of approximate symmetries, the $\epsilon$-orbits obtained relate vertices that can be approximately structurally equivalent. 

\medskip \noindent
As can be seen, the new notion of approximate symmetries introduced above extends in a natural way the traditional, exact one. We consider the $\epsilon$-automorphism set as a relaxation of the classical definition, capturing those approximate symmetries differing less than the tolerance $\epsilon$. In contrast to Liu \cite{Liu2020} and Pidnebesna et al. \cite{Pidnebesna2025} we explore all possible `good' permutations, i.e. our intention is not just to find the permutation that gives the smallest, non-zero mismatch, but to count throughout the entire bulk of candidates to approximate symmetries. In addition, we extend the notion of orbits to approximate symmetries, differently from Rosell-Tarragó and Díaz-Guilera \cite{quasisymmetries} did, focusing on the structure, obtaining a partition of the vertex set for every given tolerance. 
\medskip \noindent

\subsection{Illustration}
\begin{figure*}[t]
  \centering
  \includegraphics[width=0.9\textwidth]{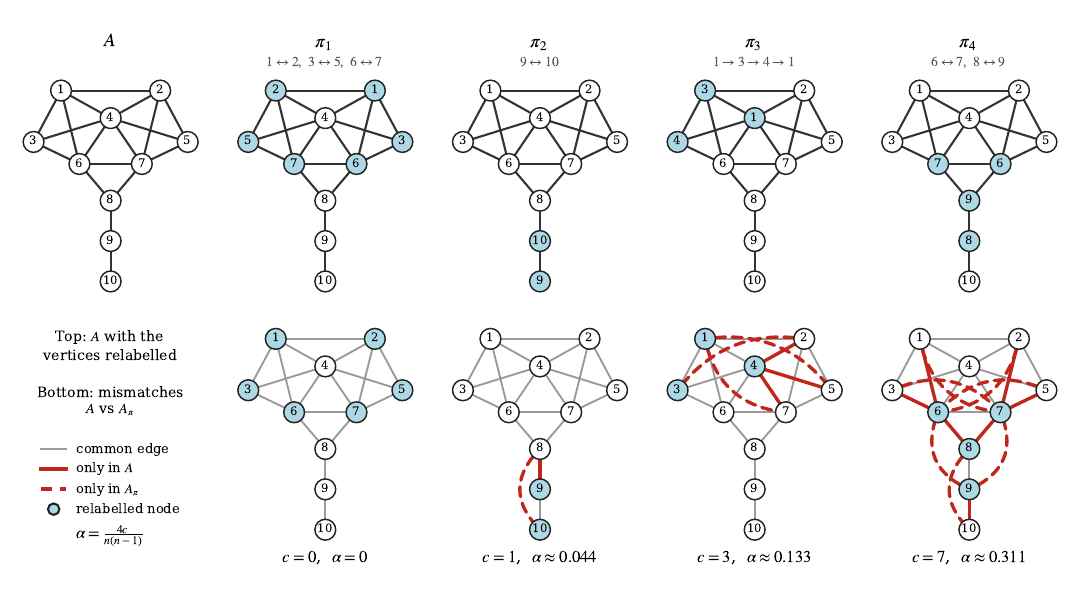}
  \caption{\textbf{Approximate symmetries of the Krackhardt kite graph}.
  \emph{Top:} the original graph with an arbitrary labelling and four relabellings $\pi_k$; each node keeps its position and shows its new label $\pi_k(v)$ (relabelled nodes are highlighted). Mappings: $\pi_1=(1\leftrightarrow2,\,3\leftrightarrow5,\,6\leftrightarrow7)$, $\pi_2=(9\leftrightarrow10)$, $\pi_3=(1\to3\to4\to1)$, $\pi_4=(6\leftrightarrow7,\,8\leftrightarrow9)$.
  \emph{Bottom:} comparison of $A$ with $A_\pi=P_\pi A P_\pi^{T}$; grey edges are preserved in both $A$ and $A_\pi$, solid red edges are in $A$ but not in $A_\pi$, and dashed red edges are in $A_\pi$ but not in $A$. Here $c$ is the number of edges of $A$ lost by the relabelling and $\alpha(\pi)=4c/[n(n-1)]$.}
  \label{fig:ExampleAutomorphisms}
\end{figure*}

In order to understand better this notion of approximate symmetries, let us present an example. Consider the Krackhardt Kite Graph, see Fig. \ref{fig:ExampleAutomorphisms}, which has $n=10$ vertices and $m=18$ edges. We take four relabellings $\pi_1,\pi_2,\pi_3,\pi_4$ and, for each of them, we compare the original adjacency matrix $A$ with the one obtained after relabelling, $A_\pi=P_\pi A P_\pi^{T}$. Since a relabelling sends every edge $\{a,b\}$ to $\{\pi(a),\pi(b)\}$, the same graph with the new labels $\pi(v)$ have edges that are no longer where they used to be. If $c$ denotes the number of edges of $A$ that are not edges of $A_\pi$, then for an undirected graph with $n=10$ the energy reads $\alpha(\pi)=4c/[n(n-1)]=2c/45$.

\noindent The permutation $\pi_1$ exchanges the pairs of vertices that are structurally equivalent in the graph, so that no edge changes ($c=0$, $\alpha=0$): this is an exact automorphism, and it is the only non-trivial one for this network. The permutation $\pi_2$ merely swaps the two vertices of the tail, which breaks a single edge ($c=1$, $\alpha\approx0.044$); according to the classical definition it is not an automorphism, but its energy is the minimum possible (omitting exact automorphisms). The permutations $\pi_3$ and $\pi_4$ are worse relabellings, with $c=3$ ($\alpha\approx0.133$) and $c=7$ ($\alpha\approx0.311$), respectively. Consequently, whether a given $\pi$ is regarded as an approximate symmetry depends on the tolerance: for $\epsilon=0$ only $\pi_1$ (and the identity) hold, for $\epsilon=0.05$ also $\pi_2$ does, for $\epsilon=0.15$ also $\pi_3$, and $\pi_4$ only enters for $\epsilon\ge0.311$. Note that these values are properties of the graph and not of the original adjacency matrix $A$: if we relabel the vertices of the graph and the permutations beforehand to produce a different $A$, the same set of values of $\alpha$ is obtained (see Lemma \ref{labeling invariance}).


\begin{figure}[h]
    \centering
    \includegraphics[width=0.54\linewidth]{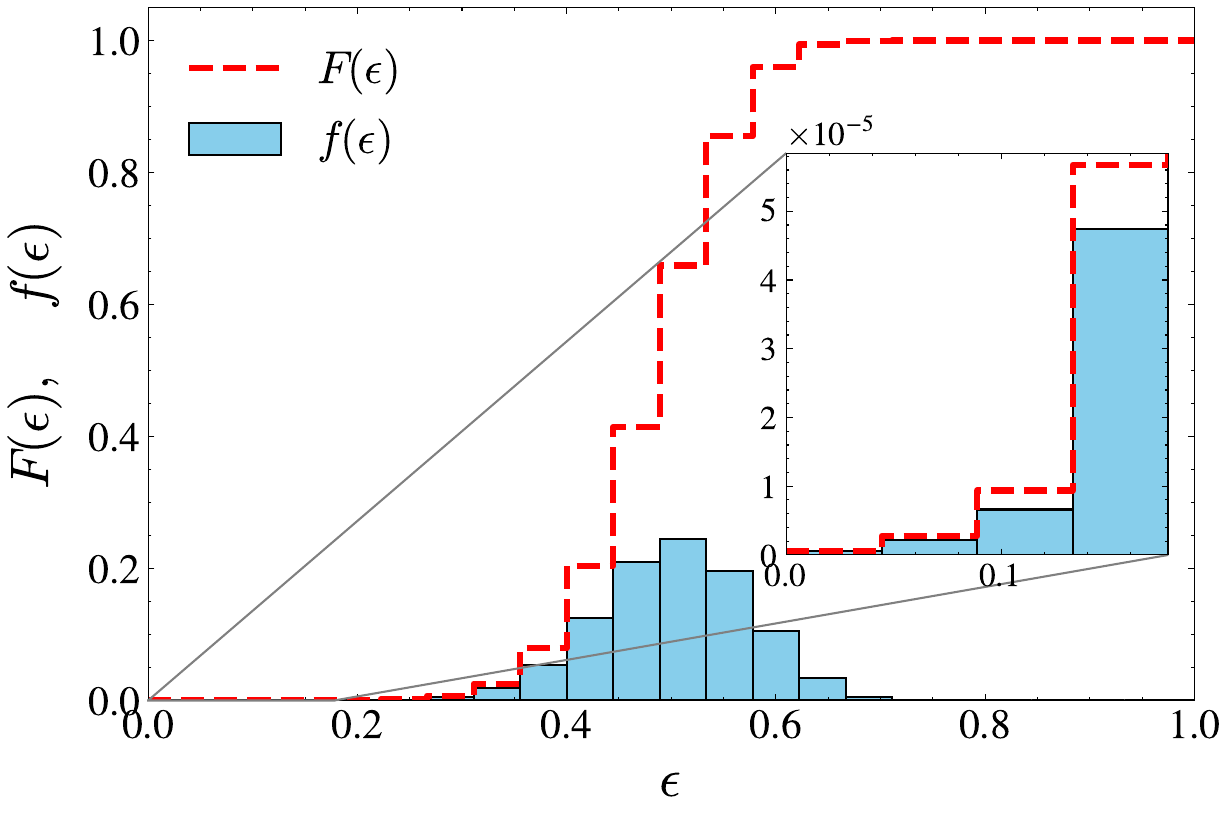}
    \includegraphics[width=0.39\linewidth]{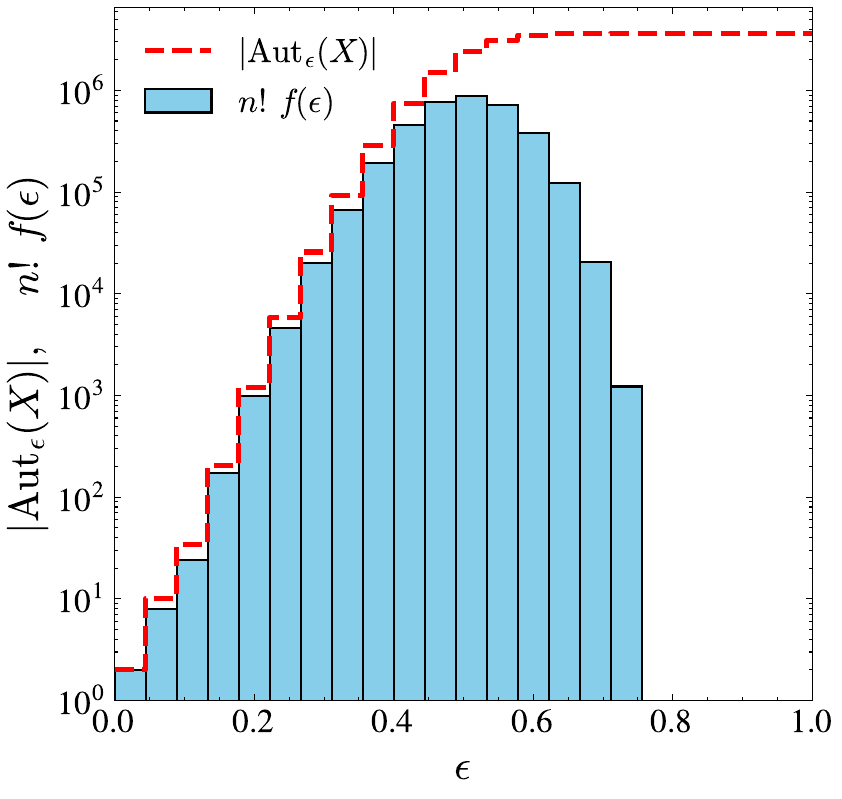}
    \caption{(Left panel): Probability mass function $f(\epsilon)$ and cumulative distribution function $F(\epsilon)$ for the Krackhardt Kite Graph (Fig. \ref{fig:ExampleAutomorphisms}). The zoom illustrates these functions for values of $\epsilon$ close to zero. (Right panel): $\epsilon$-automorphism set and number of permutations lying in the bin $\epsilon$ as a function of $\epsilon$, in semi-log scale, for the Krackhardt Kite Graph (Fig.~\ref{fig:ExampleAutomorphisms}).}
    \label{fig:histcdf}
\end{figure}

\medskip \noindent
Let us now compute the energy of all the $n!=10!=3\,628\,800$ permutations of the graph. The distribution of energies $f(\epsilon)$, together with its cumulative distribution function $F(\epsilon)$, is shown in the left panel of Fig.~\ref{fig:histcdf}, while the right panel displays, in semi-log scale, the size of the $\epsilon$-automorphism set and the number of permutations lying at energy $\epsilon$. Recall that $|\mathrm{Aut}_{\epsilon}(X)|=n!\,F(\epsilon)$ and that the number of permutations lying in the bin $\epsilon$ is $n!\,f(\epsilon)$, so both plots are largely equivalent, although it is useful to present both of them in order to understand the concepts.

\medskip \noindent
The distribution $f(\epsilon)$ has an approximately Gaussian shape, with a peak at $\epsilon\approx 0.49$, which corresponds to $11$ mismatches between the original labelled graph and its image under a permutation. Hence, a typical relabelling is far from being an exact automorphism. The highest energy found is $\alpha\approx 0.71$ ($16$ mismatches), while the lowest is $\alpha=0$ ($0$ mismatches). Although the distribution has no heavy tail towards $1$, it does have one towards $0$: the bins close to zero are not empty, but much smaller than the intermediate ones. For $0$ mismatches, where symmetries are exact, there are $2$ permutations (the identity and $\pi_1$), while for $1$, $2$ and $3$ mismatches we found $8$, $24$ and $172$ permutations in the respective bin. Equivalently, $|\mathrm{Aut}_\epsilon(X)|=2,\,10,\,34$ and $206$ for $\epsilon=0,\,0.0444,\,0.0889$ and $0.1333$: tolerating just $3$ mismatches multiplies the number of symmetries by two orders of magnitude. The permutations of the previous example lie precisely in this tail: $\pi_1$ is one of the $2$ exact symmetries, $\pi_2$ one of the $8$ permutations with one mismatch, $\pi_3$ one of the $172$ with three, and even $\pi_4$, with $7$ mismatches ($\alpha\approx0.311$), is much better than a typical relabelling.

\medskip \noindent
According to the theory, $|\mathrm{Aut}_{\epsilon}(X)|$ increases monotonically from $|\mathrm{Aut}(X)|$ to $n!$, and consequently $F(\epsilon)$ goes from $|\mathrm{Aut}(X)|/n!$ to $1$. A notable feature is that $|\mathrm{Aut}_{\epsilon}(X)|$ appears to grow exponentially with $\epsilon$, as suggested by the linear behaviour --up to the peak of $n!f(\alpha)$-- in the semi-log plot.

\begin{figure*}[t]
    \centering
    \includegraphics[width=0.75\textwidth]{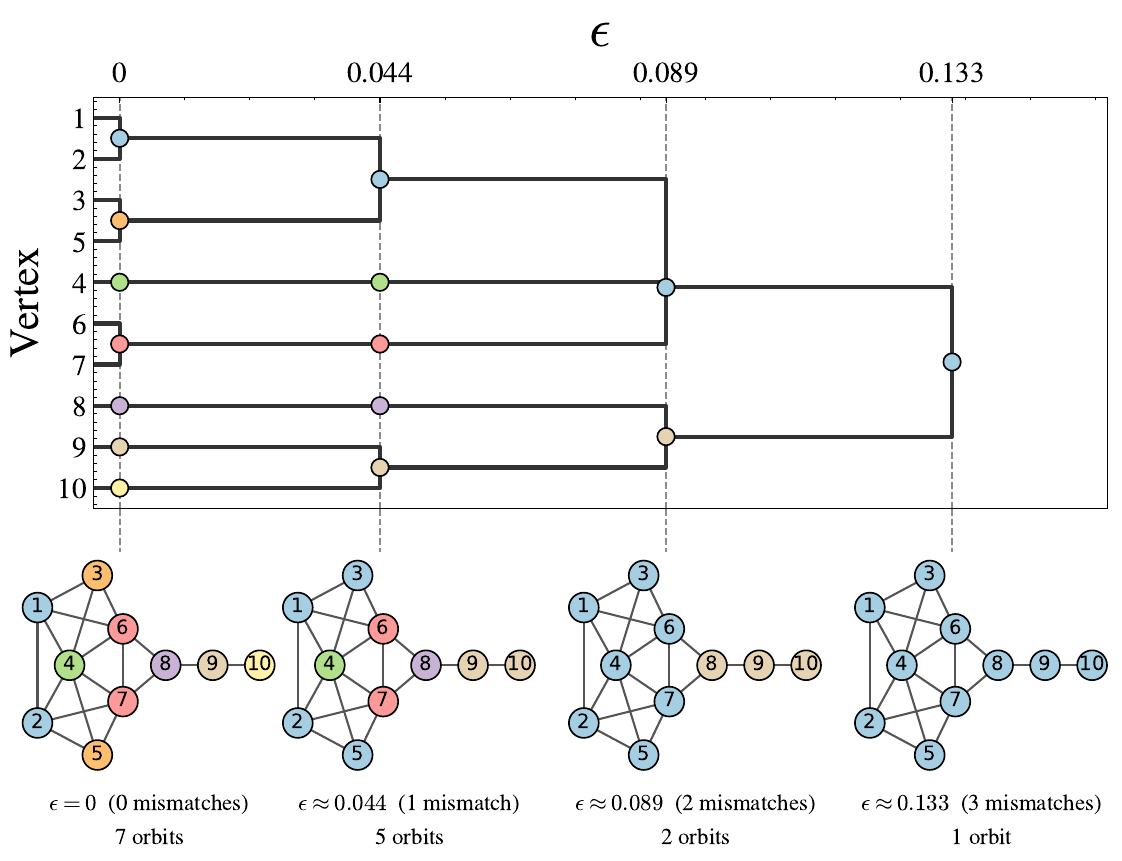}
    \caption{$\epsilon$-orbits of the Krackhardt Kite Graph (Fig.~\ref{fig:ExampleAutomorphisms}) and their dendrogram. \emph{Top:} dendrogram of the hierarchical clustering produced by the $\epsilon$-orbits as the tolerance increases; the horizontal axis is $\epsilon$ and each row is a vertex. \emph{Bottom:} the graph at the values $\epsilon=0$, $\epsilon\approx0.044$, $\epsilon\approx0.089$ and $\epsilon\geq0.133$, which correspond to $0$, $1$, $2$ and $3$ or more mismatches. Nodes with the same color belong to the same $\epsilon$-orbit, and the colored dots on the dendrogram mark the same orbits at the tolerance at which they are cut (dashed lines).}
    \label{fig:orbits}
\end{figure*}

\medskip \noindent
Figure~\ref{fig:orbits} shows the $\epsilon$-orbits of the Krackhardt Kite Graph for different values of the $\epsilon$-tolerance (bottom) together with the hierarchical clustering they induce (top).

\noindent For $\epsilon=0$ we recover the exact orbits of the graph, which partition the vertex set into
\[
O_0=\{\{1,2\},\{3,5\},\{4\},\{6,7\},\{8\},\{9\},\{10\}\}.
\]
As we add a tolerance of $1$ mismatch ($\epsilon\approx0.044$), the orbits $\{1,2\}$ and $\{3,5\}$ merge, as well as vertices $9$ and $10$. For $2$ mismatches allowed ($\epsilon\approx0.089$), we find that the nodes partition in two orbits, $\{1,\dots,7\}$ and $\{8,9,10\}$, while by allowing $3$ or more mismatches ($\epsilon\geq0.133$) all vertices form a single orbit.\\
According to the theory, we can see how the number of orbits gets reduced monotonically while increasing the $\epsilon$-tolerance, until only one remains, and how the size of them always increases. On the other hand, the dendrogram shows how as we increase the $\epsilon$-tolerance, the clustering becomes broader, because of the relaxation of the notion of approximate symmetry.

\medskip \noindent

\subsection{Metrics to capture approximate symmetries}

In order to compare (strict) symmetries for networks with different number of nodes, authors from \cite{MacArthur2006} defined $\beta(X)$ as
\[
\beta(X)=\bigg[\frac{|\mathrm{Aut}(X)|}{n!}\bigg]^{\frac{1}{n}}=|[X]|^{-\frac{1}{n}}.
\]
which measures the symmetry relative to the size of the isomorphism class -- i.e. the number of different adjacency matrices. The larger $|[X]|$, the smaller $\beta$, and so the graph exhibits less symmetry. 
Here we extend this metric to our realm of approximate symmetries by changing $|\mathrm{Aut}(X)|$ for $|\mathrm{Aut}_{\epsilon}(X)|$ and thus define
\begin{equation}
\label{beta}
  \beta_{\epsilon}(X)=\bigg[\frac{|\mathrm{Aut}_{\epsilon}(X)|}{n!}\bigg]^{\frac{1}{n}}=F(\epsilon)^{\frac{1}{n}},  
\end{equation}
which corresponds to rescaling the CDF $F(\epsilon)$ by taking the $1/n$-th root, giving more weight to the part of the curve where $\epsilon\to 0$ \footnote{Note that the authors from \cite{Xiao2007} defined another metric, $\gamma_X$, based on the number and the cardinality of the orbits partition $V$. This can easily be extended as well to the case of approximate symmetries, but for the purpose of this work, it is sufficient to define $\beta_\epsilon(X)$.}.\\

Note that all our metrics depend on the $\epsilon$-tolerance, so instead of single values we obtain curves. We therefore introduce the \textit{$\epsilon$-automorphism curve}, defined as $|\mathrm{Aut}_{\epsilon}(X)|$ as a function of $\epsilon$, and, in the same way, the \textit{$\epsilon$-beta curve}, defined as $\beta_\epsilon(X)$ as a function of $\epsilon$.

\medskip \noindent
Finally, we introduce the \textit{Area Under the Curve (AUC)}, defined as the integral of one of these curves from $0$ up to a given tolerance $\epsilon$. Its objective is to summarize the approximate symmetries of a network in a single scalar, so that different networks can be compared. In practice, we integrate the $\epsilon$-beta curve rather than the $\epsilon$-automorphism one. The reason is that $|\mathrm{Aut}_\epsilon(X)|$ grows from $|\mathrm{Aut}(X)|$ up to $n!$, so its integral would be completely determined by the plateau at large $\epsilon$. The $\beta_\epsilon$ transformation instead maps the curve into $[0,1]$ and gives more weight to the region close to $\epsilon=0$, the part where the real approximate symmetries occur, as we will explain in the Results Section \ref{sec:results}. Naturally, the larger the AUC, the more residual symmetry the network exhibits.

\medskip \noindent 

\section{Algorithms to compute approximate symmetries}
\label{sec: algorithm}

Computing (i.e. counting) the number of symmetries of a graph --and, as a consequence, the number of approximate symmetries-- is in general very computationally expensive. This has indeed been a field of research with a lot of activity in the last decades: there exists a large number of works proposing algorithms that avoid the (brute force) strategy of evaluating the $n!$ possible permutations of the vertex labels in order to exhaustively look for graph automorphisms. Classical examples include well-known software such as \texttt{Nauty}, \texttt{Traces} or \texttt{Bliss}, and the reader interested in computing exact symmetries can refer to McKay and Piperno \cite{mckay2014practical}. These algorithms rely on the exactness of the symmetry, and so they cannot be directly adapted to count approximate symmetries, where some mismatches are tolerated. For this reason we developed, from scratch, a \textit{Branch and Bound} algorithm.

\medskip \noindent {\bf Branch and Bound--}
The naive approach, which we use as a benchmark, computes the energy of each of the $n!$ permutations, and thus can only be used in small networks, where the number of nodes $n\lesssim 15$. Instead, in the Branch and Bound algorithm we permute the vertices gradually, i.e. vertex by vertex, and we discard those branches (permutations) whose energy is already guaranteed to exceed a certain tolerance $\epsilon$, without having to explore the energy associated to each vertex relabelling. To perform this, at every step we compute lower bounds for the energy of any permutation that can be obtained from the partial relabelling: if this lower bound is larger than $\epsilon$, no relabelling with that partial relabelling can be an $\epsilon$-automorphism and the whole branch is discarded. We use two independent bounds, one based on the degree (or the strength, for weighted networks) of the vertices and another one based on the adjacency. For the sake of readability, details as well as the Lemmas (and their proofs) that substantiate the validity of these bounds are relegated to the Appendix \ref{App:Branch}. Since the bounds never exceed the true energy, no $\epsilon$-automorphism is lost, and so the algorithm is exact. Therefore, we obtain $\mathrm{Aut}_\epsilon(X)$ and the $\epsilon$-orbits from $0$ to the corresponding $\epsilon$, which in unweighted graphs can be associated to the number of mismatches allowed.

\begin{figure}[h]
    \centering
    \includegraphics[width=0.45\linewidth]{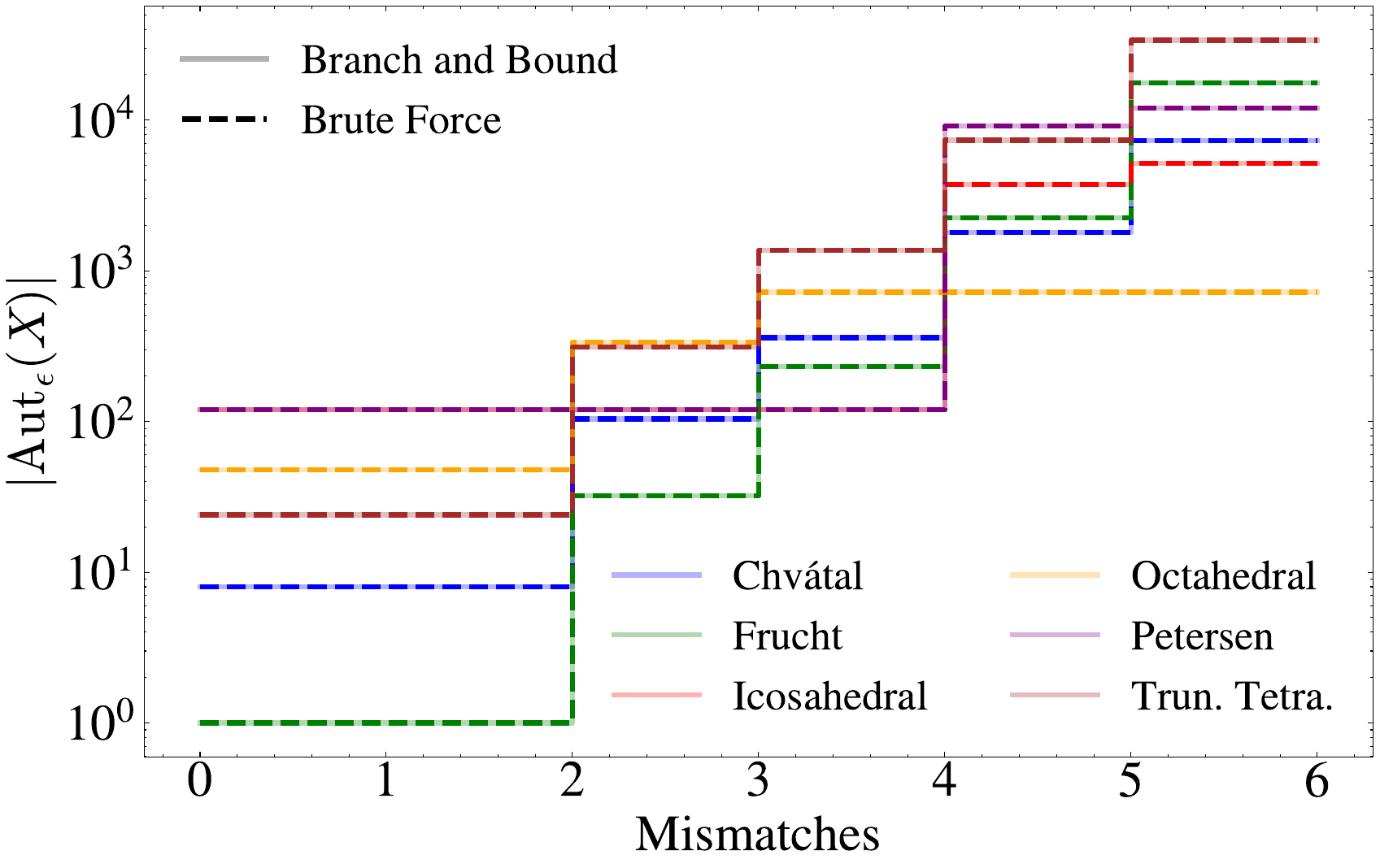}
    \includegraphics[width=0.45\linewidth]{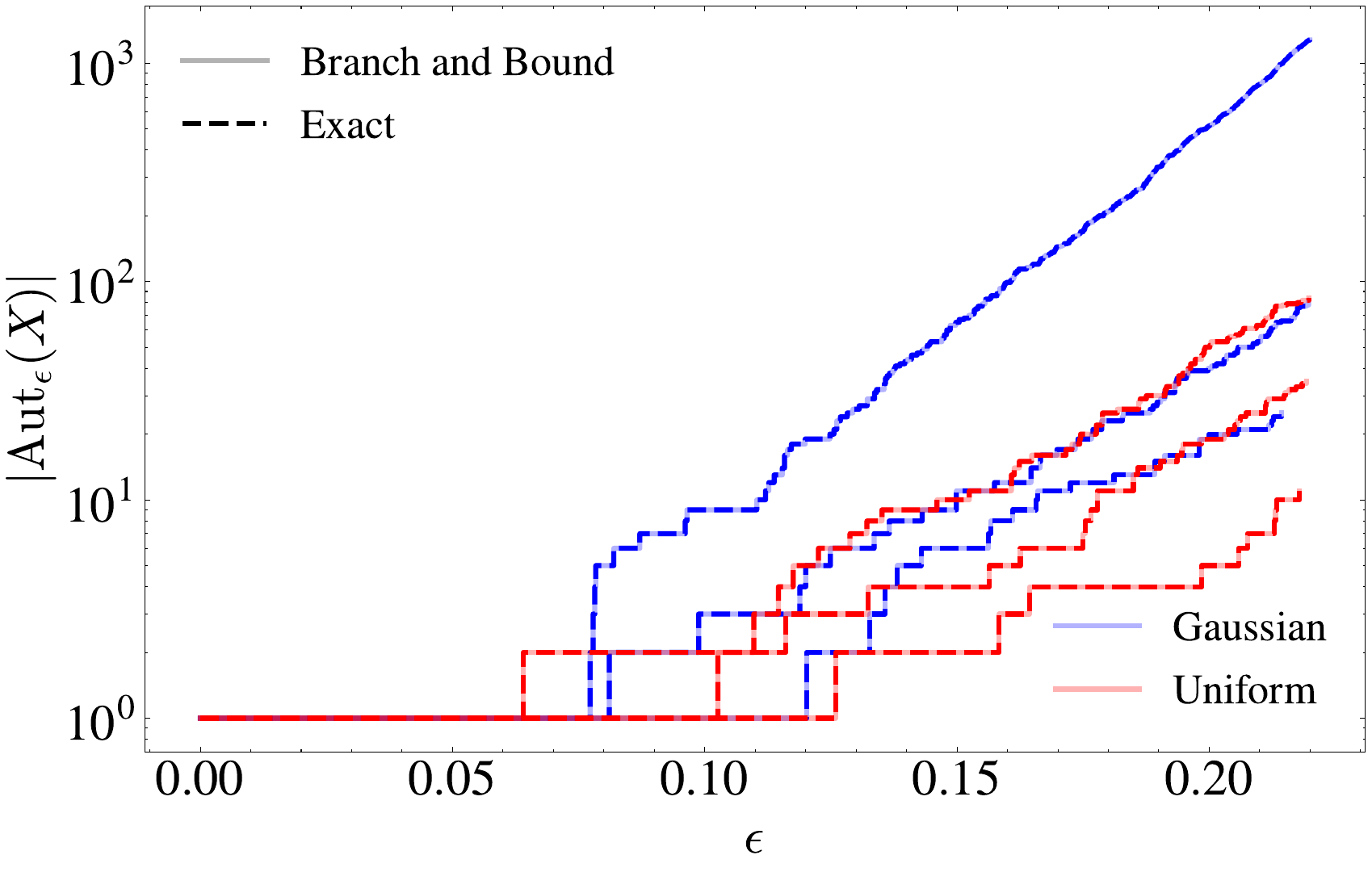}
    \caption{(Left Panel): $|\mathrm{Aut}_\epsilon(X)|$ as a function of the number of allowed mismatches (with $\epsilon=4c/(n(n-1))$, where c is the number of mismatches), computed with the branch and bound (solid) and brute force (dashed) algorithm. All the graphs come from the library \texttt{Graphs.jl} \cite{graphs2021}. (Right Panel) Same as left panel but now the x-axis is the $\epsilon$-tolerance, since the graphs evaluated are directed and weighted. We present 3 realizations of a graph with an adjacency matrix of uniform entries between $(0,2)$ and 3 with Gaussian entries $\mathcal{N}(1,0.5)$.}
    \label{fig:benchmarks}
\end{figure}

\medskip\noindent For illustration, Figure~\ref{fig:benchmarks} shows, for a variety of graphs, how the $\epsilon$-automorphism curve obtained with the branch and bound algorithm (solid lines) matches the curves computed with a brute force algorithm (dashed lines). Table \ref{tab:bench_times} reports the elapsed time\footnote{Computed in a standard laptop (CPU: Intel(R) Core(TM) Ultra 7 155H; RAM: 32GB RAM LPDDR5). The concrete times are therefore less important than their relative comparison between both algorithms.} to compute the first six bins (i.e. up to $c=5$ mismatches) or the curve up to $\epsilon=0.22$ with the branch and bound vs the time elapsed for the entire curve with the brute force. As can be observed, except for the octahedral graph, where enumerating all permutations is faster than using the branch and bound --due to the size of the network, $n=6$--, the branch and bound algorithm beats by far the naive approach.

\begin{table}[htb]
  \centering
\begin{tabular}{lcc}
            \toprule
            \textbf{Graph} & \textbf{BB (s)} & \textbf{BF (s)} \\
            \midrule
            Chvátal ($n=12$)              & 0.37 & 239\\
            Frucht ($n=12$)                & 0.81 & 248\\
            Icosahedral ($n=12$)             & 0.36 & 253\\
            Octahedral ($n=6$)            & 0.2 & 0.09\\
            Petersen ($n=10$)            & 0.22 & 1.51\\
            Trunc. Tetra ($n=12$)     & 0.47 & 232\\
            Gaussian $\mathcal{N}(1,0.5)$ ($n=11$) & 0.41(0.23) & 12.1(1.2)\\
            Uniform $\mathrm{U}(0,2)$ ($n=11$) & 0.37(0.13) & 11.5(1.8)\\
            \bottomrule
        \end{tabular}
        \captionof{table}{Computation time comparison between branch and bound (BB) --curve up to 5 mismatches for the graphs of the left panel of Fig.~\ref{fig:benchmarks} and up to $\epsilon=0.22$ for the right panel's graphs-- and brute force (BF) --entire curve. Elapsed times are reported in seconds, using a standard laptop (CPU: Intel(R) Core(TM) Ultra 7 155H; RAM: 32GB RAM LPDDR5). The concrete times are reported for the sake of their relative comparison between both algorithms.}
        \label{tab:bench_times}
        \end{table}

\noindent

\noindent         
We shall comment that our newly developed algorithm --which allows to efficiently compute the $\epsilon$-automorphism curve and orbits for small $\epsilon$-- cannot tell, a priori, how much time it will take for a given network, since pruning efficiency depends on the structure of the network under analysis. Our intuition makes us believe that networks with heterogeneous degree/strength distributions might take less computing time, because of the efficiency of the degree bounds, but this remains a conjecture.\\
Finally, observe that not computing the entire curve (i.e. for all $\epsilon$) might look initially as a drawback, but in fact it is not: as we will show later, the part of the $\epsilon$-automorphism curve containing real information about the approximate symmetries is that one in the vicinity of $\epsilon=0$. Therefore, although this algorithm does not always reduce the $O(n!)$ to polynomial --the number of branches that are discarded depends on the structure of the network--, it is way faster than brute force, and allows us to deal with real-world networks.\\ A Julia implementation of the algorithm is available at \cite{BB_code}.

\section{Results}
\label{sec:results}
In this section we pose and try to respond to several questions which relate to the emergence of $\epsilon$-symmetries as well as their abundance, similarities and differences for both synthetic and real-world networks, and about the shape of the $|\mathrm{Aut}_\epsilon (X)|$ curves. Our exploration uses a mix of analytical/rigorous developments, extensive numerical computations, as well as statistical analysis to examine the statistical significance of the empirical findings.

\subsection{$|Aut_\epsilon(X)|$ shows a (universal) concentration of measure transition}
\label{behavior}
We start by exploring, for different types of networks with different structural properties, how these affect the full $\epsilon$-automorphism curve $|\mathrm{Aut}_\epsilon(X)|$. The network models include four structurally different binary network models and two weighted ones, all with the same number of vertices ($n=11$). The binary models are a regular ring, a Watts--Strogatz (WS) network, a Barab\'asi--Albert (BA) network and an Erd\H{o}s--R\'enyi (ER) network, which correspond to four different wiring mechanisms: a perfect ring, random rewiring of the links of a ring lattice, preferential attachment, and independent random edges, respectively. Additionally, we consider two weighted networks, generated as random matrices whose entries are drawn independently from a uniform distribution $U(0,1)$ and from a Gaussian distribution with mean $1$ and standard deviation $0.5$ $\mathcal{N}(1,0.5)$. 

\begin{figure}[h]
    \centering
    \includegraphics[width=0.45\linewidth]{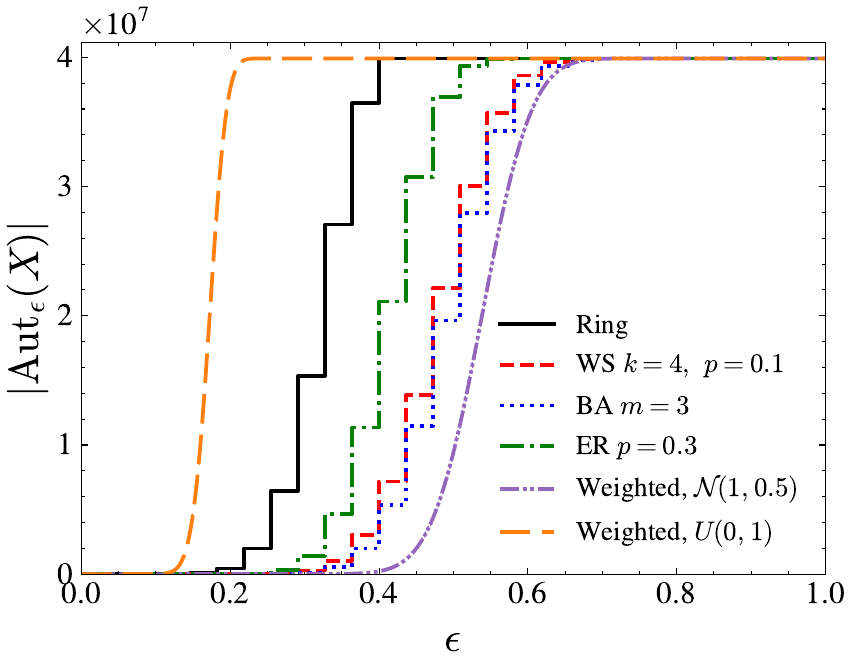}
    \includegraphics[width=0.45\linewidth]{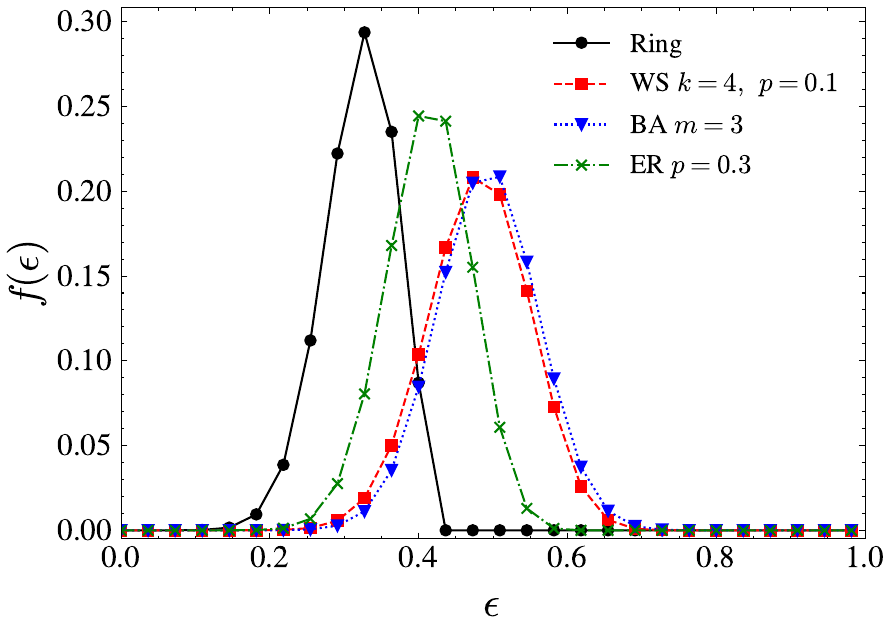}
    \caption{(Left Panel): Curve $|\mathrm{Aut}_\epsilon(X)|$ vs. $\epsilon$. (Right Panel): Probability mass function of the energies $f(\epsilon)$.}
    \label{fig:bvr}
\end{figure}
\medskip \noindent Figure~\ref{fig:bvr} shows $|\mathrm{Aut}_\epsilon(X)|$ (left) and the probability mass function of the energy $f(\epsilon)$ (right) against $\epsilon$ for one realization of each model; since the energies of the weighted networks are weight-dependent typically the only permutations with the same energy are $\pi$ and $\pi^{-1}$, and so $f(\epsilon)$ is shown only for the binary ones. Despite the very different topologies, all six curves share the same qualitative shape: $|\mathrm{Aut}_\epsilon(X)|$ stays close to $|\mathrm{Aut}(X)|$ for small $\epsilon$, increases sharply within a narrow $\epsilon$-window, and saturates at $n!$. This follows from the shape of $f(\epsilon)$, which is approximately Gaussian: since $|\mathrm{Aut}_\epsilon(X)|=n!\,F(\epsilon)$, with $F$ the cumulative distribution of $f$, we observe this step-like behavior. This transition-like behavior reminds us of the concentration of measure phenomenon. While the location and width of the transitions seem different for the different networks, the overall behavior is pretty similar. 

\medskip\noindent
It turns out that this intuition can be made quantitative. Interpreting $\alpha(\pi)$ as a random variable, with $\pi$ drawn uniformly from $\mathrm{Sym}(V)$, we are able to obtain, analytically, for any given graph --directed or undirected, binary or weighted-- its mean and variance, and prove that there exists a concentration of the energy around its mean value when the number of vertices gets large (the proofs of these Lemmas, and the Lemma \ref{variance energy} corresponding to the analytical expression for the variance, are relegated to Appendix \ref{AppA}):

\medskip 
\noindent \textbf{Lemma 2}.
\textbf{(Expected energy)} {\it The expected value of the energy $\langle\alpha(\pi)\rangle$ of a graph with adjacency matrix $A$, sampling $\pi$ uniformly from $\mathrm{Sym}(V)$, is:
\[
\langle\alpha(\pi)\rangle=\frac{2}{n(n-1)}\bigg[ \sum_{i,j=1}^nA_{ij}^2- \frac{1}{n}\bigg(\sum_{i=1}^n A_{ii}\bigg)^2-\frac{1}{n(n-1)}\bigg(\sum_{i,j,\forall i\neq j}^n A_{ij}\bigg)^2\bigg].
\]}
As a simple corollary, it is easy to see that for binary graphs without auto-loops, the expected energy reduces to:
\[
\langle\alpha(\pi)\rangle=2\rho(1-\rho),
\]
where $\rho$ is the density of the graph. 

\medskip 
\noindent \textbf{Lemma 4}.\label{Concentration}
\textbf{(Concentration of measure)} Let $A$ be the adjacency matrix of a labelled graph with bounded entries, $|A_{ij}|\leq W$. Then the variance of the energy can be obtained analytically --for simple graphs depends only on the degree sequence-- and satisfies $\sigma^2[\alpha(\pi)]=O(n^{-1})$. By Chebyshev's inequality, for every $\epsilon>0$,
\[
    \mathbb{P}\big(|\alpha(\pi)-\langle\alpha(\pi)\rangle|>\epsilon\big)\;\leq\;\frac{\sigma^2[\alpha(\pi)]}{\epsilon^2}\;\xrightarrow{\,n\to\infty\,}\;0 .
\]
This implies a concentration of the energy around its expected value $\langle\alpha(\pi)\rangle$.

\medskip \noindent Therefore, with these results we can assess that there exists a {\it concentration of measure} phenomenon around the mean value $\langle\alpha(\pi)\rangle$ for any graph --which depends only on the first two moments of the entries of $A$ (for binary graphs, only on the density), and so carries little information about the graph structure--, that makes $\epsilon$-automorphism curve look like a step function at $\epsilon=\langle\alpha(\pi)\rangle$ as the size of the network increases.

\subsection{The importance of the small-$\epsilon$ range in $\mathrm{Aut}_{\epsilon}(X)$ for approximate symmetries} 

It is important to understand what this concentration of the measure result does, and does not, explain about {\it approximate symmetries}. In a nutshell, it doesn't tell us much, since the phenomenon takes place at very large values of $\epsilon$, where what we are assessing are not approximate symmetries anymore, but rather typical distances between a matrix and a random permutation. This phenomenon  governs the bulk of the distribution $f(\epsilon)$, assessing that the {\it typical} energy of a random permutation is $\langle\alpha(\pi)\rangle$ and that as the system size increases, the probability of finding permutations out of this bin converges asymptotically to zero. Therefore, $\langle \alpha(\pi)\rangle$ says essentially nothing about the left tail of $f(\epsilon)$, near $\epsilon\approx 0$, where the actual approximate symmetries will first emerge. It is well known that the number of permutations landing exactly at $\alpha=0$ is $|\mathrm{Aut}(X)|$ --a purely combinatorial object that can vary a lot between graphs of identical first and second moment of the entries of $A$ (density in binary graphs without auto-loops)-- gives interesting information about the topology of the concrete network. Thus, this universal transition of $|\mathrm{Aut}_\epsilon(X)|$ emerges far away from the small $\epsilon$ limit. It is indeed such limit and, therefore, the initial part of the curve $|\mathrm{Aut}_\epsilon(X)|$, which truly speaks about approximate symmetries, and hence the region of the curve on which we should focus.

\begin{figure}[htb]
    \centering
    \includegraphics[width=0.65\linewidth]{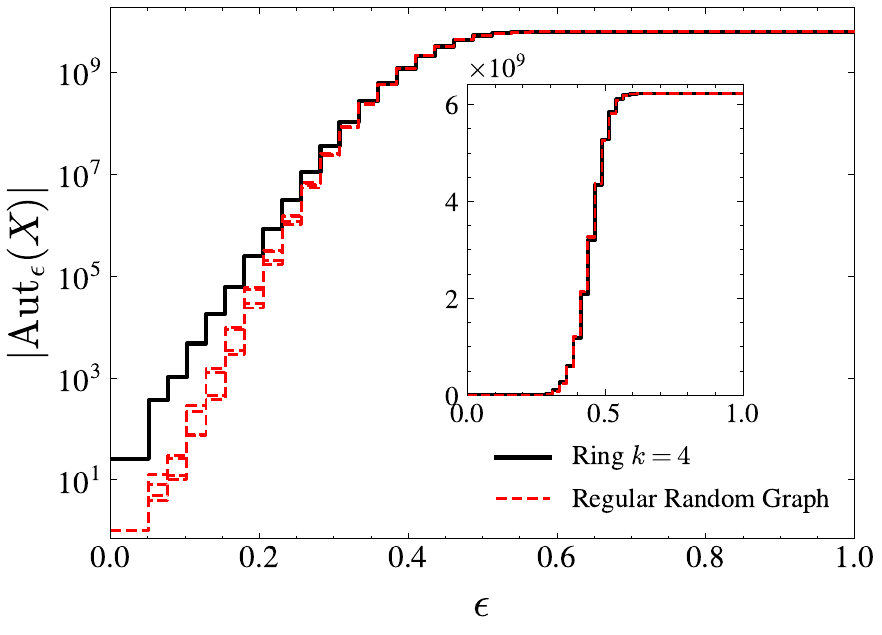}
    \caption{$\epsilon$-automorphism curve for a ring with $4$ neighbors per vertex (black solid line), and for four random regular graphs with $k_v=4, \quad \forall v$ (dashed red lines) in semi-log scale (y-axis in log scale while x-axis in linear scale). All the graphs have the same number of vertices $n=13$, density $\rho=0.333$ and degree sequence (all the vertices have degree $k_v=4$). The inset shows the same curves with both axes in linear scale.}
    \label{fig:small_eps}
\end{figure}

\medskip \noindent 
To showcase the latter observation, we now consider simple graphs with the same density and degree sequence but different symmetries, namely a ring with four neighbors per vertex and random regular graphs with the same degree per node.
Figure~\ref{fig:small_eps} shows, in log-linear scale, the $\epsilon$-automorphism curve for the ring and four realizations of the random regular graphs. We find some differences in the left end tail: the perfect ring with $k=4$ has both more strict and more approximate symmetries than the regular random graphs. The inset of the same figure indeed reports the same curves, but in linear scales, where the subtle difference is now difficult to see as the transition governs the bulk of the behavior.
Importantly, the {\it scale} of $|\mathrm{Aut}_{\epsilon}(X)|$ for large $\epsilon$ (order $10^9$) is hindering visual evidence of the difference between approximate symmetries, present for $\epsilon<0.3$, which is a few orders of magnitude smaller.

\medskip \noindent 
This figure reveals that indeed our metric is capturing interesting information about the topology of the network --being able to detect differences between the structure of a perfect ring and random regular graph with the same degree sequence--, but that such differences shall be investigated before the onset of the concentration of measure transition.
The next experiments will aim to investigate quantitatively the capacity of our metric to detect approximate symmetries by analyzing  graphs that could have symmetric-like topology, and perform hypothesis tests to assess if it is just a matter of finite-size effect (like the symmetries appearing in random graphs \cite{erdos1963asymmetric}) or they are significant.  

\subsection{Validation on synthetic networks I: Perturbing a ring}
\begin{figure}[htb!]
    \centering
    \includegraphics[width=0.55\linewidth]{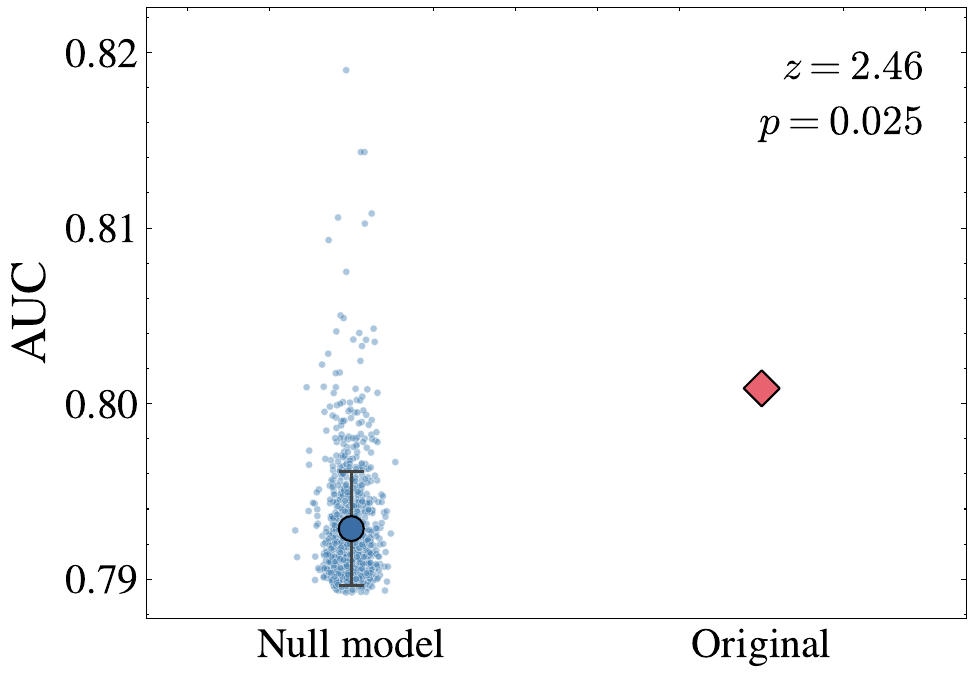}
    \includegraphics[width=0.35\linewidth]{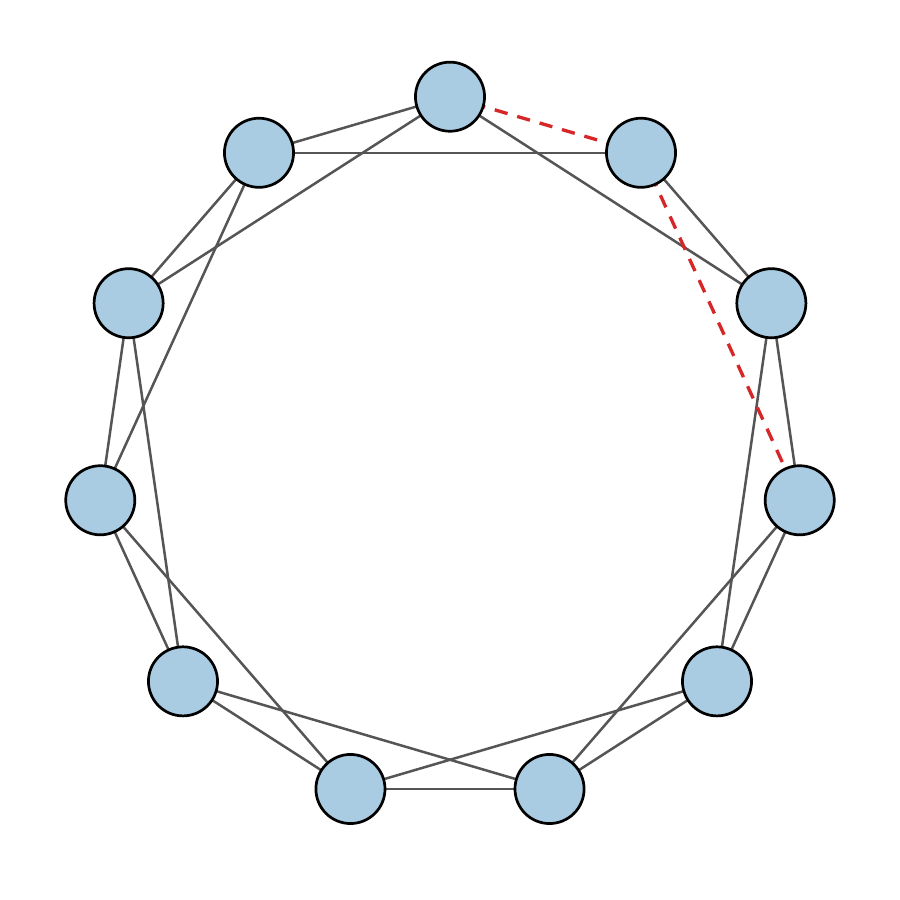}
    \caption{(Left Panel): Area Under the Curve (AUC) of the $\beta_\epsilon(X)$ curve for the original perturbed ring and the null models (configuration models) with z-score $z=2.46$ and an empirical p-value $p=0.025$. (Right Panel) Original perturbed ring. The removed links are the red dashed ones.}
    \label{fig:zsring}
\end{figure}

To test that our metric captures structural symmetry under noise, we consider a ring with $n=11$ and $k=4$, which is a network with very well known exact symmetries, and remove two edges to obtain a perturbed graph $G^*$ (see the right panel of Figure~\ref{fig:zsring}). While  retaining most of the ring's structure, this graph is no longer symmetric according to the classical definition, as it has a trivial automorphism group. Subsequently, we compute its $\epsilon$-automorphism curve, transformed as $\beta_\epsilon(G^*)$ to emphasize the bins corresponding to small values of $\epsilon$, where we can talk about approximate symmetries, and integrate it to obtain $\mathrm{AUC}(G^*)$. Symmetric-like networks should display higher values of the AUC, and so comparing AUC's of different networks yield to a better understanding about the structure of those graphs.

\medskip
\noindent
{\bf Null model --} Now, to determine whether this value $\mathrm{AUC}(G^*)$ reflects a genuine {\it residual} symmetry inherited from the unperturbed ring topology, or instead whether a nonzero value of $\mathrm{AUC}(G^*)$ is simply due to chance, we need to build a null model. To that aim, we generate $M=1000$ random shufflings of $G^*$ while fully preserving the degree sequence. The resulting set of shuffled graphs $\{G_i\}$ all have the same degree sequence as $G^*$, but by construction lack any further structure beyond the one imposed by the degree sequence. Accordingly, the amount of approximate symmetries in these shuffled graphs is, by construction, only related to their degree sequence.\\
Then, we compute $\{\mathrm{AUC}(G_i)\}$ and extract the mean $\mu_{\text{null}}$ and standard deviation $\sigma_{\text{null}}$ of this set, so as to build a so-called z-score:
\begin{equation}
    z = \frac{\mathrm{AUC}(G^*) - \mu_{\text{null}}}{\sigma_{\text{null}}}.
    \label{zscore}
\end{equation}
The null hypothesis $H_0$ would state that $\mathrm{AUC}(G^*)$ is drawn from the null distribution, i.e. the marginal distribution of $\{\mathrm{AUC}(G_i)\}$, a distribution with mean $\mu_{\text{null}}$ and standard deviation $\sigma_{\text{null}}$. If the null hypothesis was correct, the observed approximate symmetries would be fully explained by the degree sequence (with no contribution from the underlying ring structure), and $|z|$ would be small, whereas if the null hypothesis is incorrect and the measure is indeed capturing residual symmetries in $G^*$, then $|z|$ is large. Usually\footnote{Assuming that the null distribution is Gaussian, a z-score of 1.96 is related to a p-value of 0.05 in the hypothesis test that $\mathrm{AUC}(G^*)$ comes from the distribution of $\{\mathrm{AUC}(G_i)\}$. Larger z-scores imply smaller p-values and thus $H_0$ can be rejected in that case at the $95\%$ confidence level.} the null hypothesis $H_0$ is rejected if $|z|>1.96$. Alternatively to the construction of the $z$-score, we can also identify, among the $M$ shufflings, the percentage of those for which $\mathrm{AUC}(G_i)\geq \mathrm{AUC}(G^*)$. In this context, the null model is akin to a permutation test for the same null hypothesis $H_0$ described above, and such percentage is the test p-value. Typically we require p-value$<0.05$ as evidence of a significant result, and from there, the smaller the p-value, the more statistically significant is $\mathrm{AUC}(G^*)$.

\medskip \noindent
As can be seen in the left panel of Figure~\ref{fig:zsring}, the AUC of the original perturbed ring is greater than the vast majority of the ones of the null model, indeed finding a z-score of $|z|=2.46>1.96$ and an empirical p-value$=0.025$, and so we can conclude that the approximate symmetries captured for $G^*$ are not only genuine, but these cannot be explained only by the degree sequence (and are therefore related to the residual ring structure).

\begin{figure}[htb]
    \centering
    \includegraphics[width=0.5\linewidth]{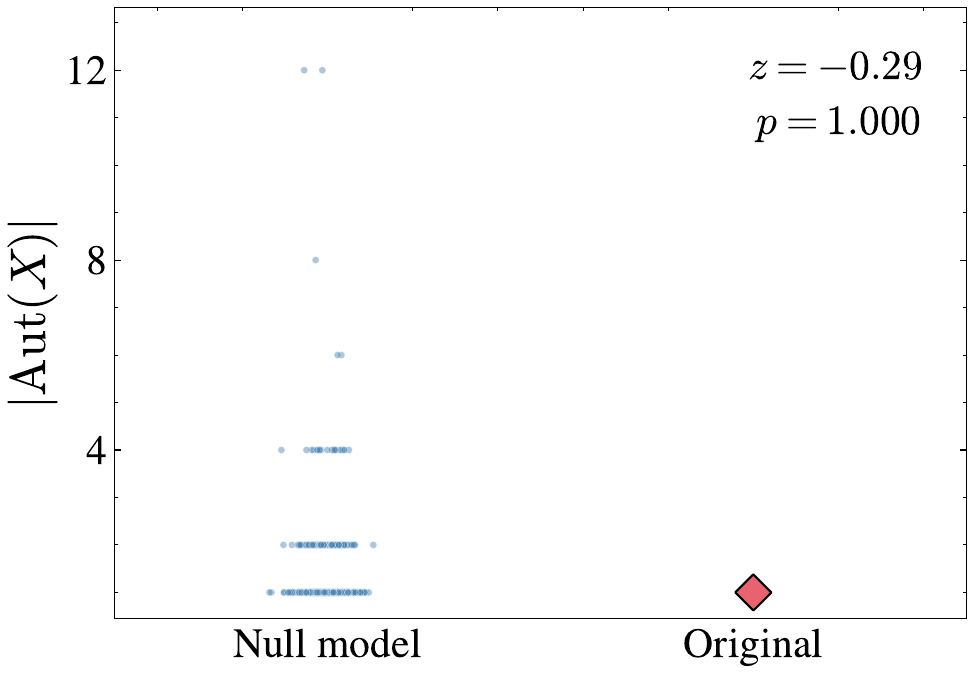}
    \caption{Size of the automorphism group of the null models (configuration models) and the original perturbed ring of the right panel in Figure~\ref{fig:zsring} with z-score $z=-0.29$}
    \label{fig:exactaut}
\end{figure}

One may ask whether the classical notion of symmetry would have detected this residual structure as well. In Figure~\ref{fig:exactaut} we report the same comparison, but using the size of the automorphism group $|\mathrm{Aut}(X)|$ instead of the AUC of $\beta_\epsilon$. The perturbed ring has no exact symmetries, $|\mathrm{Aut}(G^*)|=1$, and it falls slightly below the mean of the null model ($z=-0.29$), so we cannot reject $H_0$: with the traditional metric, the perturbed ring looks no more symmetric than a random graph with the same degree sequence. Note also that several realizations of the null model have a non-trivial automorphism group. This is not anomalous: the graphs evaluated here are very small ($n=11$), and at that size a random graph can be symmetric due to finite-size effects. Comparing the left panel of Figure~\ref{fig:zsring} with Figure~\ref{fig:exactaut}, we see that our metric detects the residual structure of the ring while the traditional one does not. 

\subsection{Validation on synthetic networks II: Watts-Strogatz}

Let us perform now a different experiment. We generate Watts-Strogatz networks with $n=12$, $k=4$, and three rewiring probabilities $p\in\{0.1,0.3,1.0\}$, producing 1000 networks for every value of $p$. To ensure that each sampled network is perturbed, we discard any realization giving back the perfect ring ($p=0$). For each accepted network we compute the full $\epsilon$-automorphism curve, transform it as $\beta_\epsilon$, and integrate it to obtain the Area Under the Curve AUC, obtaining a sample of 1000 values per rewiring probability with mean $\mu_p$ and standard deviation $\sigma_p$. We repeated the same experiment for networks with $n=22$ nodes, $k=6$ and rewiring probabilities $p\in\{0.05,0.2,1.0\}$. In this case we only computed the $\epsilon$-automorphism curve up to the 6th bin --5 mismatches--, because of the computational cost, and so the AUC is the integral of the $\beta_\epsilon$-curve from $0$ to $0.043$. For both experiments, we also computed the size of the automorphism group $|\mathrm{Aut}(X)|$ --the traditional symmetry metric.

\noindent To test whether each metric is actually capable of capturing residual symmetry under perturbations, we performed, for both the classical and our new measure, a Welch's ANOVA test across the three different groups --each corresponding to a rewiring probability, and so to a larger or smaller perturbation from the original ring--. The null hypothesis $H_0$ states that there are no significant differences between the groups, and so that the metric is not sensitive enough to capture approximate symmetries under perturbation. In order to compare the performance of our metric and the classical one, we use the $F$-statistic --the ratio of the variability between the three probability groups to the variability remaining within each group: the larger the $F$, the more of what we observe is due to the rewiring probability, and so to the size of the perturbation, rather than to noise from one realization to another.

\begin{figure}[h]
    \centering
    \begin{subfigure}[b]{0.48\textwidth}
        \centering
        \includegraphics[width=\textwidth]{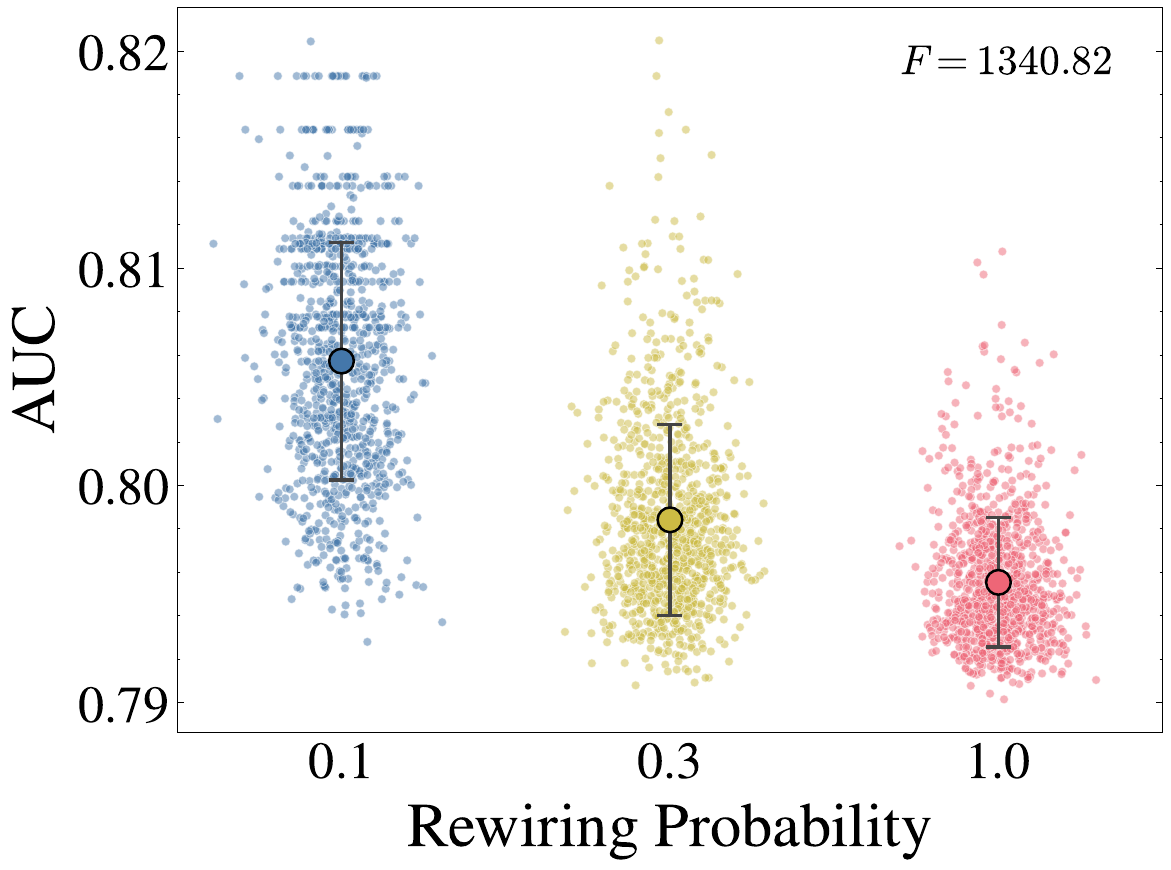}
        \caption{$n=12$, $k=4$, AUC over the full $\beta_\epsilon$ curve.}
    \end{subfigure}
    \hfill
    \begin{subfigure}[b]{0.48\textwidth}
        \centering
        \includegraphics[width=\textwidth]{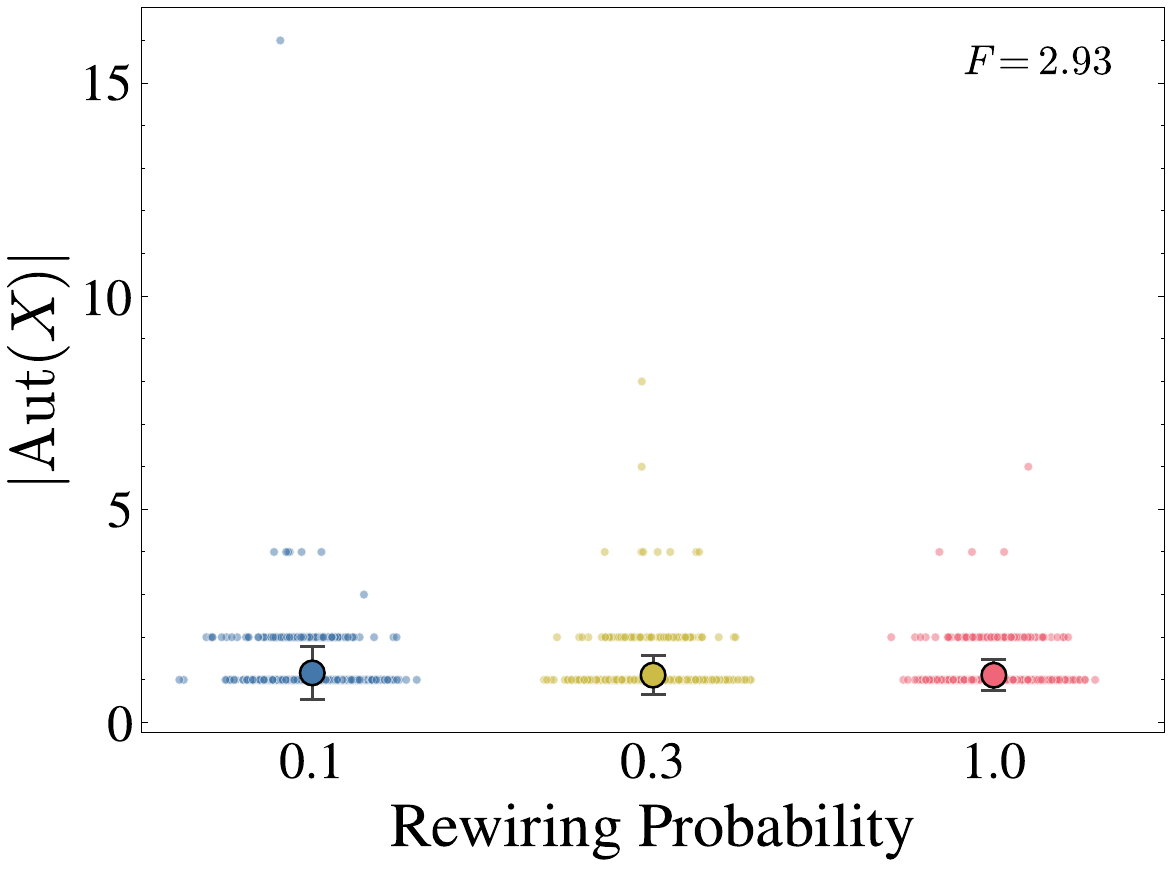}
        \caption{$n=12$, $k=4$, size of the automorphism group $|\mathrm{Aut}(X)|$.}
    \end{subfigure}
    \caption{(Left panel) Mean $\mu_p$ and standard deviation $\sigma_p$ of the AUC of the full $\beta_\epsilon$ for 1000 Watts-Strogatz networks with $n=12$, $k=4$ and three different rewiring probabilities $p\in\{0.1,0.3,1.0\}$. (Right panel) mean and standard deviation of the size of the automorphism group for the same networks of the left panel.}
    \label{fig:ws_12}
\end{figure}

\begin{figure}[h]
    \centering
    \begin{subfigure}[b]{0.48\textwidth}
        \centering
        \includegraphics[width=\textwidth]{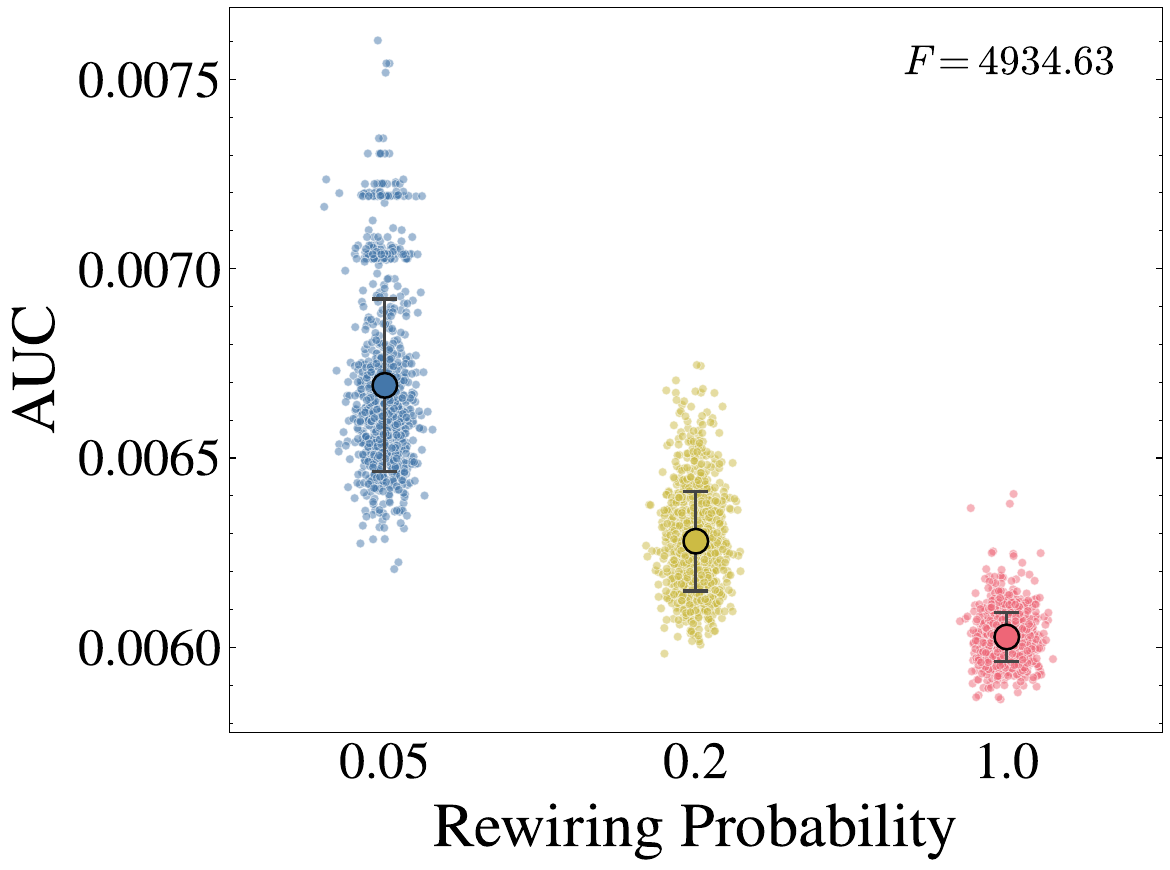}
        \caption{$n=22$, $k=6$, AUC $\beta_\epsilon$ curve from zero to 5 mismatches.}
    \end{subfigure}
    \hfill
    \begin{subfigure}[b]{0.48\textwidth}
        \centering
        \includegraphics[width=\textwidth]{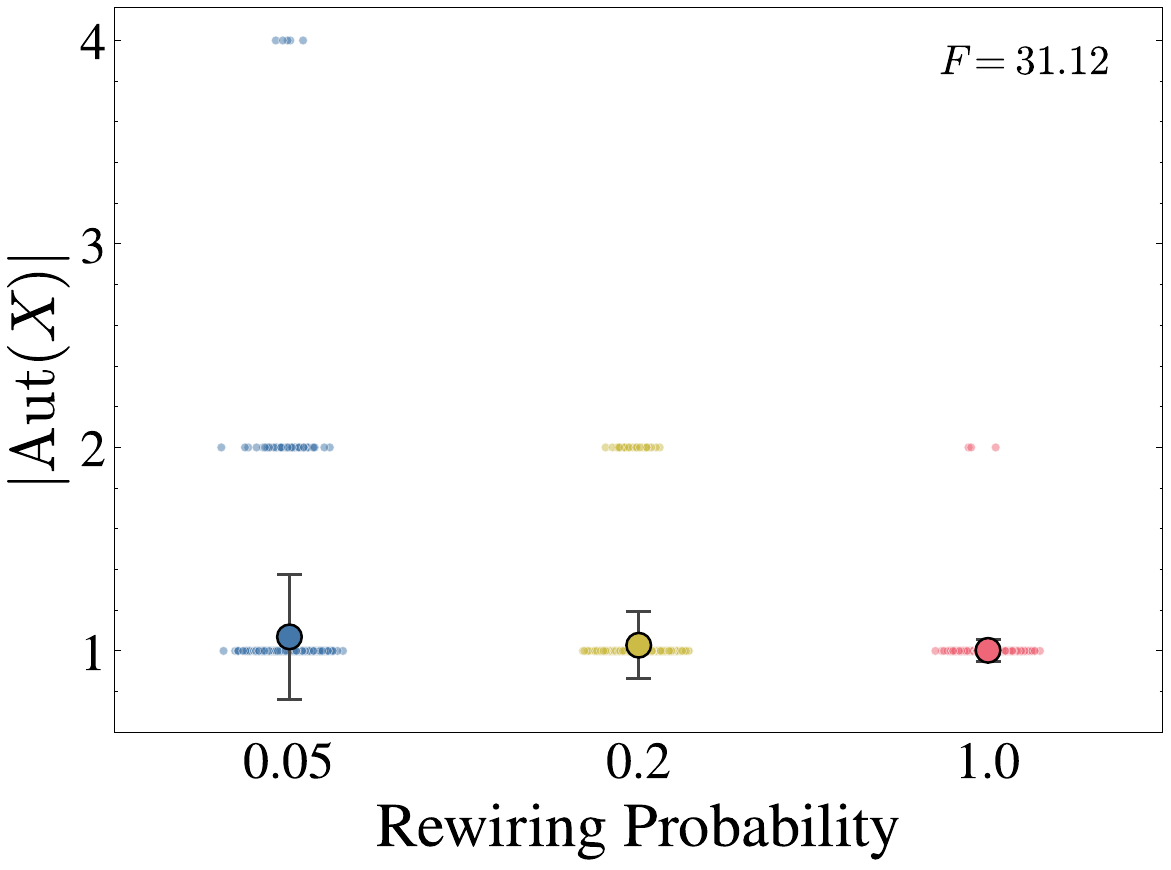}
        \caption{$n=22$, $k=6$, size of the automorphism group $|\mathrm{Aut}(X)|$.}
    \end{subfigure}
    \caption{(Left panel) Mean $\mu_p$ and standard deviation $\sigma_p$ of the AUC of $\beta_\epsilon$ from $0$ up to $\epsilon=10/231$ for 1000 Watts-Strogatz networks with $n=22$, $k=6$ and three different rewiring probabilities $p\in\{0.05,0.2,1.0\}$. (Right panel) mean and standard deviation of the size of the automorphism group for the same networks of the left panel.}
    \label{fig:ws_22}
\end{figure}

\medskip\noindent For $n=12$, $k=4$, Welch's ANOVA yields $F=2.93$ ($p=0.053$) for the classical automorphism group size $|\mathrm{Aut}(X)|$, meaning the classical measure cannot reliably distinguish between the three rewiring probabilities, while our proposed measure, the AUC of $\beta_\epsilon$, computed on the exact same networks, yields $F=1341$ ($p\simeq 0$) --nearly $458$ times larger, and strongly statistically significant. The same pattern holds at a larger scale: for $n=22$, $k=6$, Welch's ANOVA yields $F=31.12$ ($p\approx 10^{-14}$) for the classical measure against $F=4934.63$ ($p\simeq 0$) for our proposed one --nearly $159$ times larger. In this second case both tests do reach statistical significance, but the difference between the $F$-statistics confirms that the proposed measure remains far more sensitive to the rewiring probability than the classical one.

Results for both experiments are summarized in Figures~\ref{fig:ws_12} and~\ref{fig:ws_22}: in both cases, the left panel shows the mean AUC decreasing monotonically as the rewiring probability increases, while the right panel shows the classical size of the automorphism group reacting far more weakly to the same perturbations.

\noindent Therefore, and as happened with the perturbed ring, the classical notion of symmetry lacks expressivity in this setting. Our proposed measure, in contrast, is far more sensitive to the perturbation, with a Welch's ANOVA $F$-statistic up to two orders of magnitude larger than that of the classical automorphism group size, and a statistically significant difference between the rewiring probabilities in both experiments. The reason is that $|\mathrm{Aut}(X)|$ only counts permutations that leave the adjacency matrix exactly invariant, but a single rewired edge can be enough to obtain a different one, while the $\epsilon$-tolerance that $|\mathrm{Aut}_\epsilon(X)|$ allows makes possible to still find structure in networks with small perturbations.

\subsection{Validation on empirical networks}
So far, we have shown how our metric captures approximate symmetries in perturbed rings, being able to distinguish this \textit{residual} structure in a statistically significant way (according to suitable null models). We have also shown that such residual symmetry cannot be retrieved from the traditional symmetry metrics (graph automorphism group), hence showcasing the larger expressivity of our metric.\\
Now we turn our focus to empirical networks that, a priori, have no significant symmetry, either because the size of their automorphism group is one, or because degree-preserving null models already reproduce the exact symmetry they show. The question we ask here is whether these networks still exhibit some form of (statistically significant) approximate symmetries --hidden to classical symmetry measures-- that our $\epsilon$-automorphism curve is able to detect.

\medskip \noindent
We have analyzed 11 empirical networks: 6 undirected graphs, obtained from Netzschleuder \cite{peixoto} and Network Repository \cite{nr}, and 5 directed foodwebs, from EcoBase \cite{ecobase}. For each network $G$ we compute $|\mathrm{Aut}_\epsilon(G)|$ up to 5 mismatches, i.e.\ for $\epsilon = 4c/(n(n-1))$ with $c=0,\dots,5$ in the undirected graphs and $\epsilon = 2c/(n(n-1))$ in the directed ones. Then, we have built for each empirical network $G$ a null ensemble of $M=1000$ random networks with the same degree sequence as $G$ --preserving both in- and out-degree in the directed case-- and computed $|\mathrm{Aut}_\epsilon(G_i)|$ for every realization, obtaining a null distribution $\{|\mathrm{Aut}_\epsilon(G_i)|\}$ at each $\epsilon$-bin. Therefore, we have the $\epsilon$-automorphism curves of $G$ and of the full null ensemble up to a number of mismatches.
The null hypothesis $H_0$ states that $|\mathrm{Aut}_\epsilon(G)|$ is drawn from this null distribution, i.e. that the approximate symmetry of $G$, at tolerance $\epsilon$, is fully explained by its degree sequence. For each bin we compute the empirical $p$-value, i.e. the fraction of random networks whose $\epsilon$-automorphism set is larger than or equal to that of the real network, and we reject $H_0$ at a given bin when its $p$-value is below $0.05$. Finally, in order to evaluate the approximate symmetries of the network as a whole, we correct the $p$-values within each network with the Benjamini--Hochberg procedure~\cite{Benjamini1995}: if at least one bin remains significant after the correction, we conclude that the empirical network is more symmetric than expected from its degree sequence.

\noindent Importantly, here instead of computing the $p$-value for the AUC of the $\beta_\epsilon$-curve, we compute it independently for the $|\mathrm{Aut}_\epsilon(G)|$ of every single bin of the curve. The reason is that we are interested in seeing what happens when the tolerance gets increased, and so see when the network starts to be distinguishable from the null models. \\

\begin{table}[htb]
\centering
\small
\setlength{\tabcolsep}{5pt}
\renewcommand{\arraystretch}{1.25}
\begin{tabular}{l r r r r r r r r}
\toprule
 & & & & \multicolumn{5}{c}{Mismatches allowed} \\
\cmidrule(lr){5-9}
Network & $n$ & $m$ & $|\mathrm{Aut}(G)|$ & 1 & 2 & 3 & 4 & 5 \\
\midrule
Political Books \cite{peixoto}                & 105 & 441 & \ns{1} & \sig{4}  & \sig{12}  & \sig{51}   & \sig{175}   & --        \\
Cat Brain \cite{scannell1995}                 & 65  & 730 & \ns{1} & \ns{1}   & \ns{1}    & \sig{5}    & \sig{14}    & \sig{26}  \\
Macaque Cortical Connectivity \cite{macaque}  & 47  & 313 & \ns{1} & \sig{2}  & \sig{5}   & \sig{14}   & \sig{31}    & \sig{78}  \\
Lizard Social Network \cite{lizard}           & 60  & 318 & \ns{1} & \ns{1}   & \sig{6}   & \sig{10}   & \sig{37}    & \sig{92}  \\
Dolphins Social Network \cite{dolphin}        & 62  & 159 & \ns{4} & \ns{20}  & \sig{224}  & \sig{1900}  & \sig{14564} & --  \\
Word David Copperfield \cite{word}            & 112 & 425 & \ns{2} & \ns{20}  & \ns{214}  & \ns{2390}  & \ns{24404}  & --        \\
\bottomrule
\end{tabular}
\caption{$\epsilon$-automorphism size for different empirical networks which are simple graphs. $n$ and $m$ denote the number of vertices and edges, respectively. The last five columns depict, as a function of the number of mismatches allowed, the $\epsilon$-automorphism set size at the corresponding bin. Entries in \textbf{bold} are statistically significant ($p<0.05$), where the empirical $p$-value is computed using a permutation test against random networks with the same degree sequence as the empirical. The $p$-values of the table are not yet corrected with the Benjamini--Hochberg procedure.}
\label{tab:simple_empirical_aut}
\end{table}

\begin{table}[htb]
\centering
\small
\setlength{\tabcolsep}{5pt}
\renewcommand{\arraystretch}{1.25}
\begin{tabular}{l r r r r r r r r}
\toprule
 & & & & \multicolumn{5}{c}{Mismatches allowed} \\
\cmidrule(lr){5-9}
Network & $n$ & $m$ & $|\mathrm{Aut}(G)|$ & 1 & 2 & 3 & 4 & 5 \\
\midrule
Gulf of Carpentaria         & 83 & 1022 & \ns{1} & \sig{6}  & \sig{25} & \sig{79}  & \sig{196} & \sig{441}  \\
Apalachicola Bay            & 54 & 564  & \ns{1} & \sig{8}  & \sig{43} & \sig{161} & \sig{488} & \sig{1377} \\
Bay of Biscay               & 32 & 182  & \ns{1} & \sig{4}  & \sig{13} & \sig{33}  & \sig{82}  & \sig{211}  \\
Gulf of Mexico              & 48 & 285  & \ns{1} & \ns{2}   & \ns{3}   & \sig{11}  & \sig{40}  & \sig{98}   \\
Western Antarctic Peninsula & 35 & 165  & \ns{1} & \sig{5}  & \sig{18} & \sig{68}  & \sig{247} & \sig{852}  \\
\bottomrule
\end{tabular}
\caption{Same as Table \ref{tab:simple_empirical_aut}, but for five empirical directed graphs, corresponding to five foodwebs from EcoBase \cite{ecobase}. Null models conserve both in- and out-degrees.}
\label{tab:directed_empirical_aut}
\end{table}

Results are reported in Tables~\ref{tab:simple_empirical_aut} and~\ref{tab:directed_empirical_aut}. We find that, among the set of 11 empirical networks under analysis, and after performing the  Benjamini--Hochberg correction --which only changes the three bins of the \texttt{Dolphins Social Network} that were significant before the correction--, 9 empirical networks do not have strict symmetries but contain many more approximate symmetries than would be expected in random networks with the same degree sequence (statistically significant). These results show that some real-world networks possess a kind of residual structure that is not captured by the traditional notion of symmetry. At the same time, the \texttt{Word David Copperfield network} and \texttt{Dolphins Social Network} have results which are non-significant (statistically indistinguishable from the null models), indicating that in these networks the approximate symmetries that emerge can be attributed to a byproduct of the structure provided by the degree sequence. Finally, the \texttt{Gulf of Mexico} and the  \texttt{Cat Brain} networks have approximate symmetries that only become statistically significant once 3 mismatches are allowed.\\
Overall, these results suggest that our metric for capturing approximate symmetries, the $\epsilon$-automorphism curve, is sensitive to residual structure in networks, a quality that classical automorphism measures cannot detect, and is present in some real-world networks.

\subsection{Application to Dynamical Systems: Predicting Cluster Synchronization}
\label{sec:cluster_sync}
In the preceding experiments, we have showcased how our new metric is able to capture in a statistically significant way \textit{residual} symmetric structures that cannot be captured with the traditional notion of symmetry. Interestingly, empirical networks that apparently lacked symmetry --because the size of their automorphism group was trivial, and thus a priori did not have more symmetry structure than random networks with $|\mathrm{Aut}(X)|=1$--, showed much more approximate symmetries than expected solely based on the structure given by the degree sequence.

\medskip \noindent Now we make a turn and change the initial focus of our analysis --purely structural-- to one where we explore the impact of those approximate symmetries on dynamics. As previously discussed in the introduction, it is very well known that the structure of a network plays a very important role in the behavior of the dynamics running on top of it. In fact, it has been shown that the existence of exact symmetries play a role and are key to understand and predict several kinds of collective phenomena, such as cluster synchronization \cite{Pecora2014}. Importantly, as already  presented above, many synthetic and empirical networks are not strictly symmetric, but have some residual symmetry structure that can be captured by our metrics. It is therefore suggestive to investigate whether such approximate symmetry structure also has a similar dynamical impact.

\medskip \noindent
Let $x_i(t)$ be the state variable of node $i$ at time $t$ of a network $G$ of N-coupled oscillators, with dynamics

\begin{equation}
    \dot x_i(t)=F(x_i(t))+\sigma \sum_j A_{ij} H(x_j(t)), \quad i=1,...,N,
    \label{gen}
\end{equation}
where $F(\cdot)$ is in general a nonlinear function describing the internal dynamics of each oscillator, $\sigma$ is the overall coupling strength and $H(\cdot)$ is a coupling function. Pecora et al. \cite{Pecora2014} showed that the orbits of $\mathrm{Aut}(G)$ predict exactly which nodes will synchronize --if the parameter configuration lies in the zone where the cluster synchronized state is stable-- producing a phenomenon known as {\it cluster synchronization}, where instead of the phenomenon where the entire network is synchronized, just some clusters get synchronized. The question is, then, what happens if we have a trivial automorphism group (no exact symmetries), and therefore non-trivial orbits do not exist?
In order to answer that question, Sorrentino and Pecora \cite{Sorrentino2016} later extended the first result \cite{Pecora2014} to the case where the {\it weighted} adjacency matrix $A$ of a weighted network without exact symmetries comes from perturbing a matrix $A^{\text{SYM}}$ with exact symmetries. They took $A^{\text{SYM}}$ as the binarized version of $A$, so that formally $A=A^{\text{SYM}}+\delta A$, and showed that the orbits associated to the network with adjacency matrix $A^{\text{SYM}}$ still predict approximate cluster synchronization in the weighted network with adjacency matrix $A$, with a synchronization error growing in a controlled way with the perturbation $|\delta A|$.\\
This result is evidence in favor that residual symmetries still impact dynamics, in particular cluster synchronization. Now, by construction, in \cite{Sorrentino2016} the authors need to  presuppose that $A^{\text{SYM}}$ is given, i.e. they need to know a priori how to decompose a non-symmetric network into a symmetric one and a (small) perturbation. 
However, for an empirical network with $|\mathrm{Aut}(G)|=1$, it is in general difficult to find such decomposition.\\
Here, we hypothesize that our $\epsilon$-automorphism framework can actually offer a constructive way to find the orbits which can partition the node set, so that we can predict the approximate synchronized clusters, without needing to make any matrix decomposition. In fact, we propose that for any permutation $\pi$, the energy $\alpha(\pi)$ can be seen, up to normalization, as the magnitude of the perturbation $|\delta A|$ required for $\pi$ to be an exact automorphism of the network with adjacency matrix $A$. Then, the $\epsilon$-orbits identify, for each tolerance $\epsilon$, a candidate symmetric partition of the network, playing the role that $A^{\text{SYM}}$ plays in Sorrentino and Pecora's analysis, but obtained directly from the original network.

\medskip \noindent 
In a nutshell, we hypothesize that nodes belonging to the same $\epsilon$-orbit --for small values of $\epsilon$-- should exhibit approximately synchronized dynamics when the parameter configurations allows cluster synchronization.\\
To test this hypothesis and assess the statistical significance of the results, we perform the following experiment. For a given network $G$ with adjacency matrix $A$, we first compute the $\epsilon$-orbits up to a certain value. Then, we run simulations of Equation \ref{eq:map} with different initial conditions, and compute, for each trajectory, the {\it Total Synchronization Error} (TSE) of every $\epsilon$-orbit partition, by averaging over the so-called {\it intra-cluster Root-Mean Square synchronization error} (RMS):
\begin{equation}
    \Delta x_{TSE} = \frac{1}{O}\sum_{k=1}^{O} \Delta x_{\mathrm{RMS}}^{k}, \quad
    \Delta x_{\mathrm{RMS}}^{k} = \left(\overline{\left\langle \left(x_i^{t}-\bar{x}^{t}\right)^{2}\right\rangle_{T}}\right)^{1/2},
    \label{eq:TSE}
\end{equation}
where $\Delta x_{RMS}^k$\footnote{Since in our particular case $x_i^t \in [0,2\pi)$, differences between states are always taken as the smaller of the two arcs separating them.} is the intra-cluster root-mean square error of \cite{Pecora2014}, computed over the $k$-th non-trivial $\epsilon$-orbit, $\Delta x_{TSE}$ is an observable for the overall synchronization error of the cluster approximately synchronized state and $O$ is the total number of non-trivial orbits at that $\epsilon$ --$\langle \circ \rangle_{T}$ here represents average across T time steps, while $\overline{\circ}$ represents circular spatial average across nodes belonging to the same $k$-th orbit.\\
We repeat this process $R=50$ times, with different initial conditions on each realization, obtaining a sample $\{\Delta x_{TSE}^{(r)}\}_{r=1}^{R}$ for every $\epsilon$-tolerance, with mean $\langle\Delta x_{TSE}^{(r)}(\epsilon)\rangle$. To assess whether $\{\Delta x_{TSE}^{(r)}\}_{r=1}^{R}$ reflects genuine approximate symmetry rather than chance, we build a null distribution: for each of $R=50$ realizations we randomize the nodes belonging to the orbits $M=1000$ times and compute $\Delta x_{TSE}^{\text{null}}(r)$ for this randomized partition exactly as above, yielding $\mu_{\text{null}}(\epsilon,r)$ and $\sigma_{\text{null}}(\epsilon, r)$. We then compute the z-score for each realization $r$ and $\epsilon$, $z(\epsilon, r) = \frac{\Delta x_{TSE}^{(r)}(\epsilon)-\mu_{null}(\epsilon, r)}{\sigma_{null}(\epsilon, r)}$, --and the mean and standard deviation across different initial conditions-- rejecting the hypothesis that the $\epsilon$-orbit partition is irrelevant to synchronization when the mean z-score across the R realizations (taking into account its standard deviation) $\langle z(\epsilon)\rangle_r$ is significantly negative. 

\medskip \noindent 
The model where we will perform our simulations is the map that Pecora et al. \cite{Pecora2014} use to show the cluster synchronization with exact symmetries: 
\begin{equation}
    x_i^{t+1}=[\beta\mathcal{I}(x_i^t)+\sigma\sum_jA_{ij}\mathcal{I}(x_j^t)+\delta] \mod 2\pi, \quad \mathcal{I}(x)=\frac{1-\cos(x)}{2}.
    \label{eq:map}
\end{equation}
Here, instead of having a coupled system of ordinary differential equations, we have a coupled map, but it still can be related with Eq. \ref{gen}. In principle, $F(x_i^t)=\beta\mathcal{I}(x_i^t)+\delta$, while $H(x_j^t)=\mathcal{I}(x_j^t)$. 

\medskip \noindent
In order to ensure that the system reaches the steady state, we let the map evolve during the first $3000$ iterations, and then perform the measurement of the total synchronization error in the next $1000$ steps. In addition, following Pecora et al. \cite{Pecora2014}, the parameter $\delta$ was fixed to $\delta=0.525$.

\begin{figure}[h!]
    \centering
    \begin{subfigure}[b]{0.48\linewidth}
        \centering
        \includegraphics[width=\linewidth]{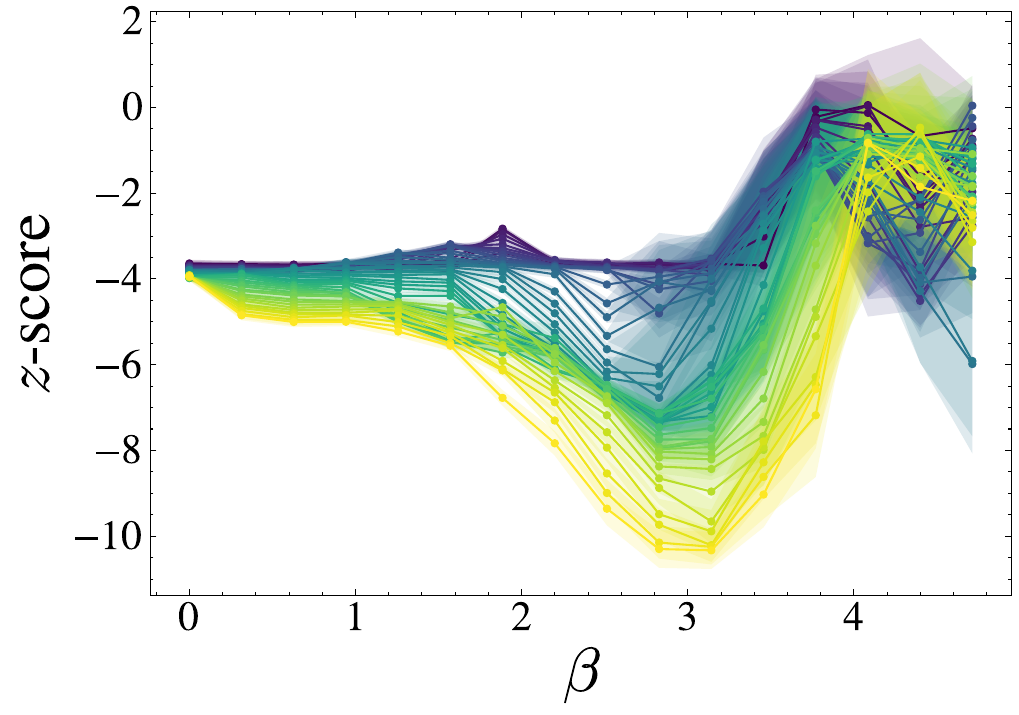}
        \label{fig:z38}
    \end{subfigure}
    \hfill
    \begin{subfigure}[b]{0.48\linewidth}
        \centering
        \includegraphics[width=\linewidth]{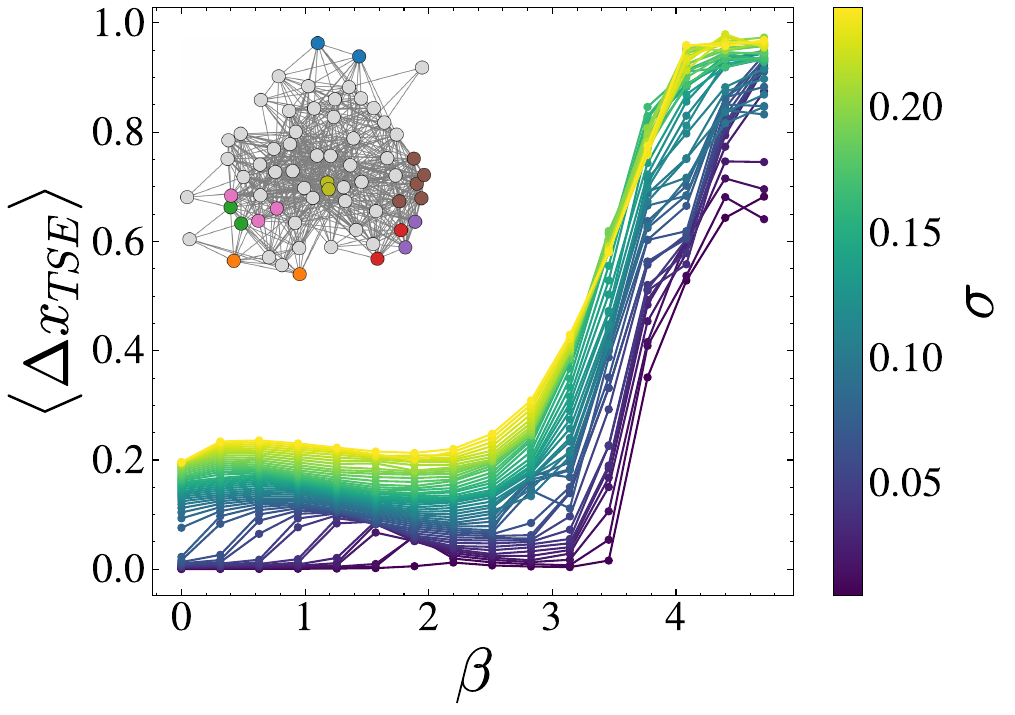}
        \label{fig:x38}
    \end{subfigure}
    \hfill
    \begin{subfigure}[b]{0.48\linewidth}
        \centering
        \includegraphics[width=\linewidth]{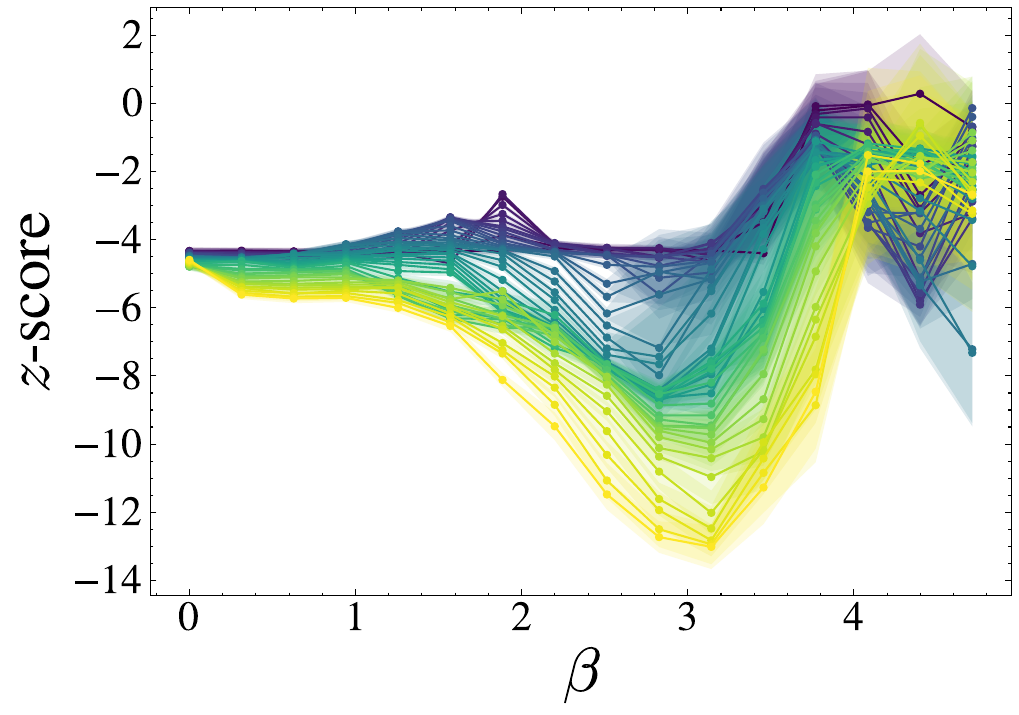}
        \label{fig:z38}
    \end{subfigure}
    \hfill
    \begin{subfigure}[b]{0.48\linewidth}
        \centering
        \includegraphics[width=\linewidth]{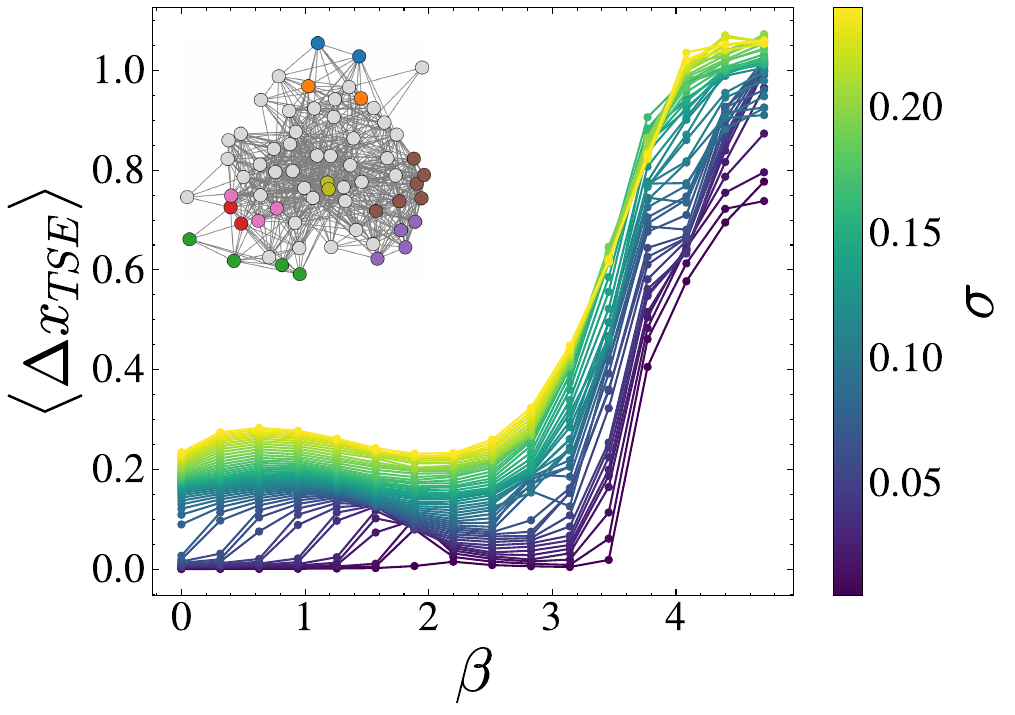}
        \label{fig:x38}
    \end{subfigure}
    \hfill
    \begin{subfigure}[b]{0.48\linewidth}
        \centering
        \includegraphics[width=\linewidth]{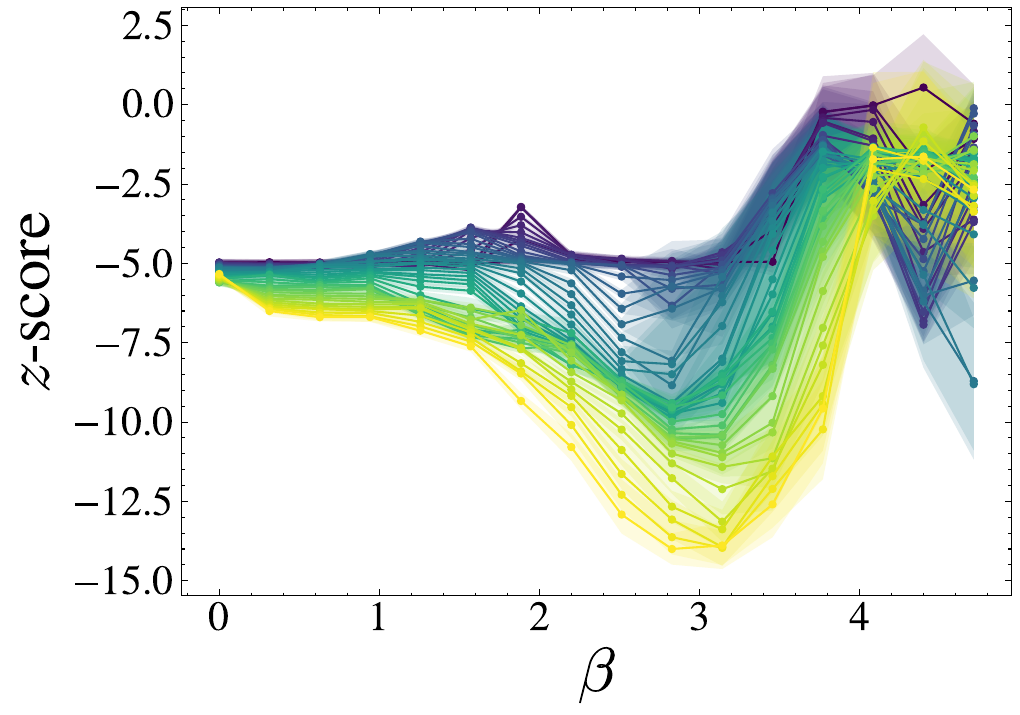}
        \label{fig:z57}
    \end{subfigure}
    \hfill
    \begin{subfigure}[b]{0.48\linewidth}
        \centering
        \includegraphics[width=\linewidth]{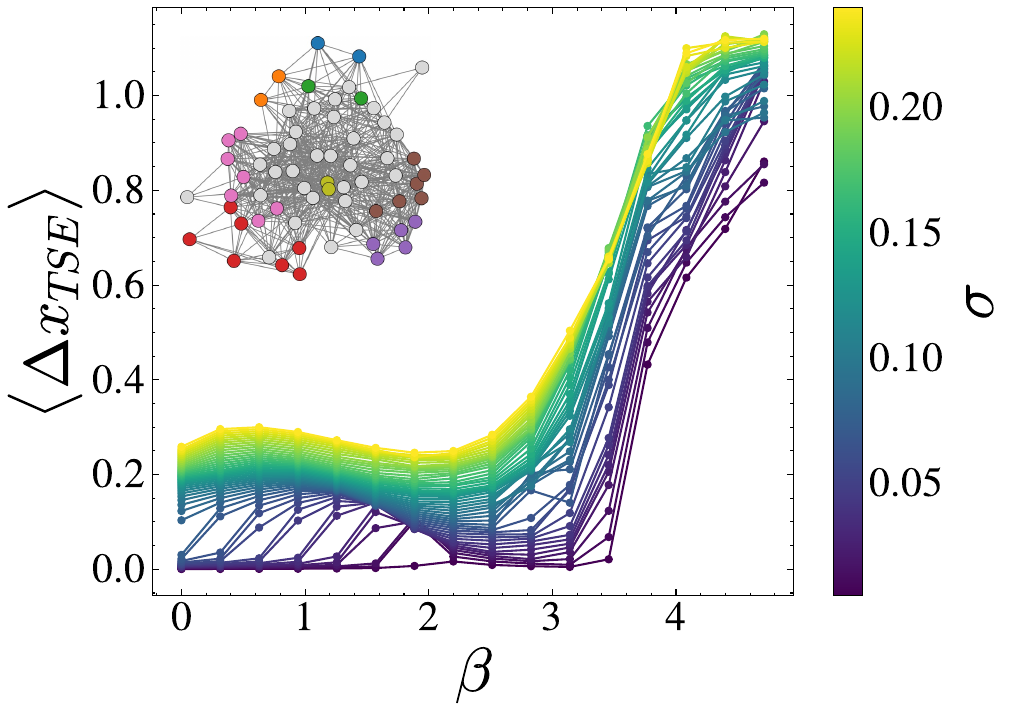}
        \label{fig:x57}
    \end{subfigure}
    \caption{Results of the simulation of Equation \ref{eq:map} in the Cat Brain graph.
    From the top to the bottom, we have the observables for $\epsilon=\{0.0038,0.0048,0.0058\}$, corresponding to $4$, $5$ and $6$ mismatches respectively.  (Left-panels) z-score plus minus one standard deviation as a function of $\beta$ for different $\sigma$. (Right-panels) Average total synchronization error (see Eq. \ref{eq:TSE}) as a function of $\beta$ for different $\sigma$. The colored nodes of the network are the corresponding $\epsilon$-orbits.}
    \label{clustersync}
\end{figure}

\medskip \noindent 
Figure~\ref{clustersync} shows how the $\epsilon$-orbits of the \texttt{Cat Brain} network \cite{scannell1995} provide a smaller synchronization error than the orbits constructed by chance. Every pair of figures lying at the same level represent the z-scores and total synchronization errors for a certain $\epsilon$-tolerance. 

\medskip \noindent
All the left panels represent the mean z-score across the R realizations (initial conditions) plus minus one standard deviation (shaded region) against $\beta$ for different values of $\sigma$ (colors are related with the value of $\sigma$ through the color bar of the right panel). On the other hand, all the right panels represent the mean total synchronization error (see Eq. \ref{eq:TSE}), again against $\beta$ for different values of $\sigma$.

\medskip \noindent
As can be seen in the three right panels, over a certain window of the parameter configuration --$\beta\in[0,3]$-- the network shows approximate intra-cluster synchronization, with a small total synchronization error. The left panels tell us that this is not a coincidence: over that same window, up to the point where the $\epsilon$-orbits de-synchronize, the z-scores are around $-4$, which allows us to reject the hypothesis that the $\epsilon$-orbit partition is irrelevant to synchronization. In fact, it seems that the partition obtained with our framework can be used to predict cluster synchronization.

\medskip \noindent
The behavior is qualitatively the same for the three tolerances, but two things change as $\epsilon$ increases. First, the z-score becomes more negative. This might sound contradictory, since a larger tolerance produces a looser partition, but it has a simple explanation: as the orbits grow, a random partition of the same size becomes increasingly bad, so the gap between the real partition and the null model increases even if the real partition itself degrades. Second, the total synchronization error increases. This agrees with Sorrentino and Pecora \cite{Sorrentino2016}: since $\epsilon$ plays here the role that the perturbation $|\delta A|$ plays in their analysis, a larger tolerance yields a partition that is further from an exact symmetry, and therefore a larger synchronization error.

To assess the robustness of these results, we have repeated the same experiments on other empirical networks, indeed finding the same phenomenology. For readability, these results are reported in Appendix \ref{sync}: results for the Macaque Cortical Connectivity are reported in Figure~\ref{clustersync1} while
results for the Political books graph are reported in Figure~\ref{clustersync2}.

\section{Discussion and outlook}
\label{sec:discussion}
In this work we have presented a mathematical framework to characterize approximate symmetries in complex networks. Extending the classical notion of graph symmetry \cite{GodsilRoyle2001,MacArthur} with ideas from Liu \cite{Liu2020}, we started by quantifying the vertex permutations that are within a distance $\epsilon$ of being an exact automorphism, which we called $\epsilon$-automorphisms. Assigning an energy $\alpha(\pi)$ to every vertex relabelling turns $\mathrm{Sym}(V)$ into an energy landscape, with an associated energy distribution $f(\epsilon)$. Exact automorphisms are its zero-energy configurations, while low-energy configurations correspond to approximate symmetries. Unlike the optimization-based approaches of \cite{Liu2020,Pidnebesna2025}, which retain only the permutation of minimum energy, we characterize how approximately symmetric a graph is by \textit{counting} the permutations whose energy does not exceed $\epsilon$. This yields the $\epsilon$-automorphism set $\mathrm{Aut}_\epsilon(X)$, a labelling-invariant quantity that reduces to $\mathrm{Aut}(X)$ for $\epsilon=0$. Counting these $\epsilon$-automorphisms turns out to be informative only in the range of small $\epsilon$, as away from it, for any graph with adjacency matrix $A$ with bounded entries, the energy of a random permutation concentrates around its expected value --which only depends on the first two moments of $A$-- with a variance vanishing as $O(n^{-1})$. 
As a result, 
all graph-specific structural information lies in the left-tail of the distribution. This motivates introducing a rescaled $\beta_\epsilon$ curve and restricting our branch and bound counting algorithm to the small $\epsilon$ range.\\
We have shown how our framework is able to capture and quantify (residual) approximate symmetries that are blind to the rigid notion of graph symmetry, finding approximate symmetries --in a statistically significant way-- in perturbed symmetric structures. Application of this framework to real-world networks unveils a rich approximate symmetry structure in empirical networks that were previously lacking.\\
In addition, we show that approximate symmetries play a relevant role on dynamics running on top of complex networks. Pecora et al. \cite{Pecora2014} and Sorrentino and Pecora \cite{Sorrentino2016} showed that the orbits of a symmetric network $A^\mathrm{SYM}$ still predict approximate cluster synchronization when the network is slightly perturbed, $A=A^\mathrm{SYM}+\delta A$, but their approach requires knowing $A^\mathrm{SYM}$, an object that might not be easy to find. Our $\epsilon$-orbits provide an alternative to find the orbits of $A^\mathrm{SYM}$, with $\epsilon$ playing the role of $\delta A$. Our results indicate that the $\epsilon$-orbits synchronize significantly better than random partitions, and the synchronization error grows with $\epsilon$, as expected from the theory. 

\medskip \noindent The main limitation of the framework is computational: although the branch and bound algorithm that we proposed is exact and substantially faster than an exhaustive brute force approach (hence applicable for moderately large networks), its computational cost depends on the network structure --the bounds seem to work better for heterogeneous networks than homogeneous ones-- and thus it currently doesn't guarantee a deterministic halting time, something that deserves further investigation. Future work is also needed to extend our dynamical analysis to other types of dynamics, or to pinpoint a predictive correlation between the synchronization error and the $\epsilon$-tolerance. At the same time, extension of this framework both to higher-order networks \cite{battiston2020networks} and to networks that evolve over time \cite{masuda2016guide, lacasa2022correlations} are themselves open questions for future work.\\
This framework is prone to different potential applications across the disciplines. From a structural viewpoint, 
relating $\epsilon$-orbits group vertices into classes of approximately equivalent nodes can help identify the structural role each node plays, and quantify the overall redundancy and its impact in both man-made \cite{both2026scale, lecun2015deep} and natural \cite{corral2026imbalance} networked complex systems. Considering approximate symmetry metrics as graph features which are agnostic to specific graph labellings, and their use for e.g. diagnostics in neuroscience or network medicine \cite{barabasi2011network}, is another potential application.\\
All in all, our results indicate that approximate symmetries are both present and relevant in real-world networks, and their study opens new avenues for understanding structural and functional aspects of complex systems beyond adjacency matrix-based methods.

\medskip
\noindent{\bf Acknowledgments -- } 
JdC and LL acknowledge partial support from project CSxAI (PID2024-157526NB-I00) funded by MICIU/AEI/10.13039/501100011033/FEDER, UE,
and from a Maria de Maeztu Seal of Excellence grant (CEX2021-001164-M) funded by the MICIU/AEI/10.13039/501100011033. LL acknowledges partial support from the European Commission Chips Joint Undertaking project No. 101194363 (NEHIL).\\

\medskip
\noindent{\bf Code availability -- } A Julia implementation of the branch and bound algorithm is available at \cite{BB_code}.

\bibliographystyle{apsrev4-2}
\bibliography{references}

@book{latora2017complex,
  author    = {Latora, Vito and Nicosia, Vincenzo and Russo, Giovanni},
  title     = {Complex Networks: Principles, Methods and Applications},
  publisher = {Cambridge University Press},
  address   = {Cambridge},
  year      = {2017},
  doi       = {10.1017/9781316216002}
}

@article{barabasi1999emergence,
  author  = {Barab{\'a}si, Albert-L{\'a}szl{\'o} and Albert, R{\'e}ka},
  title   = {Emergence of Scaling in Random Networks},
  journal = {Science},
  volume  = {286},
  number  = {5439},
  pages   = {509--512},
  year    = {1999},
  doi     = {10.1126/science.286.5439.509}
}

@article{watts1998collective,
  author  = {Watts, Duncan J. and Strogatz, Steven H.},
  title   = {Collective Dynamics of `Small-World' Networks},
  journal = {Nature},
  volume  = {393},
  pages   = {440--442},
  year    = {1998},
  doi     = {10.1038/30918}
}

@article{girvan2002community,
  author  = {Girvan, Michelle and Newman, M. E. J.},
  title   = {Community Structure in Social and Biological Networks},
  journal = {Proc. Natl. Acad. Sci. U.S.A.},
  volume  = {99},
  number  = {12},
  pages   = {7821--7826},
  year    = {2002},
  doi     = {10.1073/pnas.122653799}
}

@article{pastorsatorras2015epidemic,
  author  = {Pastor-Satorras, Romualdo and Castellano, Claudio and Van Mieghem, Piet and Vespignani, Alessandro},
  title   = {Epidemic Processes in Complex Networks},
  journal = {Rev. Mod. Phys.},
  volume  = {87},
  number  = {3},
  pages   = {925--979},
  year    = {2015},
  doi     = {10.1103/RevModPhys.87.925}
}

@article{arenas2008synchronization,
  author  = {Arenas, Alex and D{\'i}az-Guilera, Albert and Kurths, J{\"u}rgen and Moreno, Yamir and Zhou, Changsong},
  title   = {Synchronization in Complex Networks},
  journal = {Phys. Rep.},
  volume  = {469},
  number  = {3},
  pages   = {93--153},
  year    = {2008},
  doi     = {10.1016/j.physrep.2008.09.002}
}

@book{christensen2005complexity,
  author    = {Christensen, Kim and Moloney, Nicholas R.},
  title     = {Complexity and Criticality},
  series    = {Imperial College Press Advanced Physics Texts},
  volume    = {1},
  publisher = {Imperial College Press},
  address   = {London},
  year      = {2005},
  doi       = {10.1142/p365}
}

@book{GodsilRoyle2001,
  author    = {Godsil, Chris and Royle, Gordon},
  title     = {Algebraic Graph Theory},
  series    = {Graduate Texts in Mathematics},
  volume    = {207},
  publisher = {Springer},
  address   = {New York},
  year      = {2001},
  doi       = {10.1007/978-1-4613-0163-9}
}

@article{MacArthur,
  author  = {MacArthur, Ben D. and S{\'a}nchez-Garc{\'i}a, Rub{\'e}n J. and Anderson, James W.},
  title   = {Symmetry in complex networks},
  journal = {Discrete Appl. Math.},
  volume  = {156},
  number  = {18},
  pages   = {3525--3531},
  year    = {2008},
  doi     = {10.1016/j.dam.2008.04.008}
}

@article{pecora2014,
  author  = {Pecora, Louis M. and Sorrentino, Francesco and Hagerstrom, Aaron M. and Murphy, Thomas E. and Roy, Rajarshi},
  title   = {Cluster synchronization and isolated desynchronization in complex networks with symmetries},
  journal = {Nat. Commun.},
  volume  = {5},
  pages   = {4079},
  year    = {2014},
  doi     = {10.1038/ncomms5079}
}

@article{Sanchez2020,
  author  = {S{\'a}nchez-Garc{\'i}a, Rub{\'e}n J.},
  title   = {Exploiting symmetry in network analysis},
  journal = {Commun. Phys.},
  volume  = {3},
  pages   = {87},
  year    = {2020},
  doi     = {10.1038/s42005-020-0345-z}
}

@article{Garlaschelli2010,
  author  = {Garlaschelli, Diego and Ruzzenenti, Franco and Basosi, Riccardo},
  title   = {Complex Networks and Symmetry {I}: {A} Review},
  journal = {Symmetry},
  volume  = {2},
  number  = {3},
  pages   = {1683--1709},
  year    = {2010},
  doi     = {10.3390/sym2031683}
}

@article{Ball2018,
  author  = {Ball, Fabian and Geyer-Schulz, Andreas},
  title   = {How Symmetric Are Real-World Graphs? {A} Large-Scale Study},
  journal = {Symmetry},
  volume  = {10},
  number  = {1},
  pages   = {29},
  year    = {2018},
  doi     = {10.3390/sym10010029}
}

@misc{Liu2020,
  author        = {Liu, Yanchen},
  title         = {Approximate Network Symmetry},
  year          = {2020},
  eprint        = {2012.05129},
  archivePrefix = {arXiv},
  primaryClass  = {physics.soc-ph}
}

@article{Pidnebesna2025,
  author  = {Pidnebesna, Anna and Hartman, David and Pokorn{\'a}, Aneta and Straka, Mat{\v{e}}j and Hlinka, Jaroslav},
  title   = {Computing Approximate Global Symmetry of Complex Networks with Application to Brain Lateral Symmetry},
  journal = {Inf. Syst. Front.},
  year    = {2025},
  doi     = {10.1007/s10796-025-10585-3}
}

@article{quasisymmetries,
  author  = {Rosell-Tarrag{\'o}, Gemma and D{\'i}az-Guilera, Albert},
  title   = {Quasi-symmetries in complex networks: a dynamical model approach},
  journal = {J. Complex Netw.},
  volume  = {9},
  number  = {3},
  pages   = {cnab025},
  year    = {2021},
  doi     = {10.1093/comnet/cnab025}
}

@misc{MacArthur2006,
  author        = {MacArthur, Ben D. and Anderson, James W.},
  title         = {Symmetry and Self-Organization in Complex Systems},
  year          = {2006},
  eprint        = {cond-mat/0609274},
  archivePrefix = {arXiv}
}

@article{Xiao2007,
  author  = {Xiao, Yanghua and Xiong, Momiao and Wang, Wei and Wang, Hui},
  title   = {Emergence of symmetry in complex networks},
  journal = {Phys. Rev. E},
  volume  = {77},
  number  = {6},
  pages   = {066108},
  year    = {2008},
  doi     = {10.1103/PhysRevE.77.066108}
}

@article{mckay2014practical,
  author        = {McKay, Brendan D. and Piperno, Adolfo},
  title         = {Practical graph isomorphism, {II}},
  journal       = {J. Symb. Comput.},
  volume        = {60},
  pages         = {94--112},
  year          = {2014},
  doi           = {10.1016/j.jsc.2013.09.003},
  eprint        = {1301.1493},
  archivePrefix = {arXiv}
}

@misc{Graphs2021,
  author = {Fairbanks, James and Besan{\c{c}}on, Mathieu and Sch{\"o}lly, Simon and Hoffimann, J{\'u}lio and Eubank, Nick and Karpinski, Stefan},
  title  = {{JuliaGraphs/Graphs.jl}: an optimized graphs package for the {Julia} programming language},
  year   = {2021},
  url    = {https://github.com/JuliaGraphs/Graphs.jl}
}

@misc{BB_code,
  author = {de Cabo, Javier and Lacasa, Lucas},
  title  = {Branch and Bound algorithm for computing approximate symmetries in networks},
  year   = {2026},
  url    = {https://github.com/jdecabo7/Branch-and-Bound-algorithm-for-computing-approximate-symmetries-in-networks},
  note   = {{GitHub} repository}
}

@article{erdos1963asymmetric,
  author  = {Erd{\H{o}}s, P. and R{\'e}nyi, A.},
  title   = {Asymmetric graphs},
  journal = {Acta Math. Acad. Sci. Hung.},
  volume  = {14},
  number  = {3},
  pages   = {295--315},
  year    = {1963},
  doi     = {10.1007/BF01895716}
}

@misc{Peixoto,
  author    = {Peixoto, Tiago P.},
  title     = {The {Netzschleuder} Network Catalogue and Repository},
  publisher = {Zenodo},
  year      = {2020},
  doi       = {10.5281/zenodo.7839980}
}

@inproceedings{nr,
  author    = {Rossi, Ryan A. and Ahmed, Nesreen K.},
  title     = {The Network Data Repository with Interactive Graph Analytics and Visualization},
  booktitle = {Proceedings of the {AAAI} Conference on Artificial Intelligence},
  volume    = {29},
  pages     = {4292--4293},
  year      = {2015},
  doi       = {10.1609/aaai.v29i1.9277}
}

@techreport{ecobase,
  author      = {Coll{\'e}ter, Mathieu and Valls, Audrey and Guitton, J{\'e}r{\^o}me and Morissette, Lyne and Arregu{\'i}n-S{\'a}nchez, Francisco and Christensen, Villy and Gascuel, Didier and Pauly, Daniel},
  title       = {{EcoBase}: a repository solution to gather and communicate information from {EwE} models},
  institution = {Fisheries Centre, University of British Columbia},
  address     = {Vancouver, Canada},
  type        = {Fisheries Centre Research Reports},
  number      = {21(1)},
  year        = {2013},
  url         = {https://ecobase.ecopath.org}
}

@article{Benjamini1995,
  author  = {Benjamini, Yoav and Hochberg, Yosef},
  title   = {Controlling the false discovery rate: a practical and powerful approach to multiple testing},
  journal = {J. R. Stat. Soc. Ser. B (Methodol.)},
  volume  = {57},
  number  = {1},
  pages   = {289--300},
  year    = {1995},
  doi     = {10.1111/j.2517-6161.1995.tb02031.x}
}

@article{scannell1995,
  author  = {Scannell, J. W. and Blakemore, C. and Young, M. P.},
  title   = {Analysis of connectivity in the cat cerebral cortex},
  journal = {J. Neurosci.},
  volume  = {15},
  number  = {2},
  pages   = {1463--1483},
  year    = {1995},
  doi     = {10.1523/JNEUROSCI.15-02-01463.1995}
}

@article{macaque,
  author  = {Young, Malcolm P.},
  title   = {The organization of neural systems in the primate cerebral cortex},
  journal = {Proc. R. Soc. Lond. B},
  volume  = {252},
  number  = {1333},
  pages   = {13--18},
  year    = {1993},
  doi     = {10.1098/rspb.1993.0040}
}

@article{lizard,
  author  = {Bull, C. M. and Godfrey, S. S. and Gordon, D. M.},
  title   = {Social networks and the spread of {Salmonella} in a sleepy lizard population},
  journal = {Mol. Ecol.},
  volume  = {21},
  number  = {17},
  pages   = {4386--4392},
  year    = {2012},
  doi     = {10.1111/j.1365-294X.2012.05653.x}
}

@article{dolphin,
  author  = {Lusseau, David and Schneider, Karsten and Boisseau, Oliver J. and Haase, Patti and Slooten, Elisabeth and Dawson, Steve M.},
  title   = {The bottlenose dolphin community of {Doubtful Sound} features a large proportion of long-lasting associations},
  journal = {Behav. Ecol. Sociobiol.},
  volume  = {54},
  number  = {4},
  pages   = {396--405},
  year    = {2003},
  doi     = {10.1007/s00265-003-0651-y}
}

@article{word,
  author  = {Newman, M. E. J.},
  title   = {Finding community structure in networks using the eigenvectors of matrices},
  journal = {Phys. Rev. E},
  volume  = {74},
  number  = {3},
  pages   = {036104},
  year    = {2006},
  doi     = {10.1103/PhysRevE.74.036104}
}

@article{sorrentino2016,
  author  = {Sorrentino, Francesco and Pecora, Louis M.},
  title   = {Approximate cluster synchronization in networks with symmetries and parameter mismatches},
  journal = {Chaos},
  volume  = {26},
  number  = {9},
  pages   = {094823},
  year    = {2016},
  doi     = {10.1063/1.4961967}
}

@article{battiston2020networks,
  author  = {Battiston, Federico and Cencetti, Giulia and Iacopini, Iacopo and Latora, Vito and Lucas, Maxime and Patania, Alice and Young, Jean-Gabriel and Petri, Giovanni},
  title   = {Networks Beyond Pairwise Interactions: Structure and Dynamics},
  journal = {Phys. Rep.},
  volume  = {874},
  pages   = {1--92},
  year    = {2020},
  doi     = {10.1016/j.physrep.2020.05.004}
}

@book{masuda2016guide,
  author    = {Masuda, Naoki and Lambiotte, Renaud},
  title     = {A Guide to Temporal Networks},
  series    = {Series on Complexity Science},
  volume    = {4},
  publisher = {World Scientific},
  address   = {London},
  year      = {2016},
  doi       = {10.1142/q0033}
}

@article{lacasa2022correlations,
  author  = {Lacasa, Lucas and Rodriguez, Jorge P. and Egu{\'i}luz, V{\'i}ctor M.},
  title   = {Correlations of network trajectories},
  journal = {Phys. Rev. Res.},
  volume  = {4},
  number  = {4},
  pages   = {L042008},
  year    = {2022},
  doi     = {10.1103/PhysRevResearch.4.L042008}
}

@article{both2026scale,
  author  = {Both, Csaba and Chen, Andrew Yen-Jong and Gao, Ting-Ting and Mooij, Niek and Charara, Mohammad and Wadhwa, Jayna and Portela, Carlos M. and Barab{\'a}si, Albert-L{\'a}szl{\'o}},
  title   = {Scale-rich network-based metamaterials},
  journal = {Nature},
  volume  = {659},
  number  = {8140},
  pages   = {345--356},
  year    = {2026},
  doi     = {10.1038/s41586-026-11191-2}
}

@article{lecun2015deep,
  author  = {LeCun, Yann and Bengio, Yoshua and Hinton, Geoffrey},
  title   = {Deep learning},
  journal = {Nature},
  volume  = {521},
  number  = {7553},
  pages   = {436--444},
  year    = {2015},
  doi     = {10.1038/nature14539}
}

@article{corral2026imbalance,
  author  = {Corral L{\'o}pez, Roberto and Bonachela, Juan A. and Dominguez-Bello, Maria Gloria and Manhart, Michael and Levin, Simon A. and Blaser, Martin J. and Mu{\~n}oz, Miguel A.},
  title   = {Imbalance in gut microbial interactions as a marker of health and disease},
  journal = {Science},
  volume  = {391},
  number  = {6788},
  pages   = {890--895},
  year    = {2026},
  doi     = {10.1126/science.ady1729}
}

@article{barabasi2011network,
  author  = {Barab{\'a}si, Albert-L{\'a}szl{\'o} and Gulbahce, Natali and Loscalzo, Joseph},
  title   = {Network medicine: a network-based approach to human disease},
  journal = {Nat. Rev. Genet.},
  volume  = {12},
  number  = {1},
  pages   = {56--68},
  year    = {2011},
  doi     = {10.1038/nrg2918}
}

\appendix
\label{Appendix}
\section{Lemmas and proofs of the approximate symmetry framework}
\label{AppA}

\begin{lemma}\label{labeling invariance}  {\bf (Relabelling invariance)}:
    Let $X(V,E)$ be a labeled graph with adjacency matrix A and consider an arbitrary permutation of labels
in $V$, realized by a permutation $\sigma \in \mathrm{Sym}(V)$, that maps $X(V,E)$ into a labeled graph $X'(V,E')=\sigma X \sigma^T$, with adjacency matrix $A'=P_{\sigma}AP_{\sigma}^T$. Then $\mathrm{Aut}_{\epsilon}(X)=\sigma^{-1} \mathrm{Aut}_{\epsilon}(X')\sigma$ and, in particular, $|\mathrm{Aut}_{\epsilon}(X)|=|\mathrm{Aut}_{\epsilon}(X')|$.

\end{lemma}

\medskip 
\noindent \textbf{Proof}: Rescaling $\epsilon\equiv\sqrt{\epsilon(n(n-1))}$, 
\[
\mathrm{Aut}_{\epsilon}(X')=\{\pi \in \mathrm{Sym}(V): ||A'-P_{\pi}A'P_{\pi}^{T}||_{F}\leq\epsilon\}.
\]
Since $A'=P_{\sigma}AP_{\sigma}^T$, we can rewrite, 
\[
 ||A'-P_{\pi}A'P_{\pi}^{T}||_{F}=||P_{\sigma}AP_{\sigma}^T-P_{\pi}P_{\sigma}AP_{\sigma}^TP_{\pi}^{T}||_{F}.
 \]
 And, since permutation matrices are orthogonal, $PP^T=I$, 
\[
||P_{\sigma}AP_{\sigma}^T-P_{\pi}P_{\sigma}AP_{\sigma}^TP_{\pi}^{T}||_{F}=||P_{\sigma}(A-P^T_{\sigma}P_{\pi}P_{\sigma}AP_{\sigma}^TP_{\pi}^{T}P_{\sigma})P_{\sigma}^T||_{F}.
\]
 The Frobenius norm fulfils, for any pair of orthogonal matrices $J,K$, $||JAK||_{F}=||A||_F$. Therefore, we have that,
 \[
 ||A'-P_{\pi}A'P_{\pi}^{T}||_{F}=||A-P^T_{\sigma}P_{\pi}P_{\sigma}AP_{\sigma}^TP_{\pi}^{T}P_{\sigma}||_{F}.
\]
Let us analyze $P^T_{\sigma}P_{\pi}P_{\sigma}$ and $P_{\sigma}^TP_{\pi}^{T}P_{\sigma}$. In general, the product of three matrices $A\times B\times C$ of the same dimension is $d_{ij}=\sum_{k,l}^n{A_{ik}B_{kl}C_{lj}}$. The procedure for both products is analogous, so let us show just the first one: $(P^T_{\sigma}P_{\pi}P_{\sigma})_{ij}=\sum_{k,l}(P^T_{\sigma})_{ik}(P_{\pi})_{kl}(P_{\sigma})_{lj}$. 
We have that $(P_\pi)_{ij}=1\iff \pi(j)=i$, therefore: 
\[
\begin{cases}
(P^T_\sigma)_{ik}=(P_\sigma)_{ki}=1\iff\sigma(i)=k, \\
(P_\pi)_{kl}=1\iff \pi(l)=k, \\
(P_\sigma)_{lj}=1\iff \sigma(j)=l.
\end{cases}
\]
Since the permutation is a bijective application, the summation can be only $0$ or $1$; let us see when is equal to $1$.\\
\noindent To have the three entries equal to one, we must fulfill $\sigma(i)=k$, $\pi(l)=k$ and $\sigma(j)=l$, and so: $(P^T_{\sigma}P_{\pi}P_{\sigma})_{ij}=1 \iff i=\sigma^{-1}\circ\pi\circ\sigma(j)$. For the other product, $(P_{\sigma}^TP_{\pi}^{T}P_{\sigma})_{ij}=1\iff j=\sigma^{-1}\circ\pi\circ\sigma(i)$.\\
\noindent Since $P^T_\sigma P_\pi P_\sigma = P_{\sigma^{-1}\circ\pi\circ\sigma}$ and $P^T_\sigma P^T_\pi P_\sigma = P^T_{\sigma^{-1}\circ\pi\circ\sigma}$,
\[
\pi \in \mathrm{Aut}_{\epsilon}(X') \iff  ||A'-P_{\pi}A'P_{\pi}^{T}||_{F}\leq \epsilon \iff ||A-P_{\sigma^{-1}\circ\pi\circ\sigma}AP^T_{\sigma^{-1}\circ\pi\circ\sigma} ||\leq \epsilon 
\]
Finally, it is easy to see that, 
\[
\pi \in \mathrm{Aut}_{\epsilon}(X') \iff \sigma^{-1}\circ\pi\circ\sigma \in \mathrm{Aut}_{\epsilon}(X).
\]
Concluding, 
\[
\mathrm{Aut}_{\epsilon}(X') =\sigma\circ\mathrm{Aut}_{\epsilon}(X)\circ\sigma^{-1} \implies |\mathrm{Aut}_{\epsilon}(X)|=|\mathrm{Aut}_{\epsilon}(X')|. 
\]

\begin{lemma} \label{Mean energy}
\textbf{(Expected energy)} The expected value of the energy $\langle\alpha(\pi)\rangle$ of a graph with adjacency matrix $A$, sampling $\pi$ uniformly from $\mathrm{Sym}(V)$, is:
\[
\langle\alpha(\pi)\rangle=\frac{2}{n(n-1)}\bigg[ \sum_{i,j=1}^nA_{ij}^2- \frac{1}{n}\bigg(\sum_{i=1}^n A_{ii}\bigg)^2-\frac{1}{n(n-1)}\bigg(\sum_{i,j,\forall i\neq j}^n A_{ij}\bigg)^2\bigg],
\]
\end{lemma}
\noindent \textbf{Corollary 1}: For simple graphs, the expected energy reduces to:
\[
\langle\alpha(\pi)\rangle=2\rho(1-\rho), \quad \rho = \frac{2m}{n(n-1)}.
\]

\noindent \textbf{Corollary 2}: For directed, unweighted graphs without auto-loops, the formula is the same as for simple graphs, but with its corresponded density, $\rho=m/(n(n-1))$. 

\medskip \noindent \textbf{Proof}: Consider a labelled graph with adjacency matrix $A$. The energy of a permutation $\pi$ is: 
\[
\alpha(\pi)=\frac{1}{n(n-1)}\sum_{i,j=1}^n\bigg [A_{ij}-A_{\pi(i)\pi(j)}\bigg ]^2=\frac{1}{n(n-1)}\bigg [2\sum_{i,j=1}^n A_{ij}^2-2\sum_{i,j=1}^n A_{ij}A_{\pi(i)\pi(j)}\bigg ]. 
\]
If we take the expected value of the energy across the permutation space $\mathrm{Sym}(V)$, $\langle\alpha(\pi)\rangle_{\mathrm{Sym}(V)}=\langle\alpha(\pi)\rangle$, we obtain:
\[
\langle\alpha(\pi)\rangle=\frac{1}{n(n-1)} \bigg [ 2\sum_{i,j=1}^n A_{ij}^2-2\sum_{i,j=1}^n A_{ij}\langle A_{\pi(i)\pi(j)}\rangle \bigg ]. 
\]
Therefore, we just have to study $\langle A_{\pi(i)\pi(j)}\rangle$ for understanding $\langle\alpha(\pi)\rangle$.
We can write $\langle A_{\pi(i)\pi(j)}\rangle$ as: 
\[
\langle A_{\pi(i)\pi(j)}\rangle=\sum_{u,v=1}^nA_{uv}P(\pi(i)=u,\pi(j)=v),
\]
and so two different scenarios appear: 1) $i=j$ and 2) $i\neq j$.

\noindent 1) If $i=j$, all the addends such that $u\neq v$ are zero, because $\pi$ is a bijective application, and so $P=0$. Let us decompose the probability into $P(\pi(i)=u,\pi(j)=v)=P(\pi(i)=u)P(\pi(j)=v|\pi(i)=u)$. It is easy to see that $P(\pi(i)=u)=1/n$, and, since we only consider $u=v$, $P(\pi(j)=v|\pi(i)=u)=1$. Therefore, the first case of the expected energy can be reduced to $\sum_{u=1}^n A_{uu}/n$

\noindent 2) If $i\neq j$, all the addends such that $u= v$ are zero, because $\pi$ is a bijective application, and so $P=0$. Let us decompose the probability into $P(\pi(i)=u,\pi(j)=v)=P(\pi(i)=u)P(\pi(j)=v|\pi(i)=u)$. It is easy to see that $P(\pi(i)=u)=1/n$, and, since we only consider $u\neq v$, $P(\pi(j)=v|\pi(i)=u)=1/(n-1)$. Therefore, the second case of the expected energy can be reduced to $\sum_{u,v=1 \forall u\neq v}^n A_{uv}/(n(n-1))$. 

Then, we can write: 
\[
\langle A_{\pi(i)\pi(j)}\rangle=\delta_{ij}\sum_{u=1}^n A_{uu}/n+(1-\delta_{ij})\sum_{u,v=1, \forall u\neq v}^n A_{uv}/(n(n-1)),
\]
where $\delta_{ij}$ is the Kronecker Delta. Substituting: 
\[
\langle\alpha(\pi)\rangle=\frac{2}{n(n-1)}\bigg \{ \sum_{i,j=1}^nA_{ij}^2-\bigg[ \sum_{i,j=1}^n\bigg [A_{ij}\bigg(\frac{\delta_{ij}}{n}\sum_{u=1}^nA_{uu}+\frac{1-\delta_{ij}}{n(n-1)}\sum_{u,v,\forall u\neq v}^n A_{uv}\bigg)\bigg] \bigg\},
\]
 Finally, we obtain:
\[
\langle\alpha(\pi)\rangle=\frac{2}{n(n-1)}\bigg[ \sum_{i,j=1}^nA_{ij}^2- \frac{1}{n}\bigg(\sum_{i=1}^n A_{ii}\bigg)^2-\frac{1}{n(n-1)}\bigg(\sum_{i,j,\forall i\neq j}^n A_{ij}\bigg)^2\bigg],
\]
For simple graphs we can write: 
\[
\sum_{i,j=1}^n A_{ij}^2=2m, \quad \sum_i^nA_{ii}=0, \quad \sum_{i,j=1}^n A_{ij}=\sum_{i,j=1, \forall i\neq j}^n A_{ij}=2m,
\]
and so, 
\[
\langle\alpha(\pi)\rangle=\frac{2}{n(n-1)}\bigg [2m-\frac{4m^2}{n(n-1)}\bigg ]=2\rho(1-\rho), \quad \rho=\frac{2m}{n(n-1)}.
\]
For directed, unweighted graphs without auto-loops the procedure is the same but $\sum_{i,j=1}^n A_{ij}^2=m$ and $\rho=m/(n(n-1))$, reaching again $\langle\alpha(\pi)\rangle=2\rho(1-\rho)$.

\begin{lemma}\label{variance energy}
\textbf{(Variance of the energy)} The variance of the energy $\sigma^2[\alpha(\pi)]$ of a graph with adjacency matrix $A$, sampling $\pi$ uniformly from $\mathrm{Sym}(V)$, is: 
\[
\sigma^2[\alpha(\pi)]=\frac{4}{n^2(n-1)^2}\bigg[\sum_{i,j,k,l}A_{ij}A_{kl}T-Z^2\bigg], 
\]
where, 
\[
Z=\frac{1}{n}D^2+\frac{1}{n(n-1)}R^2, \quad D=\sum_{i=1}^nA_{ii}, \quad R=\sum_{i,j}^*A_{ij}, \quad T=T_1+T_2+T_3+T_4+T_5,
\]
and
\[
\begin{gathered}
    T_1=\frac{1}{n}\delta_{ij}\delta_{jk}\delta_{jl}\sum_a A_{aa}^2,\\
    T_2 = T_{ijk|l}+T_{ijl|k}+T_{ikl|j}+T_{jkl|i},\quad 
    T_{ijk|l}=\frac{1}{n(n-1)}\delta_{ij}\delta_{jk}(1-\delta_{kl})\sum_{a,d}^* A_{aa}A_{ad},\\
    T_3 =  T_{ij|k|l}+T_{ik|j|l}+T_{il|j|k}+T_{jk|i|l}+T_{jl|i|k}+T_{kl|i|j}, \quad T_{ij|k|l}=\frac{1}{n(n-1)(n-2)}\delta_{ij}(1-\delta_{kl})(1-\delta_{ik})(1-\delta_{il})\sum_{a,c,d}^*A_{aa}A_{cd},\\
    T_4 = T_{ij|kl}+T_{ik|jl}+T_{jk|il}, \quad T_{ij|kl}=\frac{1}{n(n-1)}\delta_{ij}\delta_{kl}(1-\delta_{ik})\sum_{a,c}^*A_{aa}A_{cc},\\
    T_5 = \frac{1}{n(n-1)(n-2)(n-3)}(1-\delta_{ij})(1-\delta_{ik})(1-\delta_{il})(1-\delta_{jk})(1-\delta_{jl})(1-\delta_{kl})\sum_{a,b,c,d}^*A_{ab}A_{cd}. 
\end{gathered}
\]

\end{lemma}

\medskip \noindent \textbf{Proof}: The variance of the energy can be written as
\[
\sigma^2 [\alpha(\pi)]=\langle \alpha(\pi)^2\rangle -\langle \alpha(\pi)\rangle^2. 
\]
From Lemma \ref{Mean energy} we can easily obtain $\langle \alpha(\pi)\rangle^2$. Let us study the other term  $\langle \alpha(\pi)^2\rangle$: 
\[
\langle \alpha(\pi)^2\rangle=\bigg\langle\frac{4}{n^2(1-n)^2}\bigg[ \bigg(\sum_{i,j=1}^n A_{ij}^2\bigg)^2+\bigg(\sum_{i,j=1}^n A_{ij}A_{\pi(i)\pi(j)}\bigg)^2-2\bigg(\sum_{i,j=1}^n A_{ij}^2\bigg)\bigg(\sum_{i,j=1}^n A_{ij}A_{\pi(i)\pi(j)}\bigg)\bigg]\bigg\rangle.
\]
Since the expected value is a linear operator, we can write:
\[
\langle \alpha(\pi)^2\rangle=\frac{4}{n^2(1-n)^2}\bigg[ \bigg(\sum_{i,j=1}^n A_{ij}^2\bigg)^2+\bigg\langle\bigg(\sum_{i,j=1}^n A_{ij}A_{\pi(i)\pi(j)}\bigg)^2\bigg\rangle-2\bigg(\sum_{i,j=1}^n A_{ij}^2\bigg)\bigg(\sum_{i,j=1}^n A_{ij}\langle A_{\pi(i)\pi(j)}\rangle\bigg)\bigg].
\]
We have already studied $\langle A_{\pi(i)\pi(j)}\rangle$ for proving Lemma \ref{Mean energy}. Let us focus on $\bigg\langle\bigg(\sum_{i,j=1}^n A_{ij}A_{\pi(i)\pi(j)}\bigg)^2\bigg\rangle$. Expanding the square:
\[
\bigg\langle\bigg(\sum_{i,j=1}^n A_{ij}A_{\pi(i)\pi(j)}\bigg)^2\bigg\rangle=\sum_{i,j,k,l=1}^n  A_{ij}A_{kl}\langle A_{\pi(i)\pi(j)}A_{\pi(k)\pi(l)}\rangle.
\]
Therefore we just have to study $\langle A_{\pi(i)\pi(j)}A_{\pi(k)\pi(l)}\rangle$, which can be written as: 
\[
\langle A_{\pi(i)\pi(j)}A_{\pi(k)\pi(l)}\rangle=\sum_{a,b,c,d=1}^n A_{ab}A_{cd}P(\pi(i)=a, \pi(j)=b, \pi(k)=c, \pi(l)=d).
\]
Essentially, we can split this problem into 5 different cases: 
\begin{enumerate}
    \item i, j, k and l are all equal. 
    \item Three of them are equal and the other is different. 
    \item Two of them are equal and the other two are different between them and between the others. 
    \item There are two equal pairs, different between them. 
    \item All of them are different.
\end{enumerate}
Let us analyze these five scenarios. Recall that the joint probability can be decomposed as: 
\[ 
\begin{aligned}     
P(\pi(i)=a, \pi(j)=b, \pi(k)=c, \pi(l)=d) 
&= P(\pi(i)=a) P(\pi(j)=b \mid \pi(i)=a) P(\pi(k)=c \mid \pi(i)=a, \pi(j)=b) \\     
&\quad \cdot P(\pi(l)=d \mid \pi(i)=a, \pi(j)=b, \pi(k)=c). 
\end{aligned} 
\]

\noindent 1) If $i=j=k=l$ all the addends such that $a,b,c,d$ are not equal are zero, because $\pi$ is a bijective application, and so $P=0$. It is easy to see that $P(\pi(i)=a)=1/n$, and since $i=j=k=l$ the rest terms of the product are $1$. Therefore, we obtain: 
\[
T_1=\frac{1}{n}\delta_{ij}\delta_{jk}\delta_{jl}\sum_a A_{aa}^2. 
\]

\noindent 2) If three of them are equal, we have four different possible combinations:
\[
i=j=k\neq l,\quad i=j=l\neq k, \quad i=k=l\neq j, \quad j=k=l\neq i, 
\]
and so all the addends such that three of the $a,b,c,d$ index are not equal and the other is different are zero, because $\pi$ is a bijective application, and so $P=0$. The probability for each of the cases is the same, since $P(\pi(i)=a)=1/n$ and two of the other three terms will be one while the other will be $1/(n-1)$. Therefore, we obtain\footnote{The summation $\sum_{ij}^*$ means a sum from $i,j=1$ up to $n$ for all pairs such that $i\neq j$. For more than two addends, every tuple must fulfill that all its indices are different.}: 
\[
\begin{gathered}
    T_{ijk|l}=\frac{1}{n(n-1)}\delta_{ij}\delta_{jk}(1-\delta_{kl})\sum_{ad}^* A_{aa}A_{ad},\\
    T_{ijl|k}=\frac{1}{n(n-1)}\delta_{ij}\delta_{jl}(1-\delta_{lk})\sum_{ac}^* A_{aa}A_{ca},\\
    T_{ikl|j}=\frac{1}{n(n-1)}\delta_{ik}\delta_{kl}(1-\delta_{lj})\sum_{ab}^* A_{ab}A_{aa},\\
    T_{jkl|i}=\frac{1}{n(n-1)}\delta_{jl}\delta_{lk}(1-\delta_{ki})\sum_{ab}^* A_{ab}A_{bb}.
\end{gathered}
\]
Finally, 
\[
T_2 = T_{ijk|l}+T_{ijl|k}+T_{ikl|j}+T_{jkl|i}.
\]

\noindent 3) If two of them are equal and the other are different, we have six possible combinations. Analogously to case $2$, we reach to: 
\[
\begin{gathered}
T_{ij|k|l}=\frac{1}{n(n-1)(n-2)}\delta_{ij}(1-\delta_{kl})(1-\delta_{ik})(1-\delta_{il})\sum_{a,c,d}^*A_{aa}A_{cd},\\
T_{ik|j|l}=\frac{1}{n(n-1)(n-2)}\delta_{ik}(1-\delta_{jl})(1-\delta_{ij})(1-\delta_{il})\sum_{a,b,d}^*A_{ab}A_{ad},\\
T_{il|j|k}=\frac{1}{n(n-1)(n-2)}\delta_{il}(1-\delta_{jk})(1-\delta_{ij})(1-\delta_{ik})\sum_{a,b,c}^*A_{ab}A_{ca},\\
T_{jk|i|l}=\frac{1}{n(n-1)(n-2)}\delta_{jk}(1-\delta_{il})(1-\delta_{ji})(1-\delta_{jl})\sum_{a,b,d}^*A_{ab}A_{bd},\\
T_{jl|i|k}=\frac{1}{n(n-1)(n-2)}\delta_{jl}(1-\delta_{ik})(1-\delta_{ji})(1-\delta_{jk})\sum_{a,b,c}^*A_{ab}A_{cb},\\
T_{kl|i|j}=\frac{1}{n(n-1)(n-2)}\delta_{kl}(1-\delta_{ij})(1-\delta_{ki})(1-\delta_{kj})\sum_{a,b,c}^*A_{ab}A_{cc}.
\end{gathered}
\]
Finally, 
\[
T_3 = T_{ij|k|l}+T_{ik|j|l}+T_{il|j|k}+T_{jk|i|l}+T_{jl|i|k}+T_{kl|i|j}. 
\]

\noindent 4) If there are two equal pairs, different between them, we have three possible combinations. Analogously to case $2$ and $3$, we reach to: 
\[
\begin{gathered}
    T_{ij|kl}=\frac{1}{n(n-1)}\delta_{ij}\delta_{kl}(1-\delta_{ik})\sum_{a,c}^*A_{aa}A_{cc},\\
    T_{ik|jl}=\frac{1}{n(n-1)}\delta_{ik}\delta_{jl}(1-\delta_{ij})\sum_{a,b}^*A_{ab}^2,\\
    T_{jk|il}=\frac{1}{n(n-1)}\delta_{jk}\delta_{il}(1-\delta_{ji})\sum_{a,b}^*A_{ab}A_{ba}.
\end{gathered}
\]
Finally, we obtain: 
\[
T_4=T_{ij|kl}+T_{ik|jl}+T_{jk|il}.
\]

\noindent 5) When all of them are different, all the addends such that $a,b,c,d$ are not different are zero, because $\pi$ is a bijective application, and so $P=0$. Since all of them are different, we obtain: 
\[
T_5=\frac{1}{n(n-1)(n-2)(n-3)}(1-\delta_{ij})(1-\delta_{ik})(1-\delta_{il})(1-\delta_{jk})(1-\delta_{jl})(1-\delta_{kl})\sum_{a,b,c,d}^*A_{ab}A_{cd}. 
\]
Finally, putting all together, we obtain: 
\[
\langle A_{\pi(i)\pi(j)}A_{\pi(k)\pi(l)}\rangle=T_1+T_2+T_3+T_4+T_5=T.
\]
Then, if we rename: 
\[
S=\sum_{i,j=1}^nA_{ij}^2, \quad D=\sum_{i=1}^nA_{ii}, \quad R=\sum_{i,j}^*A_{ij},
\]
we obtain a compact formula for the second moment of the energy:
\[
\langle\alpha(\pi)^2\rangle=\frac{4}{n^2(1-n)^2}\bigg[S^2+\sum_{i,j,k,l}A_{ij}A_{kl}T-2S\bigg(\frac{1}{n}D^2+\frac{1}{n(n-1)}R^2\bigg)\bigg]. 
\]
Therefore, we can obtain a formula for the variance: 
\[
\sigma^2[\alpha(\pi)]=\frac{4}{n^2(1-n)^2}\bigg\{\bigg[S^2+\sum_{i,j,k,l}A_{ij}A_{kl}T-2S\bigg(\frac{1}{n}D^2+\frac{1}{n(n-1)}R^2\bigg)\bigg]-\bigg[ S- \frac{1}{n}D^2-\frac{1}{n(n-1)}R^2\bigg]^2\bigg\},
\]
which can be reduced by defining: 
\[
Z=\frac{1}{n}D^2+\frac{1}{n(n-1)}R^2.
\]
And, finally, we reach to: 
\[
\sigma^2[\alpha(\pi)]=\frac{4}{n^2(1-n)^2}\bigg[\sum_{i,j,k,l}A_{ij}A_{kl}T-Z^2\bigg].
\]

\begin{lemma}\label{Concentration} {\bf (Concentration of measure)}:
Let $A$ be the adjacency matrix of a labelled graph with bounded entries, $|A_{ij}|\leq W$. Then the variance of the energy satisfies $\sigma^2[\alpha(\pi)]=O(n^{-1})$. By Chebyshev's inequality, for every $\epsilon>0$,
\begin{equation}
    \mathbb{P}\big(|\alpha(\pi)-\langle\alpha(\pi)\rangle|>\epsilon\big)\;\leq\;\frac{\sigma^2[\alpha(\pi)]}{\epsilon^2}\;\xrightarrow{\,n\to\infty\,}\;0 .
\end{equation}
This implies a concentration of the energy around its expected value $\langle\alpha(\pi)\rangle$.
\end{lemma}
\medskip \noindent \textbf{Proof}: By Lemma \ref{variance energy}, 
\[
\sigma^2[\alpha(\pi)]=\frac{4}{n^2(1-n)^2}\bigg[\sum_{i,j,k,l}A_{ij}A_{kl}T-Z^2\bigg].
\]
Then, we have a product of two factors: the first one is order $O(n^{-4})$, while we do not know the other one. We can write
\[
\sum_{i,j,k,l}A_{ij}A_{kl}T-Z^2=\sum_{i,j,k,l}A_{ij}A_{kl}(T_1+\dots+T_5)-\Big[\frac{1}{n}D^2+\frac{1}{n(n-1)}R^2\Big]^2.
\]
Let us first analyze the terms related with $T$. 

\noindent 1) The first one, $S_1=\sum_{i,j,k,l}A_{ij}A_{kl}T_1$, concerns only when $i=j=k=l$. Since $|A_{ij}|\leq W$, we can ensure that $T_1\leq W^2$, and so $S_1\leq nW^4=O(n)$. 

\noindent 2) The second one, $S_2=\sum_{i,j,k,l}A_{ij}A_{kl}T_2$, concerns only when three of them are equal and the other is different, giving back $4$ different combinations. Every term conforming $T_2$ is bounded to $W^2$, and so $T_2\leq 4W^2$. Therefore, we can ensure that $S_2\leq n(n-1)4W^4=O(n^2)$. 

\noindent 3) The third one, $S_3=\sum_{i,j,k,l}A_{ij}A_{kl}T_3$, concerns only when two of them are equal and the others are different, giving back $6$ different combinations. Every term conforming $T_3$ is bounded to $W^2$, and so $T_3\leq 6W^2$. Therefore, we can ensure that $S_3\leq n(n-1)(n-2)6W^4=O(n^3)$

\noindent 4) The fourth one, $S_4=\sum_{i,j,k,l}A_{ij}A_{kl}T_4$, concerns only when there are two equal pairs, giving back $3$ different combinations. Every term conforming $T_4$ is bounded to $W^2$, and so $T_4\leq 3W^2$. Therefore, we can ensure that $S_4\leq n(n-1)3W^4=O(n^2)$. 

\noindent 5) The fifth one, $S_5=\sum_{i,j,k,l}A_{ij}A_{kl}T_5$, concerns only when they are all different. Let us analyze it different, since performing the same analysis than before yields to conclude that $S_5\leq n(n-1)(n-2)(n-3)W^4=O(n^4)$. If we call $P=\sum^*A_{ij}A_{kl}$, we can conclude that $T_5=P/(n(n-1)(n-2)(n-3))$, and so $S_5=P^2/(n(n-1)(n-2)(n-3))$.\\

\medskip\noindent Let us now analyze those related with $Z^2$
\[
Z^2=\frac{D^4}{n^2}+\frac{R^4}{n^2(n-1)^2}+\frac{2D^2R^2}{n^2(n-1)}. 
\]
Since the entries of the adjacency matrix are bounded, we can conclude that $D^4/n^2\leq n^2W^4=O(n^2)$, $2D^2R^2/(n^2(n-1))\leq 2W^4n^2(n-1)=O(n^3)$ and that $R^4/(n^2(n-1)^2)$ is $O(n^4)$. 

\medskip \noindent Therefore, all the summands composing the second factor of the variance are of $O(n^3)$ or smaller except $S_5$ and $R^4/(n^2(n-1)^2)$.\\
\noindent Let us expand $R^2$ as a double sum over pairs $(a,b)$ and $(c,d)$ with $a\neq b$ and $c\neq d$. Then we have that either the two pairs are disjoint (which sum up exactly to $P$) or they share at least one index. If we call $\Omega$ to the part with overlap, we can write $R^2=P+\Omega$.
Over the $n^2(n-1)^2$ pairs of pairs, there are only $n(n-1)(n-2)(n-3)$ disjoint. Hence the overlapping ones are
\[
n^2(n-1)^2-n(n-1)(n-2)(n-3)=n(n-1)(4n-6).
\]
Therefore one can conclude that $\Omega\leq n(n-1)(4n-6)W^2=O(n^3)$.\\ 
\medskip \noindent If we perform the difference $S_5-R^4/(n^2(n-1)^2)$ substituting $P=R^2-\Omega$, we reach to
\[
\frac{R^4(4n-6)}{n^2(n-1)^2(n-2)(n-3)}-\frac{2R^2\Omega-\Omega^2}{n(n-1)(n-2)(n-3)}.
\]
Let us analyze these three fractions: 
\[
\begin{gathered}
    R^4\frac{(4n-6)}{n^2(n-1)^2(n-2)(n-3)}\leq W^4 \frac{n^2(n-1)^2(4n-6)}{(n-2)(n-3)}=O(n^3),\\
    \frac{2R^2\Omega}{n(n-1)(n-2)(n-3)}\leq \frac{2W^4n^2(n-1)^2(4n-6)}{(n-2)(n-3)}=O(n^3),\\
    \frac{\Omega^2}{n(n-1)(n-2)(n-3)}\leq \frac{W^4n(n-1)(4n-6)^2}{(n-2)(n-3)}=O(n^2).
\end{gathered}
\]
Rewriting
\[
\sum_{i,j,k,l}A_{ij}A_{kl}T-Z^2=\underbrace{(S_1 + \cdots + S_4)}_{O(n^3)} + \underbrace{\left(S_5 - \frac{R^4}{n^2(n-1)^2}\right)}_{O(n^3)} - \underbrace{\left(\frac{D^4}{n^2} + \frac{2D^2R^2}{n^2(n-1)}\right)}_{O(n^3)} = O(n^3).
\]
Finally, we can conclude that the variance is 
\[
\sigma^2[\alpha(\pi)]=O(n^{-1}),
\]
and by Chebyshev's inequality, there exists a concentration of the measure around $\langle \alpha(\pi)\rangle$ as $n\to\infty$.

\section{Branch and Bound algorithm}
\label{App:Branch}

To avoid exploring the entire permutation space, we have developed a branch and bound algorithm where instead of relabeling the entire vertex set at once, we do it gradually -- i.e. vertex by vertex--, allowing us to prune those branches with an energy greater than a certain $\epsilon$-tolerance.\\ 
\noindent To this end, we need to derive lower bounds to compute the minimum energy of a partial permutation, where we just have relabeled $t$ vertices.\\ 
\noindent The following Lemmas state and prove the lower bounds used in our algorithms. 

\begin{lemma} \label{AccumulatedCostDegree}
    \textbf{(Accumulated cost due to degree/strength)} Let $\pi$ be a permutation of a vertex set $V=\{v_1,v_2,...,v_n\}$, and $S\subseteq V$ the subset of $t$ vertices that we have relabelled according to $\pi$. A lower bound for the energy of the permutation $\pi$ is: 
    \[
    LB_1=\frac{1}{n(n-1)}\sum_{v\in S}\sum_{j=1}^n \big (A^\textbf{o}_{vj}-A^\textbf{o}_{\pi(v)j}\big )^2,
    \]
    where $A^\textbf{o}_{v}$ is the ordered $v$-th row of the adjacency matrix $A$, such that $\big(A^\textbf{o}_{v1}\geq A^\textbf{o}_{v2}\geq...\geq A^\textbf{o}_{vn}\big)$
\end{lemma}
\medskip \noindent \textbf{Corollary 1}: For unweighted networks, this lower bound reduces to the difference of degree (out-degree for directed networks): 
\[
LB_1=\frac{1}{n(n-1)}\sum_{v\in S}|k_v-k_{\pi(v)}|. 
\]

\noindent \textbf{Proof}: The energy of a given permutation $\pi$ is given by
\[
\alpha(\pi)=\frac{1}{n(n-1)} \sum_{i,j}\big (A_{ij}-A_{\pi(i)\pi(j)}\big )^2.
\]
If we have relabelled the $t$ vertices of the subset $S\subseteq V$, a lower bound for the energy is: 
\[
\alpha(\pi)\geq \frac{1}{n(n-1)}\sum_{v\in S}\sum_{j=1}^n \big (A_{vj}-A_{\pi(v)\pi(j)}\big )^2,
\]
which is nothing but the sum of the difference between elements in the same position of two vectors.\\
\noindent We already know the order of the first vector $A_v$, since it is the $v$-th row of the adjacency matrix $A$. In contrast, we do not know the order of $A_{\pi(v)}$, because there are still vertices without an image. However, we know that it is a permutation of the $\pi(v)$-th row of the adjacency matrix $A$. Therefore, using the rearrangement inequality, the minimum of this difference occurs when both vectors are sorted from largest to smallest or vice-versa. Finally, we obtain: 
\[
\alpha(\pi)\geq \frac{1}{n(n-1)}\sum_{v\in S}\sum_{j=1}^n \big (A^\textbf{o}_{vj}-A^\textbf{o}_{\pi(v)j}\big )^2=LB_1,\quad A^\textbf{o}_{v}=\big(A^\textbf{o}_{v1}\geq A^\textbf{o}_{v2}\geq...\geq A^\textbf{o}_{vn}\big)
\]
Expanding the squared term, 
\[
LB_1=\frac{1}{n(n-1)}\sum_{v\in S}\Big[\sum_{j=1}^n \big (A^\textbf{o}_{vj} \big )^2 + \sum_{j=1}^n \big (A^\textbf{o}_{\pi(v)j}\big )^2-2\sum_{j=1}^n A^\textbf{o}_{vj} A^\textbf{o}_{\pi(v)j}\big ].
\]
It is easy to note that, for the case of unweighted networks, 
\[
\sum_{j=1}^n \big (A^\textbf{o}_{vj} \big )^2=k_v, \quad \sum_{j=1}^n \big (A^\textbf{o}_{\pi(v)j}\big )^2=k_{\pi(v)}, \quad \sum_{j=1}^n A^\textbf{o}_{vj} A^\textbf{o}_{\pi(v)j}=\min(k_v,k_{\pi(v)}). 
\]
And, therefore, we obtain, 
\[
LB_1=\frac{1}{n(n-1)}\sum_{v\in S}|k_v-k_{\pi(v)}|. 
\]

\begin{lemma} \label{RemainingCostDegree}
\textbf{(Remaining cost due to degree/strength)} Let $\pi$ be a permutation of a vertex set $V=\{v_1,v_2,...,v_n\}$, and $S\subseteq V$ the subset of $t$ vertices that we have relabelled according to $\pi$. A lower bound for the energy of the permutation $\pi$ is: 
\[
\frac{1}{n(n-1)}\sum_{v\in V\setminus S}\sum_{j=1}^n \big (A^\textbf{o}_{vj}-A^\textbf{o}_{\pi(v)j}\big )^2,
\]
where $A^\textbf{o}_{vj}$ is the ordered $v$-th row of the adjacency matrix $A$, such that $\big(A^\textbf{o}_{v1}\geq A^\textbf{o}_{v2}\geq...\geq A^\textbf{o}_{vn}\big)$
\end{lemma}

\medskip \noindent \textbf{Corollary 1}: For unweighted networks, this lower bound reduces to the sum of the difference between elements on the same position of the degree vectors (out-degree for directed networks) sorted in ascending/descending order: 
\[
LB_2=\frac{1}{n(n-1)}\sum_{v\in V\setminus S}|k^\textbf{o}_v-k^\textbf{o}_{\pi(v)}|, \quad k^\textbf{o}=(k_{t+1}\geq k_{t+2}\geq ... \geq k_{n})
\]

\medskip \noindent \textbf{Corollary 2}: For weighted networks, this lower bound reduces to the sum of the squared difference between elements on the same position of the strength vectors (out-strength for directed networks) sorted in ascending/descending order divided by $n$: 
\[
LB_2 = \frac{1}{n^2(n-1)}\sum_{v\in V\setminus S}\big[s^\textbf{o}_v-s^\textbf{o}_{\pi(v)}\big]^2, \quad s^\textbf{o}=(s_{t+1}\geq s_{t+2}\geq ... \geq s_{n}).
\]

\noindent \textbf{Proof}: The energy of a given permutation $\pi$ is given by
\[
\alpha(\pi)=\frac{1}{n(n-1)} \sum_{i,j}\big (A_{ij}-A_{\pi(i)\pi(j)}\big )^2.
\]
If we have relabelled the $t$ vertices of the subset $S\subseteq V$, a lower bound for the energy can be the minimum that will increase because of the vertices that are not permuted: 
\[
\alpha(\pi)\geq \frac{1}{n(n-1)}\sum_{v\in V\setminus S}\sum_{j=1}^n \big (A_{vj}-A_{\pi(v)\pi(j)}\big )^2,
\]
which is nothing but the sum of the difference between elements in the same position of two vectors. Now we have no information about the vectors, because those vertices are unassigned, but we know which vertices and images are still free.\\ 
\noindent Let us now differentiate between the weighted and the unweighted case. \\

\noindent For the unweighted case, we can write,
\[
\alpha(\pi)\geq\frac{1}{n(n-1)}\sum_{v\in V\setminus S}|k_v-k_{\pi(v)}|. 
\]
A lower bound for this is to sort both degree (out-degree for directed networks) vectors (the vector with the degrees of the vertices that still have no image and the one with the degrees of the images that are still free) and differentiate them: 
\[
LB_2=\frac{1}{n(n-1)}\sum_{v\in V\setminus S}|k^\textbf{o}_v-k^\textbf{o}_{\pi(v)}|, \quad k^\textbf{o}=(k_{t+1}\geq k_{t+2}\geq ... \geq k_{n}).
\]
For the weighted case, we can find a lower bound by using the Cauchy-Schwarz inequality: 
\[
\frac{1}{n(n-1)}\sum_{v\in V\setminus S}\sum_{j=1}^n \big (A^\textbf{o}_{vj}-A^\textbf{o}_{\pi(v)j}\big )^2\geq \frac{1}{n^2(n-1)}\sum_{v\in V\setminus S}\big [\sum_{j=1}^n A^\textbf{o}_{vj}-\sum_{j=1}^n A^\textbf{o}_{\pi(v)j}\big ]^2.
\]
If we write $\sum A^\textbf{o}_{vj}=s_v$, we obtain: 
\[
\frac{1}{n^2(n-1)}\sum_{v\in V\setminus S}\big [s_v-s_{\pi(v)}\big ]^2,
\]
and, similarly to the unweighted case, a lower bound for this is to sort both strength (out-strength for directed networks) vectors (the vector with the strength of the vertices that still have no image and the one with the strength of the images that are still free) and differentiate them: 
\[
LB_2=\frac{1}{n^2(n-1)}\sum_{v\in V\setminus S}\big [s^\textbf{o}_v-s^\textbf{o}_\pi(v)\big ]^2, \quad s^\textbf{o}=(s_{t+1}\geq s_{t+2}\geq ... \geq s_{n}).
\]

\begin{lemma} \label{LBDegree}
\textbf{(Lower bound due to degree/strength)} Let $\pi$ be a permutation of a vertex set $V=\{v_1,v_2,...,v_n\}$, and $S\subseteq V$ the subset of $t$ vertices that we have relabelled according to $\pi$. A lower bound for the energy of the permutation $\pi$ is: 
\[
\alpha(\pi)\geq LB_1 + LB_2 = LB. 
\]
\end{lemma}
\noindent \textbf{Proof}: The proof is straightforward since we can write the energy as the sum of the energy associated to the vertices relabelled plus the ones that are not relabelled:
\[
\alpha(\pi) = \frac{1}{n(n-1)} \Big[ \sum_{v\in S}\sum_{j=1}^n \big (A_{vj}-A_{\pi(v)\pi(j)}\big )^2 + \sum_{v\in V\setminus S}\sum_{j=1}^n \big (A_{vj}-A_{\pi(v)\pi(j)}\big )^2  \big ] \geq LB_1 + LB_2 = LB. 
\]

\begin{lemma} \label{PartialCost}
\textbf{(Partial cost due to adjacency)} Let $\pi$ be a permutation of a vertex set $V=\{v_1,v_2,...,v_n\}$, and $S\subseteq V$ the subset of $t$ vertices that we have relabelled according to $\pi$. A partial cost for the energy of the permutation $\pi$ is: 
\[
\alpha(\pi) \geq \frac{1}{n(n-1)}\sum_{v\in S}\sum_{v'\in S}\big [ A_{vv'}-A_{\pi(v)\pi(v')}\big ]^2=PC.
\]
\end{lemma}
\noindent \textbf{Corollary 1}: Once we have relabelled all the vertices, the partial cost is nothing but the energy of the permutation. \\

\noindent \textbf{Proof}: When we have relabelled $t$ vertices, the only elements of the summation 
\[
\alpha(\pi)=\frac{1}{n(n-1)} \sum_{i,j}\big (A_{ij}-A_{\pi(i)\pi(j)}\big )^2.
\]
that we can compute are of the form $i\in S$ and $j\in S$. And so, since the elements of the summation are always non-negative, we can ensure that it is a partial cost:
\[
\alpha(\pi)=\frac{1}{n(n-1)} \sum_{i,j}\big (A_{ij}-A_{\pi(i)\pi(j)}\big )^2\geq \frac{1}{n(n-1)}\sum_{v\in S}\sum_{v'\in S}\big [ A_{vv'}-A_{\pi(v)\pi(v')}\big ]^2=PC. 
\]
Naturally, when $S=V$ the partial cost is equal to the energy of the permutation: 
\[
S=V \implies \alpha(\pi)=PC. 
\]

\medskip\noindent With these results we have, essentially, two independent lower bounds: one obtained by considering the degree/strength of the images of the vertices (see Lemmas \ref{AccumulatedCostDegree}, \ref{RemainingCostDegree} and \ref{LBDegree}) and another concerning the adjacency (see Lemma \ref{PartialCost}). 
These lower bounds are what allow us to build the Branch and Bound algorithm, and so dealing with larger networks with the restriction that we just compute the $\epsilon$-automorphism curve and the $\epsilon$-orbits up to a certain maximum $\epsilon$.

\section{Examples of approximate cluster synchronization.}
\label{sync}

\begin{figure}[h!]
    \centering
    \begin{subfigure}[b]{0.48\linewidth}
        \centering
        \includegraphics[width=\linewidth]{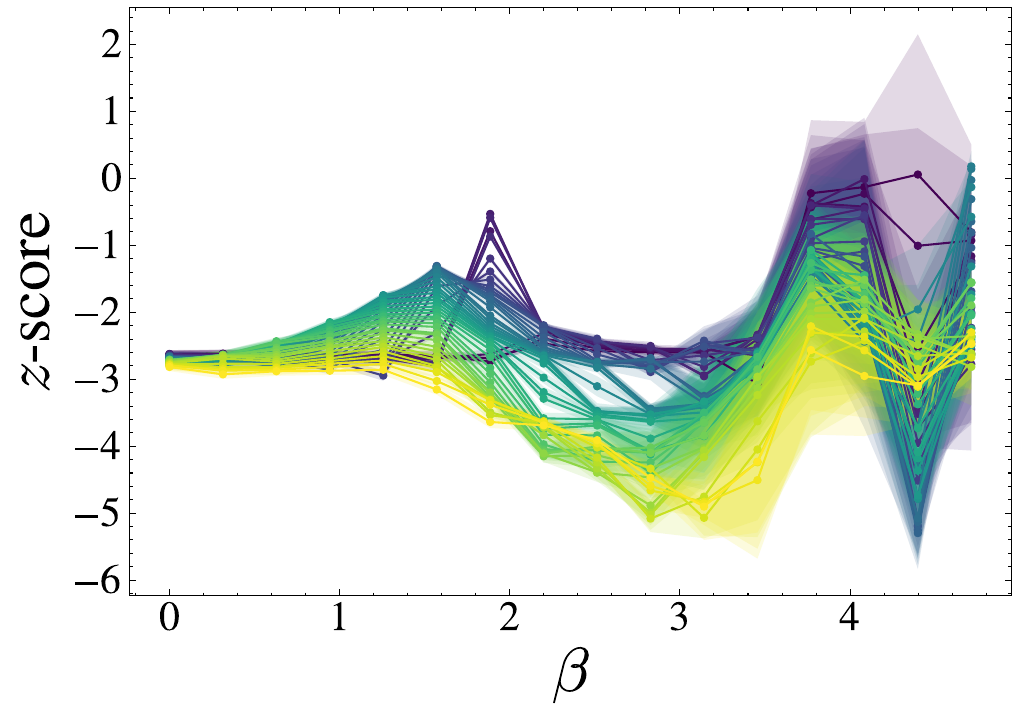}
        \label{fig:z38}
    \end{subfigure}
    \hfill
    \begin{subfigure}[b]{0.48\linewidth}
        \centering
        \includegraphics[width=\linewidth]{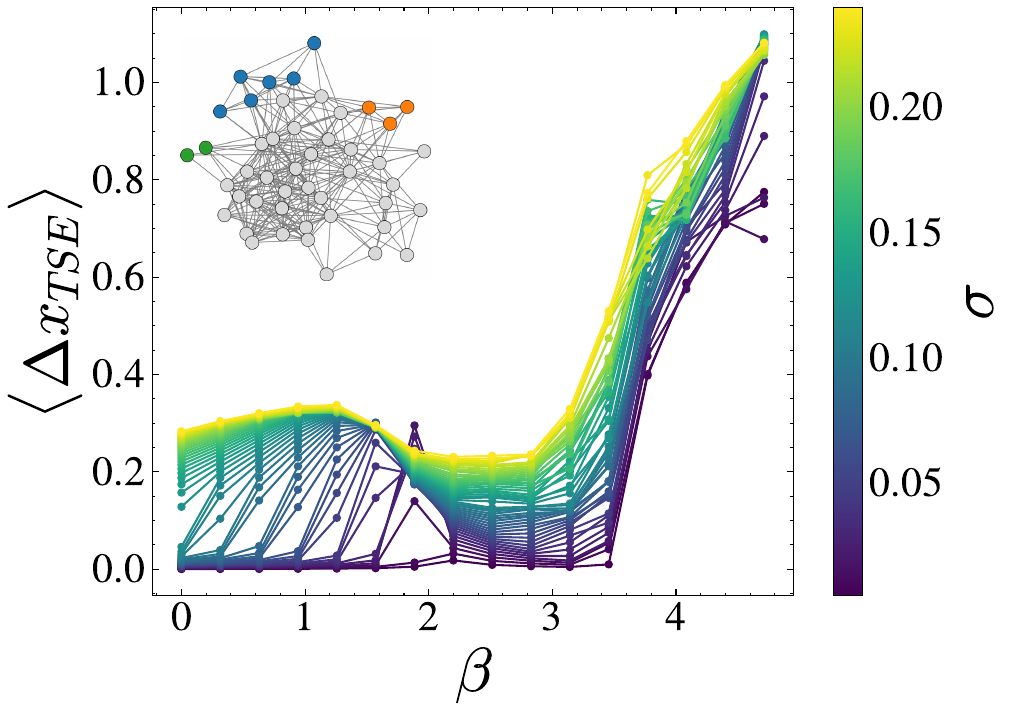}
        \label{fig:x38}
    \end{subfigure}
    \hfill
    \begin{subfigure}[b]{0.48\linewidth}
        \centering
        \includegraphics[width=\linewidth]{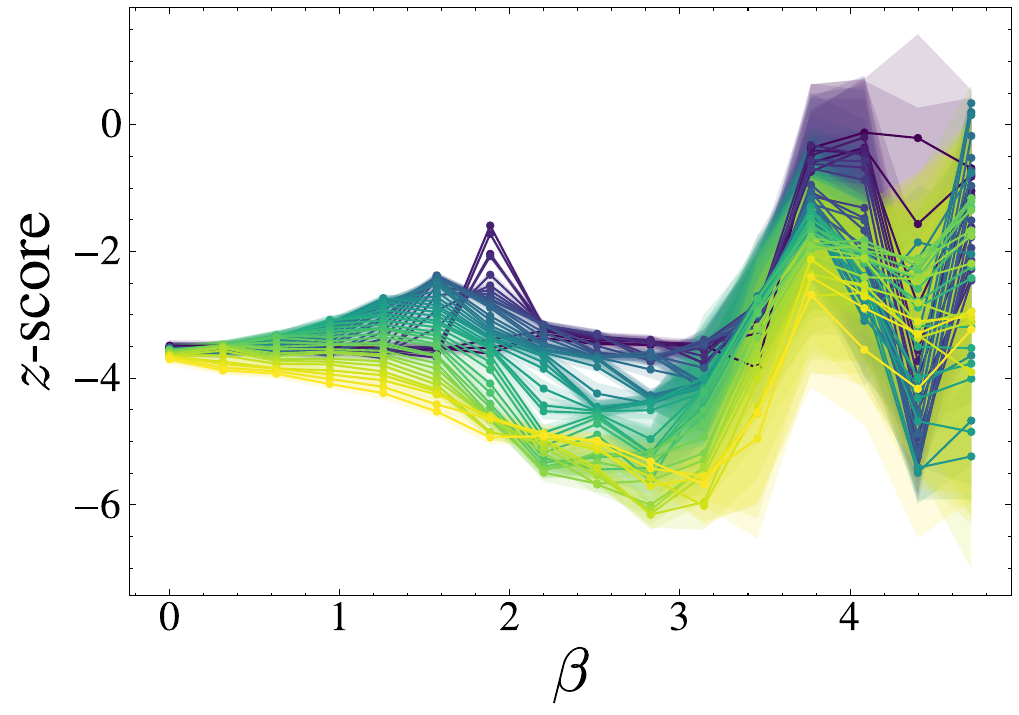}
        \label{fig:z38}
    \end{subfigure}
    \hfill
    \begin{subfigure}[b]{0.48\linewidth}
        \centering
        \includegraphics[width=\linewidth]{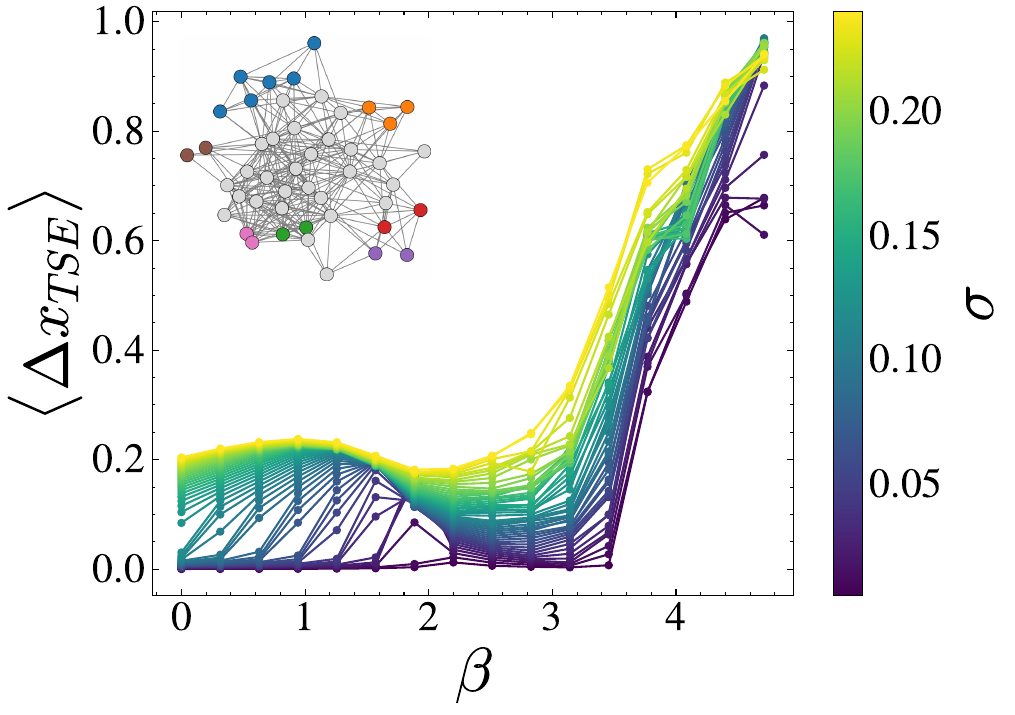}
        \label{fig:x38}
    \end{subfigure}
    \centering
    \begin{subfigure}[b]{0.48\linewidth}
        \centering
        \includegraphics[width=\linewidth]{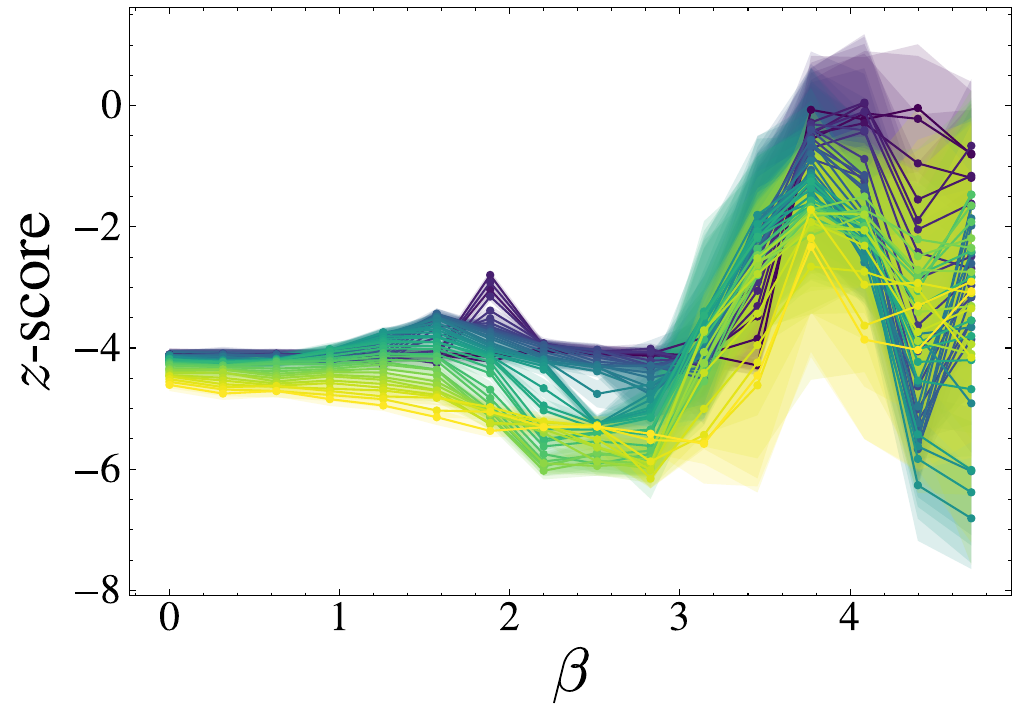}
        \label{fig:z57}
    \end{subfigure}
    \hfill
    \begin{subfigure}[b]{0.48\linewidth}
        \centering
        \includegraphics[width=\linewidth]{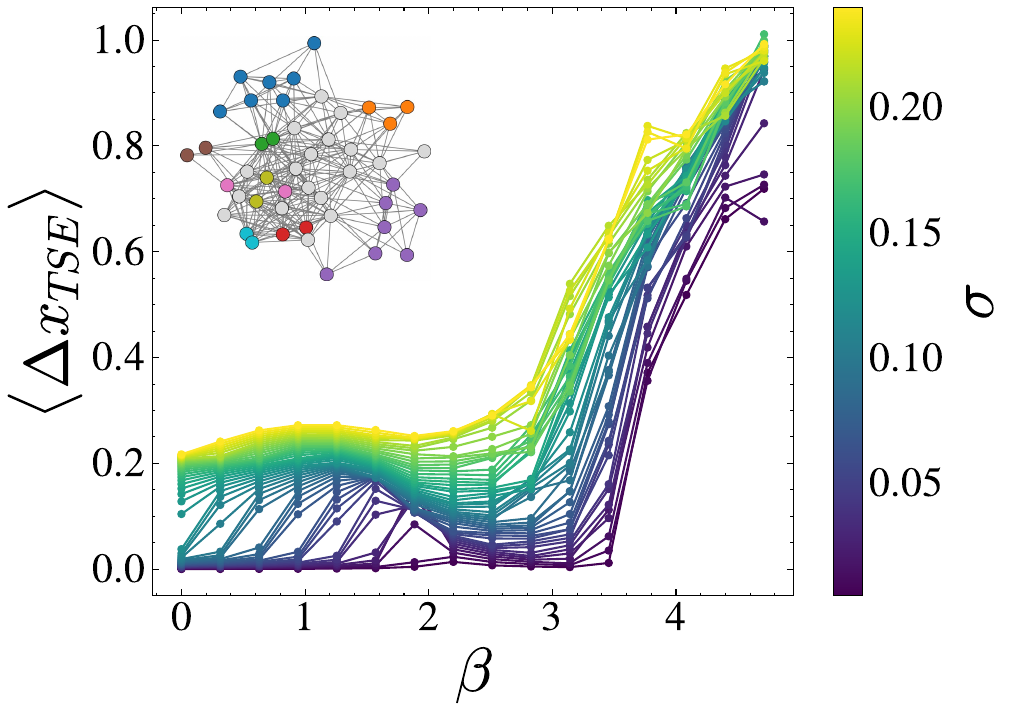}
        \label{fig:x57}
    \end{subfigure}
    \caption{Results of the simulation of the nonlinear map in the Macaque Cortical Connectivity graph. From the top to the bottom, we have the observables for $\epsilon=\{0.0055,0.0074,0.0093\}$, corresponding to $3$, $4$ and $5$ mismatches respectively.  (Left-panels) z-score plus minus one standard deviation as a function of $\beta$ for different $\sigma$. (Right-panels) Average total synchronization error as a function of $\beta$ for different $\sigma$. The colored nodes of the network are the corresponding $\epsilon$-orbits. }
    \label{clustersync1}
\end{figure}

\begin{figure}[h!]
    \centering
    \begin{subfigure}[b]{0.48\linewidth}
        \centering
        \includegraphics[width=\linewidth]{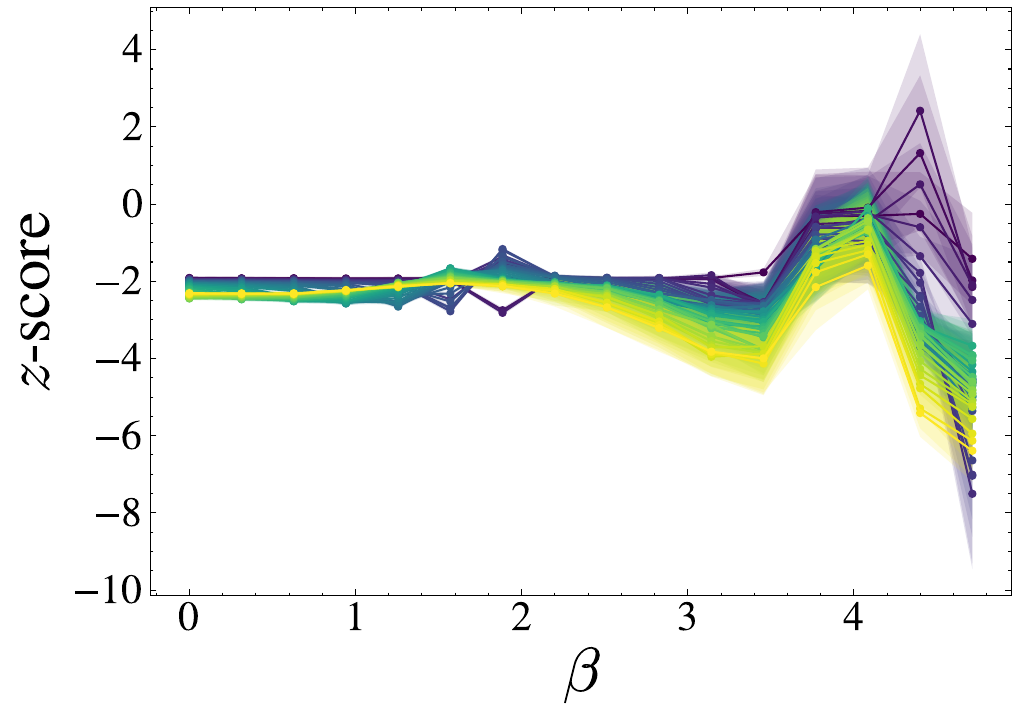}
        \label{fig:z38}
    \end{subfigure}
    \hfill
    \begin{subfigure}[b]{0.48\linewidth}
        \centering
        \includegraphics[width=\linewidth]{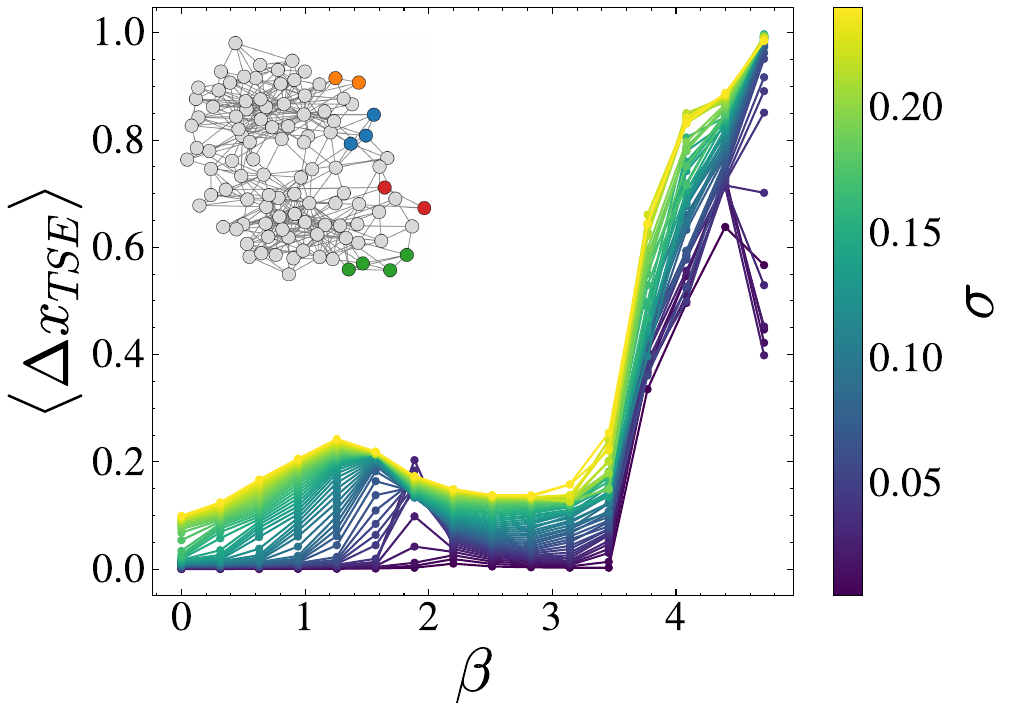}
        \label{fig:x38}
    \end{subfigure}
    \hfill
    \begin{subfigure}[b]{0.48\linewidth}
        \centering
        \includegraphics[width=\linewidth]{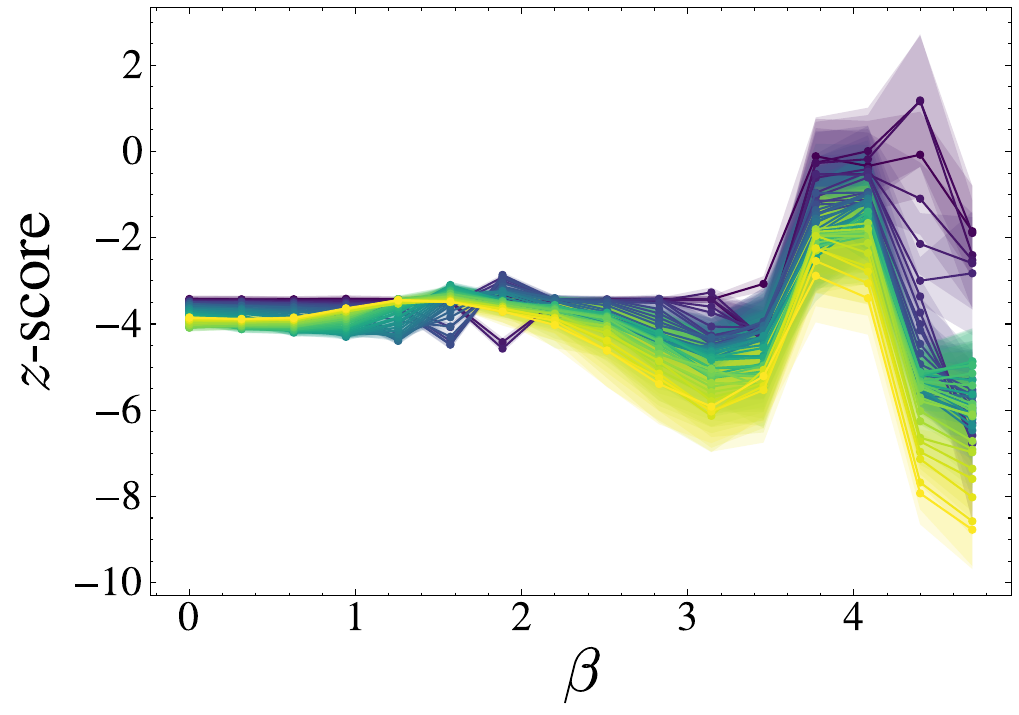}
        \label{fig:z38}
    \end{subfigure}
    \hfill
    \begin{subfigure}[b]{0.48\linewidth}
        \centering
        \includegraphics[width=\linewidth]{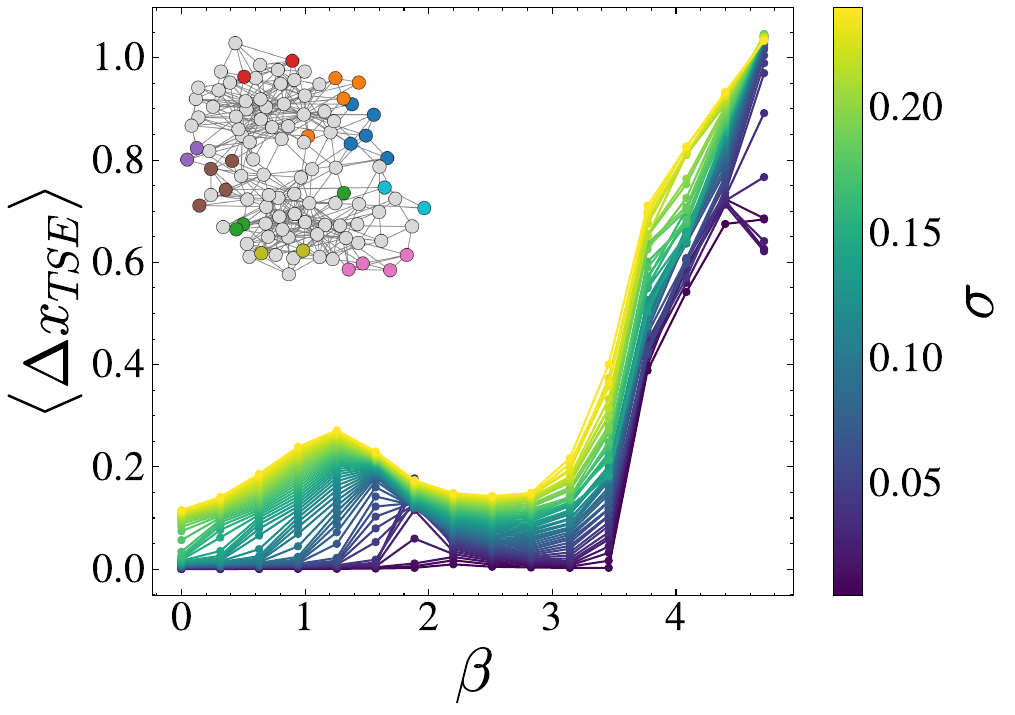}
        \label{fig:x38}
    \end{subfigure}
    \centering
    \begin{subfigure}[b]{0.48\linewidth}
        \centering
        \includegraphics[width=\linewidth]{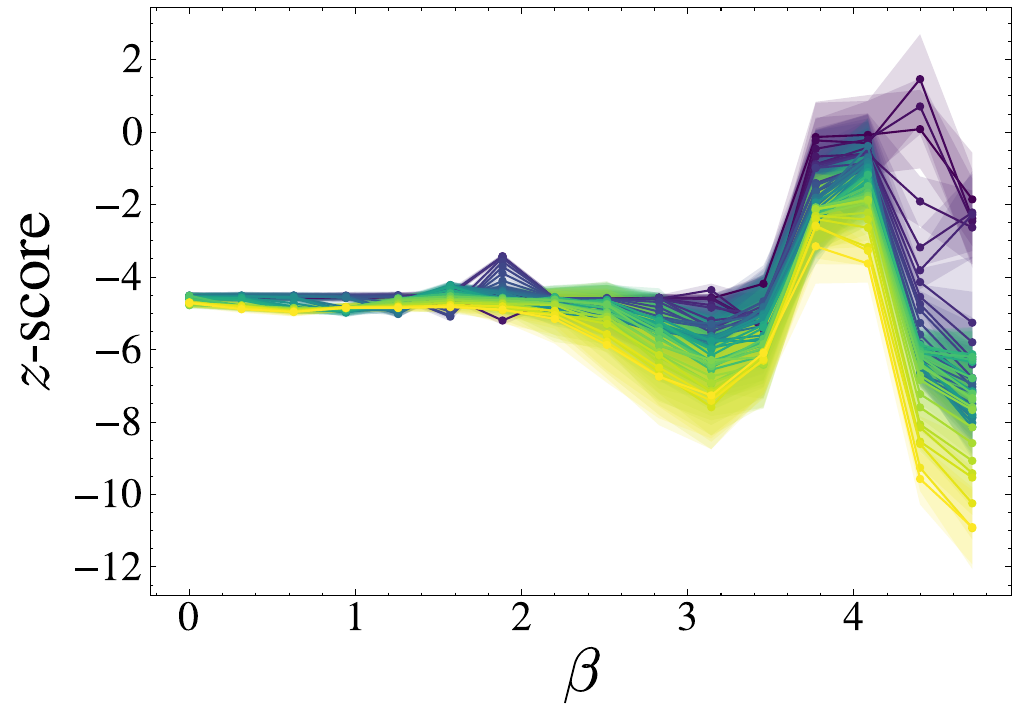}
        \label{fig:z57}
    \end{subfigure}
    \hfill
    \begin{subfigure}[b]{0.48\linewidth}
        \centering
        \includegraphics[width=\linewidth]{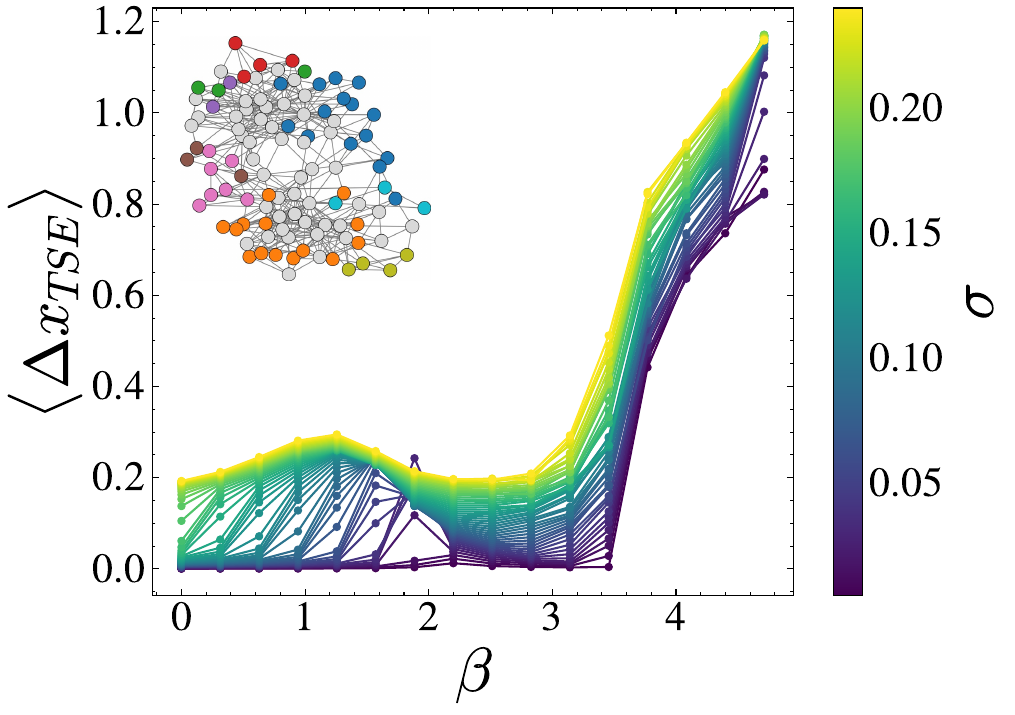}
        \label{fig:x57}
    \end{subfigure}
    \caption{Results of the simulation of the nonlinear map in the Political Books graph. From the top to the bottom, we have the observables for $\epsilon=\{0.00073,0.0011,0.0015\}$, corresponding to $2$, $3$ and $4$ mismatches respectively.  (Left-panels) z-score plus minus one standard deviation as a function of $\beta$ for different $\sigma$. (Right-panels) Average total synchronization error as a function of $\beta$ for different $\sigma$. The colored nodes of the network are the corresponding $\epsilon$-orbits. }
    \label{clustersync2}
\end{figure}

Here we present more examples of approximate cluster synchronization. In particular, we evaluate the same experiment explained at Sec. \ref{sec:cluster_sync}, but for the networks \texttt{macaque cortical connectivity} and \texttt{political books} (see Fig. \ref{clustersync1} and \ref{clustersync2}). \\
\noindent As can be seen, the phenomenology is pretty similar, with just one thing differing: for the \texttt{macaque cortical connectivity} the total synchronization error is larger at the smaller $\epsilon$. This can be explained by looking at the illustration of the orbits: this network already has one large orbit at the smallest tolerance. We hypothesize that this orbit synchronizes worse than the rest and, since at small $\epsilon$ there are only a few non-trivial orbits, it pushes the average up. As $\epsilon$ increases, new orbits appear and the weight of that single orbit in the average decreases, flattening its effect. This is, in any case, not surprising: although the tolerance corresponds to only three mismatches, this network is smaller than the others, and since $\epsilon = 4c/(n(n-1))$ the same number of mismatches translates into a considerably larger tolerance. The partition is therefore genuinely looser here. Even so, the $\epsilon$-orbit partition still beats the random ones.

\end{document}